\documentclass[11pt]{article}
\usepackage[margin=1in]{geometry}
\usepackage{amsmath,amssymb,amsthm,url}
\ifdefined\XeTeXversion
\DeclareFontShape{TU}{lmr}{m}{n}{<-> "[lmroman10-regular]:mapping=tex-text;"}{}
\DeclareFontShape{TU}{lmr}{b}{n}{<-> "[lmroman10-bold]:mapping=tex-text;"}{}
\DeclareFontShape{TU}{lmr}{bx}{n}{<-> "[lmroman10-bold]:mapping=tex-text;"}{}
\DeclareFontShape{TU}{lmr}{m}{it}{<-> "[lmroman10-italic]:mapping=tex-text;"}{}
\fi
\makeatletter
\def\ps@research{%
 \def\@oddhead{}%
 \let\@evenhead\@oddhead
 \def\@oddfoot{\hfil\thepage\hfil}\let\@evenfoot\@oddfoot}
\makeatother
\makeatletter
\def\@maketitle{\newpage\null\vskip 1em%
 \begin{center}%
 {\Large\bfseries\@title\par}\vskip 1em%
 {\normalsize\begin{tabular}[t]{c}\@author\end{tabular}\par}\vskip .6em%
 {\normalsize\@date\par}%
 \end{center}\par\vskip 1em}
\def\@listi{\leftmargin\leftmargini
 \parsep 0pt\topsep 5pt plus 1pt minus 1pt
 \itemsep 1.5pt plus .5pt minus .5pt}
\let\@listI\@listi
\g@addto@macro\normalsize{%
 \setlength{\baselineskip}{13.2pt}%
 \setlength{\abovedisplayskip}{8pt plus 2pt minus 2pt}%
 \setlength{\belowdisplayskip}{8pt plus 2pt minus 2pt}%
 \setlength{\abovedisplayshortskip}{3pt plus 1pt minus 1pt}%
 \setlength{\belowdisplayshortskip}{5pt plus 2pt minus 1pt}%
}
\renewenvironment{abstract}{%
 \par\begin{center}\bfseries Abstract\end{center}%
 \begin{list}{}{\setlength{\leftmargin}{.05\textwidth}%
 \setlength{\rightmargin}{.05\textwidth}\setlength{\topsep}{0pt}%
 \setlength{\parsep}{0pt}\setlength{\listparindent}{\parindent}}%
 \item\relax\normalfont\normalsize
}{\end{list}\par}
\makeatother
\newtheoremstyle{compactplain}{6pt plus 2pt minus 2pt}{6pt plus 2pt minus 2pt}
 {\itshape}{}{\bfseries}{.}{.5em}{}
\theoremstyle{compactplain}
\newtheorem{theorem}{Theorem}[section]
\newtheorem{lemma}[theorem]{Lemma}

\theoremstyle{definition}

\newcommand{\R}{\mathbb R}

\title{Exact Tverberg Partitions and Colorful Carath\'eodory\\
 in  Polynomial Time}
\author{Mohammad Hajiaghayi\\
 University of Maryland, College Park\\
 \textnormal{hajiagha@umd.edu}}
\date{}
\begin{document}
\normalsize
\maketitle
\begin{abstract}
For dimension $d$ and a number $r$ of at least two parts,
Tverberg's theorem states that any $(r-1)(d+1)+1$ points admit a
partition into those parts whose convex hulls intersect. We give a polynomial-time algorithm for finding such
a partition for rational input, with both the dimension and the number of
parts variable. The algorithm returns an exact rational point in the common
intersection and exact convex coefficients certifying its membership in
every part. Every returned answer is correct. A version with a fixed
polynomial running-time bound succeeds with probability at least three
quarters; independent repetition gives logarithmic dependence on the
inverse failure probability, and repetition until success gives a Las Vegas
algorithm with polynomial expected running time.

More generally, we give the same guarantees for the colorful
Carath\'eodory problem with the sharp number of colors. The proof reduces
this problem to colors consisting of three vectors with zero sum. Mixed
volumes balance determinant-weighted sums over the resulting colorful
choices. A Gaussian-weighted vector field induces positive flows between
adjacent choices. Their total mass relative to the source mass controls
the expected number of transitions to a valid certificate. We combine
this identity with approximate sampling, explicit rational preprocessing,
and exact final verification.  Sixty years after Tverberg’s 1966 existence theorem and 44 years after B\'ar\'any 1982 colorful Carathéodory theorem, we obtain  polynomial-time algorithms for both search problems, turning these classical existence guarantees into efficient constructions.
\end{abstract}

\section{Introduction}

Tverberg's theorem guarantees a common point in the convex hulls of many
disjoint groups of input points. For a positive dimension $d$ and an
integer $r$ of at least two, write
\begin{equation}\label{eq:intro-threshold}
  n_0=(r-1)(d+1)+1.
\end{equation}
This is the sharp input threshold in Tverberg's theorem. Every collection
of $n_0$ points in $\mathbb{R}^d$ admits a partition into $r$ nonempty parts
whose convex hulls have a common point~\cite{Tverberg1966}. Such a
partition also gives a verifiable lower bound on the halfspace depth of
the common point: every closed halfspace containing that point must
contain an input point from each part. The partition, the common point,
and its convex coefficients therefore provide a particularly concrete
certificate of geometric centrality.

Finding the partition has proved substantially harder than establishing
its existence. Exact algorithms with a fixed dimension and algorithms
that relax the number of parts have been known for many
years~\cite{MulzerWerner2013,HarPeledZhou2021}. The general search problem
also belongs to both PPAD and PLS, through its reduction to colorful
Carath\'eodory~\cite{MeunierEtAl2017}. These results left open an exact
algorithm whose running time is polynomial when the dimension and the
number of parts are both part of the input. We provide such a polynomial-time algorithm.

\paragraph{Our results.}
The input consists of rational points, with their numerators and
denominators written in binary. Let $L$ be the total length of this input,
including the integers specifying its dimension and the requested number
of parts. All running-time statements count bit operations; they include
preprocessing, numerical precision, and exact verification.
Whenever a dyadic mesh is specified only by a positive rational
upper bound, we use the largest integral power of two no greater
than both that bound and one.  This convention fixes the mesh
with a logarithmic number of precision bits and applies to all
finite numerical routines below.
We use upright \(\mathrm{d}\) for ordinary differentials in
integrals and derivatives.

\begin{theorem}[Exact Tverberg partitions]\label{thm:main-tverberg}
For every rational point collection in dimension $d$ with at least $n_0$
points, there is a randomized algorithm that returns a partition into $r$
nonempty parts, a rational point in the intersection of their convex hulls,
and rational convex coefficients certifying all these containments.
For a suitable explicit polynomial $T(d,r,L)$, one attempt takes at
most $T(d,r,L)$ bit operations and succeeds with probability at least three
quarters. An unsuccessful attempt reports failure; every returned
certificate is correct.
\end{theorem}

The stated point threshold is the promise needed for existence. The
probability and time bounds follow from the capped algorithm and the
quantitative implementation theorem proved below; correctness on every
successful attempt follows from its exact certificate check. Extra input
points can be assigned to the returned parts after solving an instance
at the threshold.

For a desired failure probability $\delta$ strictly between zero and one,
use
\begin{equation}\label{eq:intro-repetitions}
  J=\left\lceil\log_4(1/\delta)\right\rceil.
\end{equation}
This defines the maximum number of fresh independent attempts; execution
stops at the first successful attempt. They use at most
$J T(d,r,L)$ bit operations, in addition to reading the binary encoding
of $\delta$, and fail simultaneously with probability at
most $\delta$, because each attempt fails with probability at most one
quarter. Repeating until a certificate is obtained instead gives expected
cost at most $4T(d,r,L)/3$, by the geometric waiting-time bound. The first
form gives a polynomial time bound with an explicitly chosen success
probability; the second is a Las Vegas algorithm. 

Our more general result concerns colorful Carath\'eodory. A \emph{colorful
choice} selects one point from each of several prescribed color
classes~\cite{MeunierEtAl2017}. B\'ar\'any's colorful Carath\'eodory theorem
says that, given $d+1$ color classes in $\mathbb{R}^d$, each of whose convex
hulls contains the origin, some colorful choice also contains the origin
in its convex hull~\cite{Barany1982}.

\begin{theorem}[Exact colorful Carath\'eodory]\label{thm:main-colorful}
Given $d+1$ finite color classes of rational points in dimension $d$, each
containing the origin in its convex hull, a Las Vegas algorithm finds a
colorful choice and rational convex coefficients representing the origin
in expected time polynomial in the total binary input length. A capped
version has polynomial running time with an additional logarithmic factor
in the inverse failure probability, apart from reading its rational
encoding, and either returns an exactly verified certificate or reports
failure.
\end{theorem}

The convex-hull promises are precisely those of the colorful
Carath\'eodory theorem. The algorithmic guarantees follow from the
centered-triple algorithm and the explicit support, rescaling, and
color-splitting reduction proved below. Thus no supplied convex
coefficients, interior-radius promise, or general-position assumption is
needed in the input.

Sixty years after Tverberg's 1966 existence theorem and forty-four
years after B\'ar\'any's 1982 colorful Carath\'eodory theorem, we obtain
 polynomial-time algorithms for both search problems,
turning these classical existence guarantees into efficient constructions.
In particular, our result resolves the colorful search question later
posed explicitly by B\'ar\'any and Onn in
1997~\cite[Question~1.2]{BaranyOnn1997}.


The proof assigns a positive source and nonnegative transition flows
to colorful choices.  At every unsuccessful choice, outgoing flow
exceeds incoming flow by that source.  A bound on their total ratio
then controls the expected number of changes of one label.  We make
this identity algorithmic by balancing mixed-volume quantities,
sampling an accessible initial distribution, and estimating only the local
positive transition weights.  Exact polynomial interpolation removes
the perturbation from the final certificate.

The quantitative bound is explicit.  Use \(\widetilde{O}\) for an
asymptotic upper bound suppressing only powers of logarithms of the
displayed positive parameters.  For at least three parts,
let \(N\) be the internal triple dimension.  One sufficient bound is
\begin{equation}
 N=(r-2)((r-1)(d+1)+1)-1,\qquad
 T(d,r,L)=\widetilde{O}\bigl(N^{1901}(L+1)^{150}\bigr).
 \label{eq:intro-explicit-bound}
\end{equation}
The first equality counts the resulting triples and subtracts one
to obtain their ambient dimension.
The second states the conservative binary bound proved in
Section~\ref{sec:complete-explicit-resource-bound}; the tilde suppresses
only powers of logarithms of its displayed parameters.  The more
informative factored bound there separates the internal dimension
from the integer-coordinate length.  These large exponents establish
polynomial dependence and are not proposed as practical bounds.
The reduction also yields an exact centerpoint, certified by a
Tverberg partition, as proved in Section~\ref{sec:certified-centerpoints}.

\section{Our Approach and Techniques}
\label{sec:approach}

The algorithm separates the construction of a short random search
from the verification of its answer.  The search uses approximate
volume estimates and approximate samples.  The answer consists of
exact rational equalities and inequalities that can be checked by
linear algebra.  This separation makes the probability of finding
an answer the only source of error in the capped algorithm.

The search-certificate viewpoint is inspired by Hajiaghayi et
al.~\cite[Sections~1.1 and~4]{HajiaghayiEtAl2026GyoriLovasz}, who use
flow-essential assignments to turn the Gy\H{o}ri--Lov\'asz existence
theorem into a polynomial-time construction.  Here the quantitative
certificate is a positive-flow identity on colorful choices.

\subsection{A reduction that keeps three choices per color}

The tensor formulation of Tverberg's theorem associates one color
class with each retained input point.  Its ambient dimension is the
threshold minus one, and each color has one vector for each desired
part.  The vectors in every color sum to zero.  Selecting one vector
per color and finding a nonnegative dependence assigns the points
to parts; the tensor coordinates enforce both equality of the group
masses and equality of their weighted point sums.

We replace a color with more than three vectors by two colors in one
additional coordinate.  One new color has three vectors.  The other
has one fewer vector than the old color.  Their new coordinates
force either both selected coefficients to vanish or one of three
explicit pairings.  In each pairing, the contribution in the old
coordinates is a positive multiple of one old vector.  Every solution
of the new instance therefore decodes to a solution of the old one,
including solutions with zero coefficients.  The number of colors
and the dimension both increase by one, preserving the relation
between them.

This discussion concerns at least three parts; two parts use Radon's
construction.  Let \(n_0\) be the threshold from the introduction,
and let \(n\) and \(N\) denote the number of resulting triples
and their ambient dimension, respectively.  Then
\begin{equation}
       n=(r-2)n_0,\qquad N=n-1.
 \label{eq:approach-dimension}
\end{equation}
The first equality counts the triples produced from each original
color.  The second follows because each split adds one color and one
coordinate.  Thus a single algorithm for triples suffices for every
number of parts, with a dimension that grows quadratically in that
number and linearly in the original dimension.

The same reduction applies to arbitrary colorful Carath\'eodory
instances.  A rational convex representation of the origin in each
color first gives a centered color by positive rescaling.  Standard
support reduction bounds its size by the dimension plus one.  A
two-point color can be replaced by a three-point color with repeated
labels, and larger colors use the same splitting construction.

\subsection{Balancing sums over colorful choices}

Consider \(n\) triples in \(\mathbb{R}^N\), with the number and
dimension related as in \eqref{eq:approach-dimension}.  A
\emph{colorful choice} selects one labeled vector from each triple.
It is feasible when the selected vectors have a nonzero nonnegative
dependence.  After an explicit centered perturbation, every square
matrix obtained by omitting one color is nonsingular.  Feasibility
then means that the signed cofactors of the selected rectangular
matrix all have the same sign.

Fix an omitted color \(i\).  For a selection from the remaining
colors, let \(A\) be its invertible square matrix.  For a target
point \(y\), retain those matrices whose inverse image of \(y\)
is coordinatewise nonnegative, and weight each by the absolute value
of its determinant.  The sum of these weights is a positive constant
for almost every target.  Denote that constant by \(\kappa_i\).
The zero-sum property of every triple makes the pieces agree across
their common facets, which proves this constancy.

These constants measure the total mass contributed by the different
omitted colors.  Multiplying every vector of color \(i\) by
\(\kappa_i\) makes the new omitted-color constants equal: each
becomes the product of all the old constants.  Constant relative
approximations suffice to keep their ratio below two.  Although each
constant is a sum over exponentially many choices, a complementary
Gale representation identifies it with a mixed-volume coefficient
of explicitly given triangles.  The mixed-volume approximation
method of Chen and Liu~\cite{ChenLiuMixedVolumes2026}, specialized to these triangles,
therefore performs the balancing in polynomial time.

Two additional consequences of this representation are needed.
First, a bilinear consequence of Alexandrov--Fenchel bounds the mixed-volume coefficient
with one color repeated and two colors omitted.  Second, the
determinant-weighted first moments of inverse coordinates are convex
functions of the physical target.  Their changes when another color
is inserted can be charged to those repeated-color coefficients.
Together these facts control the average size of the inverse
coordinates without requiring every selected matrix to be well
conditioned.

\subsection{Positive flow bounds the number of search steps}

The search moves between colorful choices that differ in one color.
Its analysis assigns a positive mass to every choice and a
nonnegative flow to each permitted directed transition.  These are
analytical quantities; the algorithm computes only the outgoing
transition weights at its current choice.

For each distinguished color, use a Gaussian on physical space whose
covariance is the sum of the outer products of all vectors in the
other colors.  Along the one-dimensional kernel of a selected
rectangular matrix, this Gaussian density is constant.  Multiply
the kernel direction by a continuous linear function of the
coefficient of the distinguished color, clipped at a common cap.
Differentiation produces a positive mass in a bounded coordinate
strip.  The cap keeps the boundary integrals finite.

At a facet where a coordinate vanishes, the three possible
completions have cofactor contributions summing to zero.  Route
positive outgoing contributions to negative incoming contributions
using their common facet integral.  This defines positive
transition weights.  Feasible choices have no outgoing flow.
For an infeasible choice \(\sigma\), let \(\mu_\sigma\) denote its
new mass, \(O_\sigma\) its total outgoing flow, and \(I_\sigma\)
its total incoming flow.  Integration along its bounded kernel
fibers gives
\begin{equation}
                   \mu_\sigma=O_\sigma-I_\sigma.
 \label{eq:approach-flow-balance}
\end{equation}
The equality is the fundamental theorem of calculus on each fiber,
followed by the exact facet routing.  No boundary contribution at
infinity is needed for an infeasible choice.

Let \(T\) be the total new mass over all choices and let \(O\) be
the total outgoing flow.  Starting from the normalized new-mass
distribution, the expected number of transitions is at most
\(O/T\), by telescoping the finite transition matrix on infeasible
choices.  The same bound increases by a factor of two if the initial
distribution is pointwise dominated by twice that distribution.  Directed
cycles cause no difficulty: the mass identity bounds the total
expected number of visits, rather than proving progress at every
individual move.

The use of global quantitative accounting to control local changes
was also motivated by the cycle-shift analysis of Hajiaghayi et
al.~\cite[Definition~4.11 and Lemma~4.12]{HajiaghayiEtAl2026GyoriLovasz}.
In the present geometric setting, the positive-flow identity bounds
expected visits through total flow and source mass.

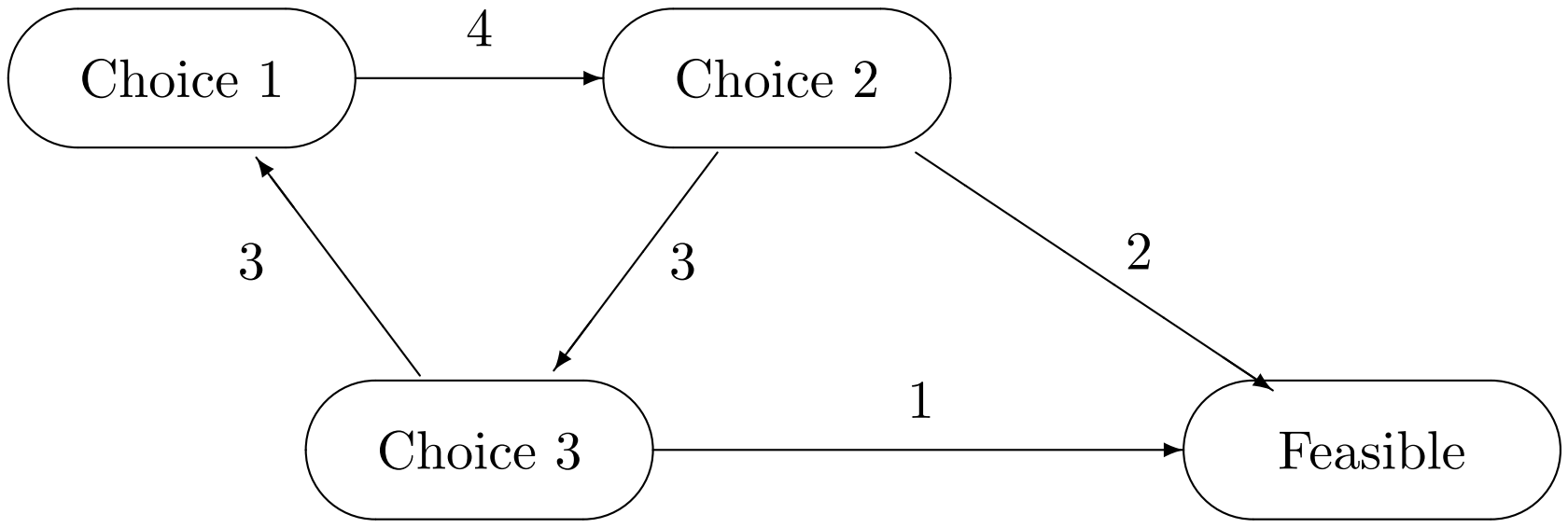
\begin{figure}[tbp]
\centering
\setlength{\unitlength}{1pt}
\begin{picture}(350,123)(0,-22)
 \put(50,75){\oval(70,28)}
 \put(170,75){\oval(70,28)}
 \put(110,0){\oval(70,28)}
 \put(290,0){\oval(76,28)}
 \put(50,75){\makebox(0,0){Choice 1}}
 \put(170,75){\makebox(0,0){Choice 2}}
 \put(110,0){\makebox(0,0){Choice 3}}
 \put(290,0){\makebox(0,0){Feasible}}
 \put(85,75){\vector(1,0){50}}
 \put(158,60){\vector(-3,-4){33}}
 \put(98,15){\vector(-3,4){33}}
 \put(198,60){\vector(3,-2){72}}
 \put(145,0){\vector(1,0){107}}
 \put(110,85){\makebox(0,0){4}}
 \put(151,38){\makebox(0,0){3}}
 \put(64,38){\makebox(0,0){3}}
 \put(243,40){\makebox(0,0){2}}
 \put(199,10){\makebox(0,0){1}}
\end{picture}
\caption{An illustrative flow with a directed cycle.  Each choice
receives one unit of new mass.  At each infeasible choice, the
outgoing edge numbers sum to one more than the incoming numbers.
The feasible choice has no outgoing edge.  Total outgoing flow is
thirteen and total new mass is four, so the flow argument bounds
the expected number of transitions from the normalized source by
thirteen fourths.  It does not require an improving potential at
every move.}
\label{fig:positive-flow-cycle}
\end{figure}

The main geometric estimate bounds this ratio by a polynomial.
It compares an absolute derivative of a clipped inverse coordinate
with an integral of convex capped potentials over all larger caps.
Moving one derivative onto the Gaussian density converts these second
derivatives into first moments.  The repeated-color mixed-volume bound then
controls those moments.  The dependence on the largest possible
inverse matrix enters through a logarithm of its norm.  Rational
determinant bounds make that logarithm polynomial in the input
encoding length.

\subsection{Sampling the initial choice}

The normalized new mass has a direct probabilistic description:
choose a distinguished color with probability proportional to its
covering constant and choose one of its labels uniformly, choose a
coordinate uniformly below the common cap, and sample an omitted
colorful choice with determinant weight at a shifted Gaussian
target.  The algorithm chooses the distinguished color uniformly;
the balanced covering constants make this initial distribution at most twice
the normalized new mass at every choice.  The chosen cap keeps the shift's corresponding
Gaussian mean vector within the unit ball.

To sample that omitted choice, assign independent Gaussian heights
to the vertices of its Gale triangles.  An edge of each lower
triangle subdivision determines a complementary original label.
The coarea formula gives the exact determinant weight of each such
selection.  Averaging over the heights turns this formula into a
mixed discriminant of positive semidefinite Hessians.  This is where
three vectors per color are especially useful: each selected Gale
edge contributes a rank-one matrix, and independence separates the
different colors.

We place this density on the upper hemisphere of a sphere using
homogeneous Gaussian lifts.  A direct Alexandrov--Fenchel argument
gives a Poincar\'e inequality for a reference density with two
identity matrix arguments.  Gaussian smoothing and a small Euclidean
ball give explicit curvature and derivative bounds.  The finite
sphere sampling construction of Chen and Liu~\cite[Appendix~B]{ChenLiuMixedVolumes2026}
then produces approximate reference samples.  A single bounded
rejection step recovers the original density on a retained chart;
the discarded chart mass is controlled by the inverse-coordinate
moment bound.  The lower hemisphere is excluded because a nonzero
Gaussian mean changes the distribution on labels there.

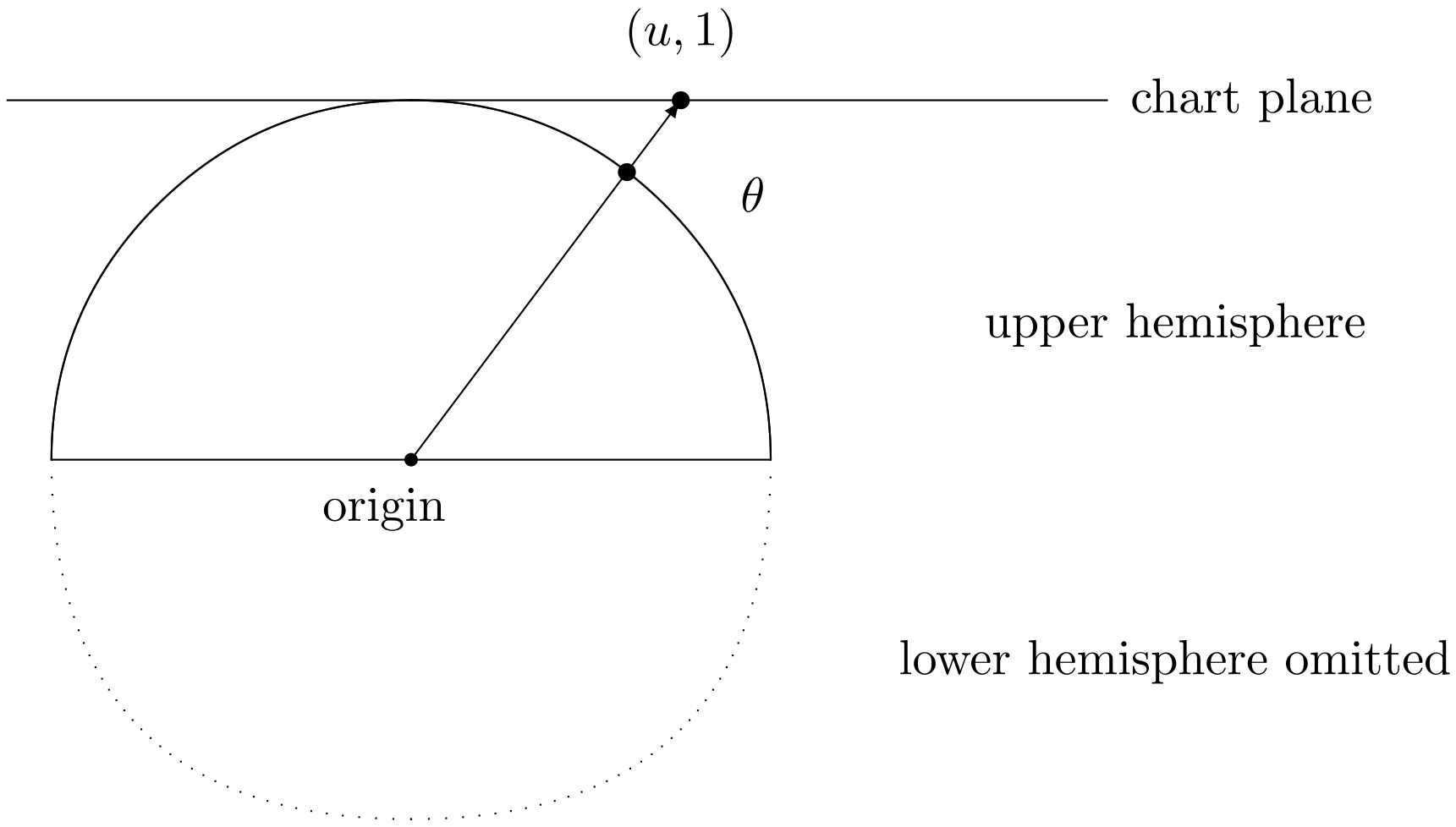
\begin{figure}[hbp]
\centering
\setlength{\unitlength}{1pt}
\begin{picture}(360,190)(0,-30)
 \qbezier(20,60)(20,93.137)(43.431,116.569)
 \qbezier(43.431,116.569)(66.863,140)(100,140)
 \qbezier(100,140)(133.137,140)(156.569,116.569)
 \qbezier(156.569,116.569)(180,93.137)(180,60)
 \qbezier[40](20,60)(20,-20)(100,-20)
 \qbezier[40](100,-20)(180,-20)(180,60)
 \put(20,60){\line(1,0){160}}
 \put(10,140){\line(1,0){245}}
 \put(100,60){\vector(3,4){60}}
 \put(100,60){\circle*{3}}
 \put(148,124){\circle*{4}}
 \put(160,140){\circle*{4}}
 \put(94,49){\makebox(0,0){origin}}
 \put(176,119){\makebox(0,0){\(\theta\)}}
 \put(160,155){\makebox(0,0){\((u,1)\)}}
 \put(287,140){\makebox(0,0){chart plane}}
 \put(270,90){\makebox(0,0){upper hemisphere}}
 \put(270,15){\makebox(0,0){lower hemisphere omitted}}
\end{picture}
\caption{A two-dimensional section of the chart used by the
initializer.  A ray from the origin determines both an upper
hemisphere direction and its affine chart point.  The finite distribution
is recovered on this upper chart; reflecting to the lower
hemisphere would also reverse the supplied Gaussian mean.}
\label{fig:upper-chart}
\end{figure}

For a chart coordinate \(u\) in the physical complementary space,
write \(\theta\) for its associated unit direction.  The chart is
\begin{equation}
                 \theta=\frac{(u,1)}{\sqrt{1+\|u\|^2}}.
 \label{eq:approach-upper-chart}
\end{equation}
The equality normalizes the ray through the affine point \((u,1)\);
its last coordinate is positive.  Figure~\ref{fig:upper-chart}
shows why one hemisphere suffices to represent all such coordinates.

Only the finite colorful choice is returned by this subroutine.
All Gaussian heights and continuous inverse coordinates are
integration variables or temporary numerical quantities.  A direct
first-order Gaussian estimator supplies the required smoothed
Hessians.  It includes the trace term required by homogeneous
smoothing.  Rational tangent coordinates introduce a Gram
determinant, which is retained explicitly.  The rational
mixed-discriminant approximation follows from Chen and Liu's
homogeneous common-bases counting theorem~\cite[Theorem~5.1]{ChenLiuCommonBases2026}.

\subsection{Finite computation and exact recovery}

Every transition integral is reduced to the ordinary volume of an
explicit convex set defined by rational linear and quadratic
inequalities.  An elementary rational Newton procedure rounds this
set to polynomial aspect ratio.  The volume algorithm of Lov\'asz
and Vempala~\cite{LovaszVempala2006} then supplies its relative value.
The computation uses a predetermined number of search steps and
predetermined numerical budgets.  Fresh conditional error bounds
couple the finite implementation to the ideal search over that
bounded horizon.

When the search finds a feasible perturbed choice, it recovers an
original-data certificate by exact polynomial arithmetic.  Regard
the perturbation size as a formal variable and form the signed
cofactor polynomials of the selected matrix.  Their first nonzero
coefficient vector has the same coherent sign as the cofactors at
the sufficiently small positive perturbation.  The polynomial
kernel identity implies that this coefficient vector lies in the
kernel of the unperturbed matrix.  Exact interpolation computes it,
the color splits are decoded in reverse order, and a final support
reduction shortens the original-point certificate.

One bounded attempt succeeds with probability at least three
quarters.  Repeating fresh attempts gives the high-probability and
Las Vegas guarantees stated in the introduction.  Approximation
affects the chance that an attempt finds a certificate; every
returned certificate is verified against the original rational
points.  The quantitative section expands every subroutine's cost
into a fixed polynomial in the internal dimension and the input
encoding length, and then substitutes
\eqref{eq:approach-dimension} to obtain the dependence on the number
of parts and the original dimension.

\section{Related work}

\paragraph{Colorful search and its complexity.}
B\'ar\'any introduced the colorful Carath\'eodory theorem in
1982~\cite{Barany1982}. B\'ar\'any and Onn developed its algorithmic
formulation and asked for a polynomial-time algorithm for the promised
search problem~\cite[Question~1.2]{BaranyOnn1997}. Their quantitative exact
algorithm is polynomial when a suitable inverse interior radius is
polynomially bounded; that is an additional geometric condition, not a
bound on the binary input length alone~\cite[Theorem~4.4]{BaranyOnn1997}.
Meunier, Mulzer, Sarrabezolles, and Stein placed the unrestricted colorful
Carath\'eodory problem in PPAD and PLS and transferred this containment to
Tverberg partitions and related geometric search
problems~\cite{MeunierEtAl2017}. Their result is an upper bound by these
classes, not a completeness theorem for the promised colorful problem.
Our theorem provides a randomized polynomial-time search algorithm with
an exact output certificate.

\paragraph{Exact and approximate Tverberg partitions.}
Sarkaria related Tverberg's theorem to colorful convexity through a
higher-dimensional construction; the real matrix formulation appears
already in his Remark~3, with credit to Onn~\cite{Sarkaria1992}.
B\'ar\'any and Onn explicitly gave the corresponding polynomial
reduction to colorful linear programming~\cite[Section~7]{BaranyOnn1997}.
We use this classical reduction and give the remaining search algorithm.

Several algorithms obtain fewer parts in exchange for substantially
faster running times. Mulzer and Werner gave deterministic approximation
algorithms that run in linear time in the number of points for each fixed
dimension, with a quasipolynomial dependence on the
dimension~\cite{MulzerWerner2013}. Har-Peled and Zhou obtained further
approximation algorithms, including algorithms polynomial in both the
number of points and the dimension~\cite{HarPeledZhou2021}. Their
weakly polynomial certificate-producing guarantee gives a number of
parts of order the number of input points divided by the square of the
dimension and a logarithmic factor. These methods address useful fast
approximation regimes. Our result instead reaches the sharp Tverberg
threshold and accounts for the full bit cost; it does not claim to improve
their practical running-time bounds.

The November 2026 version of Dutta and Pisula gives randomized algorithms
for near-optimal centerpoints and for colorful search with additional
colors~\cite{DuttaPisula2026v1}. In its colorful theorem, let $m$ denote
the number of colors. Its hypothesis is
\begin{equation}\label{eq:related-excess-colors}
  m\ge 6(d+1)d\log\bigl(6(d+1)^2\bigr).
\end{equation}
This is the explicit sufficient number of colors in their Theorem~4;
each color has a number of points linear in the dimension, and the
input includes convex representations of the origin in the
individual colors. Their theorem therefore concerns a different range
from the sharp $d+1$ colors treated here. Their Lemma~3 also gives
Tverberg partitions by random coloring when the input size has an
additional factor depending on the number of requested parts.

\paragraph{Geometric approximation and centerpoints.}
No-dimensional Tverberg theorems allow the convex hulls of the parts to
meet a common small ball instead of requiring a common point. Choudhary
and Mulzer gave deterministic algorithms for this relaxation by extending
Sarkaria's method~\cite{ChoudharyMulzer2022}. Har-Peled and Robson later
obtained a randomized linear-time construction, and a deterministic
construction with an additional logarithmic factor, with part sizes
depending on the relative ball radius rather than the
dimension~\cite{HarPeledRobson2024}. These guarantees deliberately permit
geometric error. The certificate in our theorem is an exact common point
for the original rational data.

For centerpoints, Cherapanamjeri gave a polynomial-time algorithm for an
approximate point of depth proportional to the reciprocal of the
dimension~\cite{Cherapanamjeri2024}. His guarantees concern a Gaussian
smoothed distribution or a geometric relaxation of the relevant
halfspaces, with running time polynomial in the inverse geometric
accuracy. This is distinct from an exact point of the guaranteed depth
for the original data. An exact Tverberg certificate supplies a depth
lower bound without needing to solve the generally difficult problem of
evaluating the depth of an arbitrary proposed point.

\paragraph{Gale transforms, mixed volumes, and sampling.}
Adiprasito, Brinkmann, Padrol, Pat\'ak, Pat\'akov\'a, and Sanyal developed
colorful Gale transforms to relate colorful configurations to Minkowski
sums and their faces~\cite{AdiprasitoEtAl2019}. Their framework identifies
the underlying geometric representation relevant to our complementary
minor formulas. We additionally need determinant-weighted sums,
quantitative mixed-volume balance, and a vector field whose induced
flow controls the search cost.

The complexity of mixed-volume computation has its own long history;
Dyer, Gritzmann, and Hufnagel established fundamental hardness and
approximation results~\cite{DyerGritzmannHufnagel1998}. Our algorithm uses
the recent approximation and sampling machinery of Chen and
Liu~\cite{ChenLiuMixedVolumes2026,ChenLiuCommonBases2026}.
These are substantive algorithmic dependencies. We make the required
oracle guarantees, rounding, positive-semidefinite matrix encoding, and
finite-precision interfaces explicit. The new search argument is the
reduction from colorful feasibility to a balanced geometric source and
its bounded expected transition count; the paper does not reattribute
the external counting and sampling theorems to that argument.

\section{Exact reductions to centered triples}
\label{sec:reductions}

The search theorem proved in Section~\ref{sec:complete-algorithm}
takes one more color than the ambient dimension, with three rational
vectors in each color and with each triple summing to zero.  Its output
selects one vector per color and supplies a nonzero nonnegative rational
dependence on the original vectors.  This section reduces arbitrary
numbers of parts and arbitrary finite color classes to that problem.
The reduction is deterministic and invokes the triple algorithm once.

\subsection{Splitting a centered color}

Let \(D\) be a nonnegative integer and \(m\) an integer of at least four.
Let \(a_1,\ldots,a_m\) be vectors in \(\mathbb{Q}^D\) whose sum is zero.  Define two replacement colors in one additional coordinate as follows,
with \(k\) indexing the old labels from three through \(m\):
\begin{equation}
\begin{aligned}
 T_1&=(a_1-a_2,-(m-2)),\\
 T_2&=(a_2-a_1,-(m-2)),\\
 T_3&=(0,2(m-2)),
\end{aligned}
\qquad
\begin{aligned}
 U_0&=(a_1+a_2,m-2),\\
 U_k&=(a_k,-1)\quad(3\le k\le m).
\end{aligned}
\label{eq:TR1}
\end{equation}
The first equality defines the first vector of the new triple.
The second defines its opposite physical difference, and the third
defines its vector on the new coordinate axis.  The fourth defines
the first vector of the remaining color, and the fifth defines each
of its other vectors.  The lower index bound starts at the third
original entry; the upper bound stops at its last entry.
Embed every other color with zero in the
new coordinate.  The new triple sums to zero because its physical
differences and its three heights cancel separately.  The remaining
color also sums to zero: its physical sum is the original sum, and
its positive height is the number of its negative unit heights.

\begin{lemma}[Exact decoding of a split]
\label{lem:split-decoder}
Every nonnegative colorful dependence after this replacement decodes
to a nonnegative colorful dependence before the replacement.  A nonzero
dependence remains nonzero.  Conversely, every nonnegative colorful dependence before the
replacement has a nonnegative colorful lift after it.
\end{lemma}

\begin{proof}
Write \(\lambda\) and \(\mu\) for the weights of the selected
vectors of the new triple and remaining color, respectively.  Their
heights are nonzero and all other colors have zero height.  Thus the
new coordinate implies that either both weights vanish or both are
positive.  In the zero case, choose any original label with zero
weight.  In the positive case, the two heights must have opposite
signs.  The complete list of possibilities is
\begin{equation}
\begin{aligned}
\text{selected vectors}&\quad\text{height equation}&
\text{physical contribution}&\quad\text{original label, weight}\\
T_1,U_0&\quad\lambda=\mu&2\lambda a_1&\quad(1,2\lambda)\\
T_2,U_0&\quad\lambda=\mu&2\lambda a_2&\quad(2,2\lambda)\\
T_3,U_k&\quad\mu=2(m-2)\lambda&\mu a_k&\quad(k,\mu),\quad3\le k\le m.
\end{aligned}
\label{eq:TR2}
\end{equation}
The first row's equality cancels its two opposite heights.
The second row's equality cancels those same heights for the other
physical difference.  The last row's equality cancels the positive
triple height against the negative unit height.  Its lower index
bound starts at the third original label, and its upper bound stops
at the last.  Substituting these height equalities into the physical
coordinates gives the displayed contributions; in the last row the
triple's selected vector has zero physical component.
All other pairs have heights of the same sign, and so cannot have
positive weights.  The last column therefore preserves all physical
equations and is positive precisely when the two replaced weights
are positive.  This proves exact decoding and preservation of
nontriviality, including degenerate original vectors.

For the converse, an original weight \(w\) on the first or second
label is lifted using the corresponding first or second triple vector
and the zeroth remaining vector, each with weight \(w/2\).
An original weight on any later label is lifted using its remaining
vector with weight \(w\) and the third triple vector with weight
\(w/[2(m-2)]\).  Direct substitution into the height and physical
coordinates proves both cases.
\end{proof}

\subsection{Dimensions and encoding length}

Let \(r\) be an integer of at least three.  Begin with \(D+1\)
centered colors, each containing \(r\) vectors.  After each split order the remaining
color as its zeroth vector followed by the still unused original
vectors.  A color with \(r\) entries becomes \(r-2\) triples and
creates \(r-3\) new coordinates.  Let \(n\) denote the number of
final triples and let \(N\) denote their dimension.  Then
\begin{equation}
 n=(r-2)(D+1),\qquad
 N=D+(D+1)(r-3)=n-1.
\label{eq:TR3}
\end{equation}
The first equality counts the triples.  The second adds the auxiliary
coordinates, and the last substitutes the first expression.  The
number of colors therefore stays one larger than the dimension.
Auxiliary coordinates for different original colors are disjoint.

Clear the original denominators once by a common positive integer,
and let \(H\) bound the magnitudes of the resulting integer entries.
In the stated ordering, the first vector of each remaining color is
a prefix sum of the original vectors.  Every completed triple has
physical coordinates given by such a prefix minus the next vector,
its negative, or zero.  Thus physical magnitudes are at most \(rH\).

The auxiliary coordinates have a separate small bound.  For a
remaining color with \(m\) entries, its first vector has height
\(m-1\) in every older auxiliary coordinate and its other vectors
have height negative one.  Merging the first two entries makes the
new first height \(m-2\).  Their difference has old height
\(m\), while the new heights in \eqref{eq:TR1} have magnitude at most
\(2(m-2)\).  Induction therefore bounds every auxiliary entry by
\(2r\) in absolute value.  The construction uses a polynomial
number of integer additions and creates a polynomial-size array.

If the final dimension is zero, every selected vector is zero and
one positive weight suffices.  If it is one, either a color contains
zero, giving the same immediate certificate, or each of the two
centered colors contains both signs.  Select a negative entry from
one color and a positive entry from the other and normalize their
opposite magnitudes to obtain a nonnegative dependence.  For final
dimension at least two, apply the triple algorithm to this array.
Decode its exact
original-array certificate in reverse order of the splits, using
Lemma~\ref{lem:split-decoder}.  Clear one common positive denominator
of the returned weights before reversing the splits.
Each step copies or doubles an
integer weight and deletes one auxiliary coordinate.
For an original color index \(i\) from one through \(D+1\) and
an original vector index \(j\) from one through \(r\), let
\(a_{i,j}\) denote that vector.  Let \(\sigma_i\) and \(w_i\)
be the returned original label and weight of color \(i\),
and let \(W\) be the total returned weight.  They satisfy
\begin{equation}
 \sum_{i=1}^{D+1}w_i a_{i,\sigma_i}=0,
 \qquad W=\sum_{i=1}^{D+1}w_i>0.
\label{eq:TR4}
\end{equation}
The first sum starts at color one to include every original color.
The vector equality follows from the physical equations preserved by
every split.  The next equality defines their total weight.  Its sum
also starts at color one to include every original weight.  The strict
inequality follows from nontriviality and nonnegativity.
Divide once by this positive sum to normalize.  Bit lengths increase
by at most the number of splits before normalization.  This proves
that the entire reduction and decoder have polynomial bit complexity.

\subsection{Sharp Tverberg partitions for arbitrary numbers of parts}

Let \(p_1,\ldots,p_M\) be the rational input points in dimension
\(d\), and let \(r\) be the requested number of parts.  Put
\(n_0=(r-1)(d+1)+1\), which defines the sharp input threshold, and assume
\begin{equation}
                              M\ge n_0.
\label{eq:TR5}
\end{equation}
This inequality is the existence promise on the input size.  One part
is immediate.  In dimension zero, every point is the unique point of
that space and any partition into the requested nonempty parts works.
For two parts, an exact affine dependence among the first \(d+2\)
points yields Radon's partition: the dependence has both signs because
its coefficients sum to zero, and normalizing its positive and negative
parts gives the two convex representations.

Dimension one also admits a direct deterministic construction for
every number of parts.  Sort the first \(2r-1\) input points and
choose their median as the common point.  Make the median a singleton
part and pair the entries before the median in sorted order with
the entries after it.  Each pair's interval contains the median,
including when values coincide, so there are
\(r\) nonempty parts with the required common point.  The two
endpoint weights are the opposite distances from the median divided
by the interval length.  If the endpoints coincide, give one endpoint
weight one and the other weight zero.  These weights are rational,
nonnegative, and sum to one.  Exact rational comparisons and
arithmetic make this construction deterministic in polynomial time.

For the remaining cases use the first \(n_0\) points.
Let \(i\) range over their indices from one through \(n_0\),
and let \(j\) range over the part labels from one through \(r\).
Let \(e_1,\ldots,e_{r-1}\) be the standard coordinate vectors in
\(\mathbb{Q}^{r-1}\), and define
\begin{equation}
 t_j=e_j\ (1\le j<r),\qquad
 t_r=-\sum_{j=1}^{r-1}e_j,\qquad
 a_{i,j}=(1,p_i)\otimes t_j.
\label{eq:TR6}
\end{equation}
The first equality assigns the coordinate vector to its label.
The lower index bound starts at label one, and the strict upper
bound excludes the final label.  The next equality defines the
last vector so that the sum is zero.  Its sum starts at one to
include all preceding coordinate vectors.  The last equality is Sarkaria's tensor
construction, making one centered color per input point
\cite{Sarkaria1992,BaranyOnn1997}.  These colors live in dimension
\((r-1)(d+1)\), one smaller than their number.  Let \(N\) be the
resulting triple dimension.  Formula \eqref{eq:TR3} then gives
\begin{equation}
                  N=(r-2)\bigl((r-1)(d+1)+1\bigr)-1.
\label{eq:TR7}
\end{equation}
The equality substitutes the tensor dimension in the split count.
For three parts this dimension is \(2(d+1)\); no split is needed.
For arbitrary \(r\), its growth is quadratic in the number of
parts and linear in the original dimension.

Run the centered-triple algorithm, remove its perturbation by the
exact decoder below, and reverse the splits.  Normalize the decoded
tensor weights so that their sum is one, and let \(w_i\) denote
the normalized weight of retained point \(i\).  For each label \(j\),
let \(I_j\) be the set of point indices with that label, and let
\(b_j\) be the sum of their weighted homogenized points.  The
tensor equation states that every \(b_j\) equals \(b_r\), by
the independent coordinates of the tensor's second factor.  Their
first coordinates sum to one, so each is \(1/r\).  In particular
every part contains a positive weight and is nonempty.  Define the
convex coefficients and common point by
\begin{equation}
 \lambda_i=rw_i,\qquad
 z=r\sum_{i\in I_j}w_i p_i\quad(1\le j\le r).
\label{eq:TR8}
\end{equation}
The first equality rescales each part's total weight to one.  The
second defines the same point for every part, by equality of the
physical coordinates of the \(b_j\).  The lower label bound starts
at the first part, and the upper bound includes the final part.
The summation selects precisely the indices in the indicated part.  Assign
unused input points to any parts with zero coefficients.  Check all
coefficient signs, part sums and point equations on the original
rational input before returning.  The certificate is exact regardless
of any inaccurate numerical estimates earlier in the computation.

The resource theorem in Section~\ref{sec:complete-explicit-resource-bound}
quantifies the resulting dependence on \(r,d\) and the input bits.
Its high-probability and Las Vegas guarantees transfer through this
deterministic reduction without any further random call.

\subsection{From arbitrary color classes to centered triples}

The triple algorithm also solves the general rational colorful
Carath\'eodory problem.  The reduction uses positive rescaling within
each color and the same color-splitting construction used for Tverberg
partitions.  In particular, it does not need an excess of colors over
the dimension.

\begin{theorem}[Rational colorful Carath\'eodory]
Let \(d\) be a nonnegative integer, and let
\(C_1,\ldots,C_{d+1}\) be nonempty finite lists of rational points
in \(\mathbb{Q}^d\).  Suppose the origin belongs to the convex hull
of each list.  The exact centered-triple theorem in every
dimension at least two implies that one can find one point from each list,
together with a rational convex combination of those selected points
equal to the origin, by a Las Vegas algorithm whose expected number
of bit operations is polynomial in the complete binary input length.
The conclusion follows from the polynomial reduction and exact
decoder proved below, followed by Theorem~\ref{thm:centered-triple-search}.
Apart from reading the rational encoding of the requested failure
probability, its bounded version has only an additional logarithmic
factor in the inverse probability, by the independent-attempt
construction in Section~\ref{sec:complete-algorithm}.
\end{theorem}

Lists retain their color labels even when points in the same or
different colors have identical coordinates.  Thus the conclusion
also covers repeated points and lower-dimensional color classes.

\begin{proof}
If one color contains the origin as an input point, select that
point and arbitrary points from every other color.  Give the origin
coefficient one and the other points coefficient zero.  This is an
exact certificate.  The case of dimension zero is included here.

In dimension one, if the previous case does not apply, every color
contains both a negative and a positive point, because its convex
hull contains the origin but none of its points is the origin.
Choose a negative point \(u\) from the first color and a positive
point \(v\) from the second.  Define their coefficients by
\begin{equation}
        \lambda_1=\frac{v}{v-u},\qquad
        \lambda_2=\frac{-u}{v-u}.
        \label{eq:CC1}
\end{equation}
The first equality defines the coefficient for the negative point;
the second defines the coefficient for the positive point.  Both are
positive by the chosen signs; their sum is one by addition, and
their weighted sum of \(u,v\) is zero by cancellation.

Henceforth the dimension is at least two and no input color contains
the origin.  For each color, solve the rational linear feasibility
problem expressing the origin as a convex combination of that color.
Obtain a basic feasible solution, or apply exact Carath\'eodory
support reduction to any rational feasible solution.  Delete its
zero coefficients.  For color \(i\), let \(m_i\) be the number
of retained points.  Denote those points by
\(p_{i1},\ldots,p_{im_i}\) and their coefficients by
\(c_{i1},\ldots,c_{im_i}\).  Use the point index \(j\) from one
through \(m_i\) in the following relations:
\begin{equation}
 2\le m_i\le d+1,\qquad
 c_{ij}>0,\qquad
 \sum_{j=1}^{m_i}c_{ij}=1,\qquad
 \sum_{j=1}^{m_i}c_{ij}p_{ij}=0.
 \label{eq:CC2}
\end{equation}
The lower support bound holds because no retained input point is
the origin.  The upper bound is the basic-feasible-solution support
bound for the \(d+1\) affine constraints, or Carath\'eodory's
theorem.  Positivity is the consequence of deleting zero
coefficients.  The first sum starts with the first retained point
and ends with the last.  Its value is one by the normalization
constraint of the feasibility problem.  The second sum has the
same point range.  Its zero value is the vector constraint
representing the origin.

Define a centered list by positive rescaling:
\begin{equation}
              a_{ij}=c_{ij}p_{ij},\qquad
              \sum_{j=1}^{m_i}a_{ij}=0.
              \label{eq:CC3}
\end{equation}
The first equality defines each rescaled point.  The sum starts
with the first retained point and includes the whole color.
Its zero value substitutes the rescaling definition into the
vector equation in \eqref{eq:CC2}.
Store with each rescaled point its
original label and its positive rational scaling factor.

For a centered pair with entries \(a,b\), use the triple
\begin{equation}
                         (a/2,\ a/2,\ b).
                         \label{eq:CC4}
\end{equation}
Its sum is zero because the original pair sums to zero.  Both
copies of the first entry retain the original label of \(a\),
with its scaling factor divided by two.  The third entry retains
the label and scaling factor of \(b\).  Thus every selected entry
still represents a positive multiple of one original input point.

Let \(r_i\) be the resulting size of color \(i\).  Then
\begin{equation}
              r_i=\max\{3,m_i\},\qquad
              3\le r_i\le d+1.
              \label{eq:CC5}
\end{equation}
The equality expresses exactly the pair replacement.  The lower
bound follows because every resulting color has at least three
entries.  The upper bound uses \eqref{eq:CC2} and the fact that \(d+1\)
is at least three in the standing dimension range.

Apply the centered color split \eqref{eq:TR1} repeatedly to each color
having more than three entries.  The construction and its
solution-preserving proof do not require equal initial color
sizes.  Let \(K\) be the number of final triples and let \(D\)
be their ambient dimension.  Counting one additional color and
coordinate for each split gives
\begin{equation}
 K=\sum_{i=1}^{d+1}(r_i-2),\qquad
 D=d+\sum_{i=1}^{d+1}(r_i-3)=K-1,\qquad
 d+1\le K\le(d+1)(d-1).
 \label{eq:CC6}
\end{equation}
The first equality uses the fact that splitting a color with
\(r_i\) entries produces \(r_i-2\) triples.  Its sum starts
with the first original color and includes them all.  The second
equality adds the auxiliary coordinates to the original dimension.
Its sum uses that same complete color range.  The third equality
substitutes the first count and the number of original colors.
For the lower inequality, each summand defining \(K\) is at
least one.  For the upper inequality, each is at most \(d-1\),
by \eqref{eq:CC5}.  In particular the final
dimension is at least two, so the centered-triple theorem applies.

Run the Las Vegas variant of that theorem on the rational triple
instance.  It returns with probability one and has polynomial
expected cost.  Its verified output consists of
an exact dependence on the unperturbed triple columns after its
internal perturbation is removed.  Decode all splits in reverse
order using \eqref{eq:TR2}.  This gives one selected rescaled point from
each original color and nonnegative rational weights, not all
zero, whose weighted sum is the origin.  Repeated labels from
\eqref{eq:CC4} cause no difficulty because only one entry of that triple
is selected.
For the bounded version, use the prescribed independent-attempt cap
instead and propagate its failure report; all subsequent steps are
deterministic and apply only to a returned verified dependence.

For each original color \(i\), let \(p_i\) be the selected
original point, \(s_i\) its stored positive scaling factor, and
\(w_i\) its decoded nonnegative weight.  Define
\begin{equation}
        H=\sum_{i=1}^{d+1}w_i s_i,\qquad
        \lambda_i=\frac{w_i s_i}{H}.
        \label{eq:CC7}
\end{equation}
The first equality defines the positive normalizing constant:
every scaling factor is positive and at least one decoded weight
is positive, and the sum ranges over all original colors.
The second equality defines the final rational coefficient by
dividing the original-point weight by that constant.  Consequently
\begin{equation}
        \lambda_i\ge0,\qquad
        \sum_{i=1}^{d+1}\lambda_i=1,\qquad
        \sum_{i=1}^{d+1}\lambda_i p_i=0.
        \label{eq:CC8}
\end{equation}
The inequality follows from the signs in \eqref{eq:CC7}.  The first sum
includes every original color, starting with the first.  Its value
is one by normalization in \eqref{eq:CC7}.  The second sum uses the same
color range.  Its zero value is the decoded centered dependence
divided by \(H\).
These relations are checked exactly on the original rational
input before returning the answer.

Rational linear programming and support reduction have polynomial
bit complexity.  A basic feasible solution has polynomial binary
length, as follows from determinant bounds for rational linear
systems.  Positive rescaling and the pair replacement preserve
polynomial encoding length.  Formula \eqref{eq:CC6} bounds the number of
splits and the final dimension polynomially in the original
dimension.  The prefix-sum order in \eqref{eq:TR1} bounds all constructed
coordinates by a polynomial number of additions of retained
entries, and its decoder copies or doubles weights.  The final
normalization \eqref{eq:CC7} also has polynomial bit cost.  Thus the sole
randomized call has an explicitly constructed input of polynomial
length, and its expected polynomial bit bound transfers to the
complete reduction.  Exact final verification preserves the
Las Vegas guarantee.
\end{proof}

\subsection{Certified centerpoints}\label{sec:certified-centerpoints}
For a nonempty collection of $M$ input points in dimension $d$,
an exact centerpoint is a point
contained only in closed halfspaces that contain at least
$\lceil M/(d+1)\rceil$ input points. For a nonempty input, choose
\begin{equation}\label{eq:intro-centerpoint-parts}
  r=\left\lceil M/(d+1)\right\rceil.
\end{equation}
This chooses the number of Tverberg parts needed to certify the
centerpoint bound. Its sharp point threshold is at most $M$, by the
defining property of the ceiling. If only one part is needed, any input
point is already a centerpoint. Otherwise, the Tverberg algorithm gives
an exact centerpoint with the same randomized polynomial-time guarantees.
Every closed halfspace containing its common point meets each part:
if it missed a part, that part's convex hull would lie in the
complementary open halfspace. Disjointness of the parts supplies the
required count. The partition and convex coefficients are an exact
certificate of this depth bound.

\subsection{Leading cofactors give exact original certificates}
\label{sec:leading-cofactor-decoder}

The centered generic perturbation admits a direct exact decoder.
Its first nonzero cofactor coefficient vector supplies the
original-data certificate by exact polynomial arithmetic.

\paragraph{Integral input and one perturbation parameter.}
Let \(N\) be the positive dimension of the centered-triple instance;
its colors are indexed from one through \(N+1\), and each color has
labels zero, one, and two.  Clear its original denominators once by
one positive integer.  This common row scaling preserves all
nonnegative kernel equations.  Let \(D_0\) denote any selected
\(N\)-by-\((N+1)\) matrix in this integer instance, whose
entries have magnitude at most a supplied positive integer \(U_0\).
For a color index \(i\) and a label index \(e\) from zero through two,
define a Vandermonde column \(v_i\),
three scalar coefficients \(\alpha_e\), and a common entry bound
\(V\) by
\begin{equation}
 v_i=(1,i,\ldots,i^{N-1})^{\top},\qquad
 (\alpha_0,\alpha_1,\alpha_2)=(1,1,-2),\qquad
 V=(N+1)^{N-1}.
 \label{eq:LC1}
\end{equation}
The first equality defines the column of successive powers of the
color index.  The second defines three nonzero coefficients whose
sum is zero.  The third bounds every such power because the color
index is at most \(N+1\).
Define the selected perturbation column by \(W_i=\alpha_e v_i\).
This equality assigns its label's coefficient to the fixed color
column.  For a row index \(j\), it satisfies \(|W_{ji}|\le2V\).
The inequality uses the absolute coefficient bound two and the
power bound \(V\).  Every color remains centered because its three
coefficients sum to zero.  Write \(W\) for the matrix of these
selected columns, and let \(z\) be a formal variable.
Define an integer coefficient bound \(A_0\), an integer exponent
\(p\), and the positive perturbation size \(\vartheta\) by
\begin{equation}
 A_0=N!(U_0+2V)^N,\qquad
 p=\min\{j\in\mathbb{Z}_{\ge1}:2^j\ge4A_0\},\qquad
 \vartheta=2^{-p}.
 \label{eq:LC2}
\end{equation}
The first equality defines the determinant coefficient bound.
The second defines the least admissible exponent.  Its range
restricts candidates to positive integers.  Its inequality requires
their power of two to dominate four times the coefficient bound.
The last equality defines the reciprocal
dyadic perturbation.  The exponent is found by integer length and
comparisons.
It satisfies
\(p=O(N[\log(U_0+1)+N\log(N+1)])\).
This bound takes the binary logarithm of the defining expression
for \(A_0\), using the factorial bound and the definition of \(V\).
The coefficient bound is at least \(2V\), directly from its
definition.  The perturbation therefore changes every entry by
at most one quarter.  Thus numerical entry magnitudes remain at
most \(U_0+1\).

For every colorful omitted square, its determinant polynomial
in \(z\) has integer coefficients and degree exactly \(N\).
Its highest-degree coefficient is a nonzero Vandermonde
determinant times the product of the selected \(\alpha_e\)'s.
The sum of the absolute values of all its coefficients is at
most \(A_0\): expand the determinant by permutations and,
for each product of \(N\) affine entries, bound the sum of
absolute coefficients by \((U_0+2V)^N\).

Let \(k\) be its smallest nonzero coefficient degree, and write
the polynomial as \(z^k(a_k+a_{k+1}z+\cdots+a_Nz^{N-k})\).
The coefficients are integers, so \(|a_k|\ge1\).
The inequality uses that this coefficient is nonzero by the
definition of \(k\).  Its remaining terms satisfy
\begin{equation}
 \left|\sum_{j>k}a_j\vartheta^{j-k}\right|
      \le\vartheta\sum_{j>k}|a_j|
      \le\vartheta A_0\le\tfrac14.
 \label{eq:LC3}
\end{equation}
The first sum contains precisely the degrees above the first nonzero
coefficient. The first inequality is the triangle inequality followed by the
bound of every positive power of \(\vartheta\) by \(\vartheta\);
the preceding index condition gives those positive powers.
The second sum retains exactly the same higher degrees.
The next inequality uses the coefficient absolute-sum bound \(A_0\).
The last inequality uses the selected exponent in \eqref{eq:LC2}.
Therefore its value at \(\vartheta\) is nonzero and has the sign
of \(a_k\).  This proves simultaneous genericity and leading
sign preservation for every colorful choice without enumerating them.

\paragraph{Exact decoding of a successful colorful choice.}
Let a feasible colorful choice, meaning one with a nonzero nonnegative
linear dependence, be returned for the generic instance, possibly
after arbitrary positive whole-color scaling.  For its unscaled
selected columns, define \(D(z)=D_0+zW\).
This equality forms the formal perturbation of the original matrix.
Write \(D(z)_{-i}\) for the square matrix obtained by deleting
column \(i\).  Define the signed cofactor polynomials and their
column vector by
\begin{equation}
 c_i(z)=(-1)^{i-1}\det D(z)_{-i},\qquad
 c(z)=(c_1(z),\ldots,c_{N+1}(z))^{\top}.
 \label{eq:LC4}
\end{equation}
The first equality defines the signed determinant after deleting
column \(i\); the second stacks these polynomials in color order.
The polynomial identity \(D(z)c(z)=0\) follows by Laplace
expansion with a repeated row.  It applies componentwise in the
physical row coordinates.  Every cofactor at the selected positive
perturbation is nonzero by \eqref{eq:LC3}.  Hence the selected matrix has rank
\(N\), and its kernel is the line spanned by this cofactor vector.
Feasibility makes all its coordinates have one coherent sign after
one common orientation.  Positive color scaling multiplies
\(c_i(\vartheta)\) by the positive product of all other color
scales, so it cannot change this sign condition.

Let \(k\) be the minimum order of vanishing at zero among the
\(N+1\) cofactor polynomials.  For a polynomial \(f\), write
\([z^j]f(z)\) for its coefficient of degree \(j\), and apply this
notation coordinatewise to polynomial vectors.  A negative-degree
coefficient means zero.  Define the integer vector \(w\) by
\begin{equation}
                         w=[z^k]c(z).
 \label{eq:LC5}
\end{equation}
The equality extracts the lowest nonzero coefficient vector.
At least one coordinate is nonzero by the definition of \(k\).
Every nonzero coordinate
is the first nonzero coefficient of its cofactor polynomial;
\eqref{eq:LC3} gives it the same coherent sign as the corresponding
\(c_i(\vartheta)\).  Orient once so that \(w\ge0\).
This inequality is possible because all its nonzero coordinates
have that same sign.
All coefficient vectors of degrees below \(k\) vanish.
Taking degree \(k\) in the cofactor identity consequently gives
\begin{equation}
                 D_0w+W[z^{k-1}]c(z)=D_0w=0,
                 \qquad w\in\mathbb{Z}_{\ge0}^{N+1}\setminus\{0\}.
 \label{eq:LC6}
\end{equation}
The first equality uses the vanishing coefficient vector below
degree \(k\), with the stated negative-degree convention covering
the constant term.  The second is the coefficient of degree \(k\)
in the polynomial cofactor identity.  The final membership states
integer coefficients, the common nonnegative orientation, and the
nonzero vector selected in \eqref{eq:LC5}.  Thus \eqref{eq:LC5} is an exact certificate on
the original integer triple columns, including arbitrary rank deficiencies
of \(D_0\).  The parameter \(z=0\) specifies the original
input.  The coefficient extraction remains exact there even when
the selected original matrix is singular.

\paragraph{Finite interpolation algorithm.}
Use the integer evaluation points
\(t=0,1,\ldots,N\).  This range gives the consecutive
\(N+1\) values needed for degree-\(N\) interpolation.
Evaluate each cofactor polynomial exactly at those points.
Use integer elimination with exact divisions and row pivoting to
compute each determinant.
A singular evaluated matrix
simply gives determinant zero.  The matrix entries have
magnitude at most \(U_0+2NV\).  Put
\begin{equation}
 b_0=1+\lceil\log_2(U_0+1)\rceil
                   +N\lceil\log_2(N+1)\rceil.
 \label{eq:LC7}
\end{equation}
The equality defines a bit bound by adding the original-entry
length and the length of a Vandermonde power, together with one
constant bit allowance.
Each evaluated matrix entry has \(O(b_0)\) bits, and each
minor and determinant has \(O(Nb_0)\) bits by the determinant
expansion.  Integer elimination with exact divisions takes \(O(N^3)\)
arithmetic operations on integers of that length.  Schoolbook
integer arithmetic therefore bounds one determinant by
\(\widetilde{O}(N^5b_0^2)\) bit operations.  There are
\((N+1)^2\) such determinants, for total cost
\(\widetilde{O}(N^7b_0^2)\).

For a polynomial \(f\), define its forward difference by
\(\Delta f(t)=f(t+1)-f(t)\).
The equality subtracts adjacent integer values.  For a nonnegative
integer \(j\), let \(\Delta^j\) denote its \(j\)-fold iteration, with zeroth
iterate the identity.  For each integer \(j\) from zero through
\(N\), define the generalized binomial polynomial and recover
the cofactor by the following interpolation formula:
\begin{equation}
 \binom zj=\frac{\prod_{a=0}^{j-1}(z-a)}{j!},\qquad
 c_i(z)=\sum_{j=0}^N\Delta^jc_i(0)\binom zj.
 \label{eq:LC8}
\end{equation}
The first equality defines the binomial polynomial by its falling
product. Its product enumerates the integer roots from zero through
one less than its degree; at degree zero the empty product is one.
The second equality is
the interpolation identity for a polynomial of degree at
most \(N\).  Its sum runs through all those degrees, and each
forward difference at zero uses only the available integer values.
The forward-difference table uses only additions and
subtractions; its entries have \(O(Nb_0)\) bits because a
\(j\)-th difference is a signed sum with total coefficient
mass \(2^j\).  Use the single common denominator \(N!\)
for all binomial polynomials in \eqref{eq:LC8}.  The falling product is
\(\prod_{a=0}^{j-1}(z-a)\), with its index enumerating the
integer roots from zero through one less than its degree.
Its coefficient absolute sum is at most \(j!\): multiplying
the coefficient absolute sums of its linear factors gives the
product of the unit shifts of those roots.  The factor
\(N!/j!\) has \(O(N\log(N+1))\) bits.  Hence
every interpolation integer has \(O(Nb_0)\) bits.  Forming
all difference tables and all coefficients uses \(O(N^3)\)
arithmetic operations on such integers, which is dominated
by the determinant cost.  The final divisions by \(N!\)
are exact, since the original determinant polynomials have
integer coefficients.

Find the least degree with a nonzero coefficient vector,
orient it, and verify \eqref{eq:LC6} by exact rational arithmetic before
accepting it.  The returned weights have \(O(Nb_0)\) bits
per coordinate, since their magnitudes are at most \(A_0\).
All loops and bit lengths just described are fixed bounds on
every execution.  Applying the integer split decoder only
copies or doubles weights; it can therefore be performed
before normalization, with at most \(O(N)\) additional
bits per weight over all splits.  The subsequent original
coordinate support reduction supplies the shorter certificate
bound \eqref{eq:OC5}--\eqref{eq:OC9}, independent of the triple dimension.

\section{Covering sums and moments of inverse coordinates}
\label{sec:covers-and-moments}

The search will use two kinds of information about a colorful choice:
its determinant and the coordinates obtained by inverting its selected
matrix. This section relates the sums of determinants to mixed volumes,
then controls the first moments and derivatives of the inverse
coordinates. The mixed-volume representation supplies the balance needed
for the search; convexity of the moment functions supplies the Gaussian
estimates. All statements allow coincident facet hyperplanes. The Gale
bodies may be lower dimensional.

\subsection{Complementary Gale cells and covering sums}

Let $n$ and $N$ be positive integers. There are $n$ colors, with labels
zero, one, and two in each color. For each color index $i$ from one
through $n$, let $d_{i0},d_{i1},d_{i2}$ be real columns in
$\mathbb{R}^N$ whose sum is zero. Assume that
all the columns together span the ambient space. Let $L$ be the matrix
with these columns, and let $R$ be the color-incidence matrix: its column
with color $i$ is the $i$th standard basis vector of $\mathbb{R}^n$.
Rationality is needed only for the algorithmic and binary-length
statements in this subsection.
Define the complementary dimension $m$ by
\begin{equation}\label{eq:cover-gale-dimension}
                       m=2n-N.
\end{equation}
The equality defines the number of kernel directions remaining after the
$n$ color-incidence directions are removed. It is nonnegative, because
centering leaves at most two independent columns per color. When this
dimension is zero, the volume of the singleton in that space is taken
to be one.

Centering and the definition of $R$ give
\begin{equation}\label{eq:cover-incidence-kernel}
                       RL^{\top}=0.
\end{equation}
Each row of the product is the sum of the three original columns in
one color, which is zero by assumption. Choose a matrix $G$ with
$m$ rows forming a basis of the part of the kernel of $L$ orthogonal to the
rows of $R$, and stack it above $R$ to obtain $C$. Then
\begin{equation}\label{eq:cover-gale-frame}
 C=\begin{pmatrix}G\\R\end{pmatrix},\qquad
 CL^{\top}=0,\qquad
 GR^{\top}=0.
\end{equation}
The first equality defines the stacked matrix. The second holds because
all its rows belong to the kernel of $L$. The third is the chosen
orthogonality to the color-incidence rows. For rational input, exact
rational elimination constructs a rational basis. The rows of $C$ are
independent and span the
whole kernel of $L$.

This construction also has the usual affine Gale interpretation.
Append the standard basis vector of each color to each of its physical
columns. All these indexed points lie in the affine hyperplane where
the appended coordinates sum to one. An affine dependence among them
annihilates both $L$ and $R$, and every vector annihilating both matrices
is an affine dependence, because its coefficients sum to zero. The rows
of $G$ form a basis of exactly this dependence space. Thus the columns
of $G$ are a Gale transform of the appended configuration in its affine
hull, in the ordinary sense~\cite[Section~5]{Soberon2015}.

Let $g_{ie}$ be the column of $G$ with color $i$ and label $e$, and let
$P_i$ be its color's convex hull in the complementary space. Thus
\begin{equation}\label{eq:cover-gale-triangles}
 P_i=\operatorname{conv}\{g_{i0},g_{i1},g_{i2}\},\qquad
                    \sum_{e=0}^2 g_{ie}=0.
\end{equation}
The first equality defines the Gale triangle; it may be a segment or a
point. The summation starts at label zero and includes the three labels.
Its zero value follows from the last equality in
\eqref{eq:cover-gale-frame}. This is the colorful form of the usual
relation between Gale configurations and Minkowski
sums~\cite{AdiprasitoEtAl2019}. We prove the precise weighted identity
needed here.

For an $N$-element column set $J$ whose original square submatrix is
nonsingular, let $\alpha_i(J)$ count the columns of color $i$ in $J$.
Such a set uses at most two columns from any color, since the three
columns of a color sum to zero. For a vector $\alpha$ of these
multiplicities and a generic target $b$ in $\mathbb{R}^N$, let $\mathcal{B}_\alpha(b)$
be the sets $J$ with multiplicity vector $\alpha$ for which every
coordinate of $L_J^{-1}b$ is strictly positive. Here generic means
outside the finitely many hyperplanes spanned by all but one column
of a nonsingular square submatrix. Define
\begin{equation}\label{eq:cover-multiplicity-sum}
 F_\alpha(b)=\sum_{J\in\mathcal{B}_\alpha(b)}|\det L_J|.
\end{equation}
This equality defines the determinant-weighted sum for the specified
multiplicities and positive cones.
Write $\operatorname{Vol}_m$ for Lebesgue volume in the complementary
space, with the zero-dimensional convention already stated.
Write $J^c$ for the complement of an original column set $J$ among
all column labels.

\begin{lemma}[Complementary mixed-cell identity]
For a nonsingular original basis $J$, let $\gamma$ be the ratio of the
absolute determinants of $C_{J^c}$ and $L_J$. This ratio is positive,
independent of $J$, and rational and computable for rational input.
For every positive scale vector $t$ of length $n$,
\begin{equation}\label{eq:cover-rectangular-identity}
 \operatorname{Vol}_m\left(\sum_i t_iP_i\right)
   =\gamma\sum_\alpha F_\alpha(b)
                  \prod_i\frac{t_i^{\,2-\alpha_i}}{(2-\alpha_i)!}.
\end{equation}
The equality decomposes the Minkowski sum into the complementary mixed
cells described in the proof. The sum is over the multiplicity vectors
of $N$-element original bases, so each entry is zero, one, or two and
the entries sum to $N$. In particular, every $F_\alpha(b)$ is
independent of the generic target.
\end{lemma}

\begin{proof}
The full square matrix formed by stacking $L$ above $C$ is invertible.
Its inverse has first block of columns
$L^{\top}(LL^{\top})^{-1}$, because multiplication by $L$
gives the identity and multiplication by $C$ gives zero. The
complementary-minor identity for an invertible matrix therefore gives
\begin{equation}\label{eq:cover-complementary-minors}
                    |\det C_{J^c}|=\gamma|\det L_J|.
\end{equation}
The equality applies that identity to the first block of inverse
columns; its factor is independent of $J$. One can compute the factor
as the ratio of the two absolute determinants for any nonsingular
original basis. Both determinants are nonzero, so their absolute-value
ratio is positive; for rational input it is also rational.

Choose a height vector $h$ solving $Lh=b$. This equation chooses a
preimage of the target; such a vector exists because $L$ has full
row rank. Fix a nonsingular basis $J$ and put $S=J^c$;
this defines the complementary column set. The matrix $C_S$ is
nonsingular by \eqref{eq:cover-complementary-minors}, so there is a
unique row-space vector of $C$ that agrees with $h$ on $S$. Subtract
this vector from $h$ and denote the resulting slack vector by $r$.
Its coordinates on $S$ vanish. Consequently
\begin{equation}\label{eq:cover-lower-slacks}
                            L_Jr_J=b.
\end{equation}
The equality follows by applying $L$ to the slack vector: the original
height has image $b$, while every vector in the row space of $C$
has image zero. Thus the complementary affine simplex is a lower
simplex exactly when the coordinates of $L_J^{-1}b$ are positive.
Genericity of $b$ makes every such coordinate nonzero. In particular,
a full-dimensional lower cell cannot contain an additional labeled
vertex beyond a nonsingular support $S$: that vertex would have zero
reduced slack in $r_J$. Hence the chosen height $h$ induces a
simplicial lower subdivision.

Here is why these simplices give a volume decomposition, including for
lower-dimensional triangles. At fixed positive $t$, represent a point
of the Minkowski sum by nonnegative vertex weights whose sum in color
$i$ is $t_i$. Among all such representations, minimize the height
functional with coefficients $h$. The feasible weights form a compact
polytope. The simplicial lower subdivision just established gives
regions represented by its supports that cover the sum with disjoint
interiors.
The equations for a support are precisely the matrix equations for
$C$: its upper rows specify the point in the Minkowski sum, and its
lower rows specify the color weights. Every maximal support is thus
one of the nonsingular sets $S$ above. The remaining regions have
smaller dimension and do not affect the volume.

A complementary set $S$ contains at least one vertex from every color,
because $J$ cannot contain all three original columns of a color.
Choose a base vertex in each color of $S$ and subtract that column
from the other columns of the same color. The lower rows of $C_S$
then have an identity block and zeros. The remaining determinant is
the determinant of the independent edge vectors of the mixed cell.
Let $\beta_i$ denote the dimension of its color-$i$ simplex. Then
\begin{equation}\label{eq:cover-cell-dimensions}
                          \beta_i=2-\alpha_i.
\end{equation}
There are three minus $\alpha_i$ vertices of that color in $S$, so
its simplex dimension is one less than that number. The volume of the
scaled cell is
\begin{equation}\label{eq:cover-one-cell-volume}
                  \gamma|\det L_J|
                         \prod_i\frac{t_i^{\beta_i}}{\beta_i!}.
\end{equation}
This expression is the absolute edge determinant from
\eqref{eq:cover-complementary-minors}, multiplied by the volumes of
the standard simplices in the independent edge coordinates and by
their scale factors. Summing these cells proves
\eqref{eq:cover-rectangular-identity}. Comparison of coefficients of
the volume polynomial proves target independence. The construction
used a generic target on the fixed configuration, so no positive area
assumption on an individual triangle or limiting Gale frame is needed.
\end{proof}

For rational input, all matrices in this construction have polynomial binary length.
Rational elimination and determinant bounds give the same property for
$\gamma$. The edge differences of the Gale triangles span their
ambient space: otherwise a nonzero linear combination of the rows of
$G$ would be constant within each color, and would therefore be a
linear combination of the rows of $R$, contradicting their independence.

\paragraph{The ordinary square case.}
Consider $N$ centered triples in $\mathbb{R}^N$ for which every colorful
square matrix is nonsingular. Write $A_\sigma$ for the matrix selected
by a colorful choice $\sigma$. For a generic target $y$, let
$\mathcal{C}(y)$ be the choices with all coordinates of
$A_\sigma^{-1}y$ positive. Define their covering sum by
\begin{equation}\label{eq:cover-kappa}
                 \kappa=\sum_{\sigma\in\mathcal{C}(y)}
                                      |\det A_\sigma|.
\end{equation}
The equality defines the sum; its value is independent of $y$ by the
square case of the preceding lemma. It is positive because any one
nonsingular square has a positive cone with nonempty interior, and
the sum is positive on that cone. For any positive integer $q$,
let $V_q$ denote mixed volume in $\mathbb{R}^q$, normalized to equal
ordinary volume on repeated arguments. The
coefficient of the product of all color scales gives
\begin{equation}\label{eq:cover-square-mixed-volume}
                  N!V_N(P_1,\ldots,P_N)=\gamma\kappa.
\end{equation}
The left coefficient is the mixed volume multiplied by the number of
permutations of its arguments; the right coefficient in
\eqref{eq:cover-rectangular-identity} has every complementary
dimension equal to one, so all its simplex factorials are one.

This identity also gives the precise input to the value algorithm in
Section~\ref{sec:gale-value}. A fixed original colorful basis has a
complement containing two Gale vertices per color; their edge
differences form an invertible transversal by the determinant argument
above. The Gale triples are centered by construction. A common positive
rational rescaling makes their vertex norms at most two, and the same
rescaling is included in $\gamma$. Thus the value algorithm requires
neither a positive area for every triangle nor a numerical inner radius
for each color. This reduction computes a scalar covering sum; sampling
colorful choices requires the separate initialization construction.

\subsection{Duplicate colors, balance, and padding}

We first prove a mixed-volume inequality needed by the search.
The following proof derives its constant from the ordinary
Alexandrov--Fenchel inequality~\cite[Section~1.1]{DyerGritzmannHufnagel1998}.

\begin{lemma}[A bilinear consequence of Alexandrov--Fenchel]
Let $q$ be an integer of at least two, let $K,J,L$ be nonempty compact
convex sets in $\mathbb{R}^q$, and let $\mathcal{A}$ be a tuple of
$q-2$ further such sets. Then
\begin{equation}\label{eq:cover-reverse-af}
 V_q(K,K,\mathcal{A})V_q(J,L,\mathcal{A})
       \le 2V_q(J,K,\mathcal{A})V_q(K,L,\mathcal{A}).
\end{equation}
The inequality follows by applying Alexandrov--Fenchel to $K$ and a
positive Minkowski sum of $J$ and $L$, as shown below. It remains true
when some of its mixed volumes vanish.
\end{lemma}

\begin{proof}
First suppose that every argument has nonempty interior. All the mixed
volumes used below are then positive: translate a contained ball in
each argument and apply monotonicity. With the tuple $\mathcal{A}$
fixed, let $X,Y$ range over convex bodies in the ambient space.
Define a two-argument mixed-volume form $B$ and positive
numbers $a,b,t$ by
\begin{equation}\label{eq:cover-af-bilinear-data}
 B(X,Y)=V_q(X,Y,\mathcal{A}),\qquad
 a=B(J,K),\qquad b=B(K,L),\qquad t=a/b.
\end{equation}
The first equality defines the form on convex bodies $X,Y$.
The second names its value at $J,K$, and the third names its
value at $K,L$. The fourth defines a positive scale, whose denominator
is nonzero by the positivity just established.
Multilinearity and Alexandrov--Fenchel give
\begin{equation}\label{eq:cover-af-positive-sum}
 2tB(K,K)B(J,L)
 \le B(K,K)B(J+tL,J+tL)
 \le B(K,J+tL)^2
 =(a+tb)^2=4a^2.
\end{equation}
The first inequality expands the middle mixed volume and discards
its two nonnegative pure terms. The second applies the ordinary
Alexandrov--Fenchel inequality to $K$ and the convex body $J+tL$,
with the remaining tuple fixed. The first equality uses
multilinearity and the definitions of $a,b$. The second substitutes
the definition of $t$, which makes the sum twice $a$.
Consequently
\begin{equation}\label{eq:cover-af-conclusion}
                       B(K,K)B(J,L)\le2ab.
\end{equation}
The inequality divides the preceding chain by the positive number
$2t$ and uses its definition. Substituting the form and the two
named mixed volumes is the claimed comparison.

For arbitrary nonempty compact convex arguments, add a positive
Euclidean ball to each argument and apply the result just proved.
Let the ball radius decrease to zero. Continuity of mixed volume
passes this final inequality to the limit. Its statement contains
no divided mixed volumes, so vanishing original values cause no
exception.
\end{proof}

\paragraph{The exact factor for a duplicate color.}
Now take a parent configuration of $n$ centered triples in dimension
$N$, with
\begin{equation}\label{eq:cover-parent-dimensions}
                       n=N+1,\qquad m=N+2.
\end{equation}
The first equality specifies one more color than the original
dimension; the second substitutes that number of colors into
\eqref{eq:cover-gale-dimension}. Assume the dimension is at least two
and every colorful square formed by omitting one color is nonsingular.
Let $\kappa_i$ be the square covering sum omitting color $i$.
For three distinct colors $k,i,j$, let $q_{k;ij}$ be the square
covering sum obtained by omitting $i,j$ and keeping two separately
labeled copies of color $k$, together with one copy of every other
remaining color. Singular choices contribute zero.

In the rectangular identity, multiplicity two at $k$ and zero at
$i,j$ contributes $q_{k;ij}/2$. An unordered pair of different
columns in color $k$ has two assignments to its labeled copies,
with the same cone and absolute determinant; choosing identical
columns gives a singular square. The complementary simplex
factorials contribute two further factors of two. Thus the relevant
coefficient is $\gamma q_{k;ij}/8$.

Let $\mathcal{A}$ now consist of $P_i,P_j$ and one copy of every
$P_h$ outside the three distinguished colors. Its length is $m-2$.
The four mixed volumes in this bilinear comparison are
\begin{equation}\label{eq:cover-duplicate-factorials}
\begin{aligned}
 V_m(P_k,P_k,\mathcal{A})&=\frac{\gamma\kappa_k}{m!},&
 V_m(P_i,P_j,\mathcal{A})&=\frac{\gamma q_{k;ij}}{2m!},\\
 V_m(P_i,P_k,\mathcal{A})&=\frac{\gamma\kappa_i}{m!},&
 V_m(P_k,P_j,\mathcal{A})&=\frac{\gamma\kappa_j}{m!}.
\end{aligned}
\end{equation}
For the first equality the volume coefficient is
$\gamma\kappa_k/2$, and its mixed-volume multiplier is $m!/2$.
For the second the coefficient is $\gamma q_{k;ij}/8$, and its
multiplier is $m!/4$. For the third the doubled Gale color is $i$,
giving the same coefficient and multiplier as in the first equality
with that index. For the fourth the doubled Gale color is $j$, with
the corresponding identical normalization. Substitution in
\eqref{eq:cover-reverse-af} gives
\begin{equation}\label{eq:cover-duplicate-bound}
                      q_{k;ij}\kappa_k\le4\kappa_i\kappa_j.
\end{equation}
The inequality cancels the common positive factor
$\gamma^2/(m!)^2$ in \eqref{eq:cover-duplicate-factorials}; the
additional factor two comes from its second denominator. It also
holds when the duplicated covering sum vanishes.

Positive whole-color scaling preserves this comparison. For each color
$i$, choose a positive number $s_i$. Multiply that color's three vectors
by this number. Denote the new omitted-color sum by $\kappa'_i$. Then
\begin{equation}\label{eq:cover-color-scaling}
                  \kappa'_i=\left(\prod_{h\ne i}s_h\right)\kappa_i.
\end{equation}
The equality multiplies each determinant by the product of its column
scales and uses that positive scaling preserves its cone. The product
omits color $i$ because the selected square has no column of that color.
Scaling
each color by its own covering sum therefore makes all omitted sums
equal. Relative estimates of accuracy one quarter suffice to make
their largest-to-smallest ratio less than two: the common product
of scales cancels, and each ratio of a true sum to its estimate is
between four fifths and four thirds. These scales have polynomial
binary length and use only the scalar value routine.

\begin{lemma}[Padding a balanced tuple]
Let $q$ be a positive integer and let $K_1,\ldots,K_q$ be nonempty
compact convex sets in $\mathbb{R}^q$. Let $M_0$ be their positive
mixed volume and let $A$ be a number of at least one. Suppose every
single replacement of an argument by another member of the tuple
has mixed volume at most $A M_0$. Write $S$ for the Minkowski sum
of the tuple. Let $\delta$ be nonnegative and strictly less than
the reciprocal of $Aq^2$. Then
\begin{equation}\label{eq:cover-padding-bound}
  1\le
  \frac{V_q(K_1+\delta S,\ldots,K_q+\delta S)}{M_0}
    \le\frac1{1-Aq^2\delta}.
\end{equation}
The lower inequality uses the expansion in the padding amount, whose
coefficients are nonnegative and whose constant term is $M_0$.
The upper inequality follows from the differential estimate proved
next. Its denominator is positive by the stated range for $\delta$.
\end{lemma}

\begin{proof}
For nonnegative $t$, define the padded arguments and their mixed
volume by
\begin{equation}\label{eq:cover-padding-functions}
 B_i(t)=K_i+tS,\qquad Z(t)=V_q(B_1(t),\ldots,B_q(t)).
\end{equation}
The first equality defines each padded body; the second defines its
mixed-volume polynomial. Its coefficients are nonnegative and its
constant coefficient is $M_0$, so it stays positive. Let $Z_i(t)$
replace argument $i$ by $S$, and let $Z_{ij}(t)$ replace both
distinct arguments $i,j$ by $S$. Differentiation gives
\begin{equation}\label{eq:cover-padding-derivatives}
                 Z'(t)=\sum_i Z_i(t),\qquad
                 Z''(t)=\sum_{i\ne j}Z_{ij}(t).
\end{equation}
The first equality differentiates each affine argument once.
The second differentiates two distinct arguments in their ordered
choices; the index restriction excludes differentiating the same
affine argument twice.
The bilinear comparison with two copies of $S$ yields
\begin{equation}\label{eq:cover-padding-pair}
                     Z(t)Z_{ij}(t)\le2Z_i(t)Z_j(t).
\end{equation}
This is \eqref{eq:cover-reverse-af} with the other two bodies
$B_i(t),B_j(t)$ and all remaining arguments fixed. In dimension one
there are no such pairs and the second derivative is zero. Summing
the pair bounds gives
\begin{equation}\label{eq:cover-padding-second}
             Z(t)Z''(t)
                \le2\sum_{i\ne j}Z_i(t)Z_j(t)
                \le2Z'(t)^2.
\end{equation}
The first inequality sums \eqref{eq:cover-padding-pair} over the
distinct ordered indices. The second adds the nonnegative diagonal
terms and uses the first identity in
\eqref{eq:cover-padding-derivatives}.

Define the logarithmic derivative $f$ by
\begin{equation}\label{eq:cover-padding-logderivative}
                             f(t)=Z'(t)/Z(t).
\end{equation}
This equality defines the function used to integrate the preceding
estimate. It is positive: each $Z_i$ has nonnegative coefficients
and its constant term includes $M_0$. The quotient rule and the
replacement hypothesis give
\begin{equation}\label{eq:cover-padding-ode}
                          f'(t)\le f(t)^2,\qquad f(0)\le Aq^2.
\end{equation}
The first inequality subtracts $Z'(t)^2$ from
\eqref{eq:cover-padding-second} and divides by $Z(t)^2$.
For the second, expand the copy of $S$ in each of the $q$ first
derivatives; there are $q^2$ replacements, each bounded by $AM_0$.
Integration of the reciprocal derivative gives
\begin{equation}\label{eq:cover-padding-first-integral}
                      f(t)\le\frac{f(0)}{1-tf(0)}.
\end{equation}
The inequality integrates the first part of
\eqref{eq:cover-padding-ode} after division by the positive square
of $f$; it applies before the denominator becomes zero. A second
integration, together with the bound on $f(0)$, proves
\eqref{eq:cover-padding-bound}. Balance is used only at zero, not
at intermediate padded tuples. The lower-dimensional extension of
\eqref{eq:cover-reverse-af} makes the whole proof valid without
individual inner balls.
\end{proof}

\subsection{Convex first moments and facet gluing}

Return to a square family of $N$ centered triples in $\mathbb{R}^N$,
every colorful square nonsingular. In this subsection write its columns
as $a_{ie}$, its selected matrices as $A_\sigma$, and its active choices
at a generic target $y$ as $\mathcal{C}(y)$, as in the square case above.
Fix a color $i$ and one of its three labels $e$. Define its first
moment of inverse coordinates by
\begin{equation}\label{eq:moment-one-label}
 W_{ie}(y)=\sum_{\substack{\sigma\in\mathcal{C}(y)\\\sigma_i=e}}
                  |\det A_\sigma|(A_\sigma^{-1}y)_i.
\end{equation}
The equality defines the moment; the label restriction retains exactly
the choices that use the specified column of color $i$. The function
is nonnegative and linear on each chamber of the finite facet
arrangement. We next prove the stronger global convexity statement.

\paragraph{Local coordinates at a facet.}
For a missing color $j$, let $B$ be a retained matrix with one column
from each other color. Its columns are independent,
because it extends to a nonsingular colorful square. Choose a unit
normal $v$ to its column span, and write $\Delta$ for the positive
square root of its Gram determinant. Write the three completing
columns using coefficient vectors $b_e$ and scalars $t_e$:
\begin{equation}\label{eq:moment-facet-decomposition}
 a_{je}=Bb_e+t_ev,\qquad
                    \sum_{e=0}^2b_e=0,\qquad
                    \sum_{e=0}^2t_e=0.
\end{equation}
The first equality is the unique decomposition into the retained span
and its normal line. The first sum starts at label zero and includes all
three labels. Its zero value follows by projecting their centered sum
onto the retained span. The second sum uses the identical three-label
range. Its zero value follows by normal projection of the same centered
sum. Each $t_e$ is
nonzero, since its completion is nonsingular.

For a positive coefficient vector $s$ and a real scalar $t$ near zero,
consider the target $Bs+tv$ near the relative interior of the positive
facet cone. In completion $e$ the inverse has missing
coordinate $t/t_e$ and retained coordinates $s-(t/t_e)b_e$.
Its determinant weight is $\Delta|t_e|$. Thus near the facet this
completion contributes on exactly the side with the sign of $t_e$.

Several labeled facets can have the same supporting hyperplane.
At a generic point of that hyperplane, a fixed nonsingular square has
at most one vanishing inverse coordinate: two such coordinates would
place the point in a subspace of codimension at least two. Excluding
the finite union of these smaller subspaces makes the completion
groups disjoint. Their jumps can therefore be added. This argument
does not require different colorful facets to have different
hyperplanes.

\begin{lemma}[First moments are support functions up to translation]
Every $W_{ie}$ has a continuous, nonnegative, convex, positively
homogeneous piecewise-linear extension to the whole space. For each
color $i$ there is a compact polytope $Q_i$ and vectors $v_{ie}$ in
that polytope. Write $h_{Q_i}$ for its support function: at a vector
$y$, its value is the maximum of $v\cdot y$ over points $v$ of $Q_i$.
They satisfy
\begin{equation}\label{eq:moment-support-representation}
                       W_{ie}(y)=h_{Q_i}(y)-v_{ie}\cdot y.
\end{equation}
The equality represents the convex homogeneous function by a support
function, with the linear differences among its three label versions
removed.
The polytope is determined, up to translation, by all colors other
than $i$. Each $v_{ie}$ is the uniquely exposed vertex in direction
$-a_{ie}$.
\end{lemma}

\begin{proof}
Consider the preceding facet coordinates. If the missing color $j$
differs from $i$, the retained coordinate $i$ has the fixed label
needed for this moment or contributes nothing. When it contributes,
its normal derivative jumps sum to zero, because their retained
coefficient is the corresponding coordinate of the centered sum of
the $b_e$. The value and tangential traces match because the positive
and negative sums of the $t_e$ have equal magnitude.

If the missing color is $i$, only its chosen label $e$ occurs in
$W_{ie}$. Its missing coordinate is $t/t_e$, and its weighted normal
derivative has jump $\Delta$ from the negative to the positive side.
The value and tangential traces vanish there. Thus every possible
normal jump is nonnegative. Inside a chamber the function is linear.
Its restriction to a line avoiding the lower-dimensional intersections
is therefore continuous and convex. The finite chamber formulas have
matching traces, including their limits at intersections, so they
extend continuously and convexity follows on every line by
approximation. Coincident facets add their nonnegative jumps by the
disjointness observation above.

The resulting distributional Hessian is independent of the chosen
label and of the columns of color $i$: only the retained facets of
the other colors and their Gram determinants remain. Consequently
two label versions, or two choices of a generic inserted color, differ
by a linear function. Homogeneity rules out an additional constant.
A finite convex homogeneous piecewise-linear function is the support
function of the convex hull of its gradients. Choosing one label
version for this support function proves
\eqref{eq:moment-support-representation}. Nonnegativity of every
label version places its translation vector $v_{ie}$ inside $Q_i$.

Every selected matrix using column $a_{ie}$ has inverse coordinate
minus one in position $i$ at the target $-a_{ie}$. This coordinate
stays negative in a neighborhood of that target. There are finitely
many such matrices, so their neighborhoods have a common
neighborhood on which $W_{ie}$ vanishes. Its support representation
is therefore linear on an open set of directions around $-a_{ie}$.
This proves that $v_{ie}$ is the uniquely exposed vertex there.
\end{proof}

Inside a chamber, differentiating $W_{ie}$ in its own column direction
$a_{ie}$ gives the sum of determinant weights of choices using that
label, since the corresponding inverse coordinate derivative is one.
Summing over the three labels and using their centered column sum
gives
\begin{equation}\label{eq:moment-cover-support}
       \kappa=-\sum_{e=0}^2 a_{ie}\cdot v_{ie}
              =\sum_{e=0}^2h_{Q_i}(-a_{ie}).
\end{equation}
The first equality sums those directional derivatives: the common
support-function derivative cancels by centering, and the label
sum starts at zero and covers the three choices. The second uses
the exposed-vertex assertion in the preceding lemma, again summing
the same three labels.

Define the width function $w_i$ of this support polytope and the
sum $L_i$ of its three moments by
\begin{equation}\label{eq:moment-width-definition}
 w_i(y)=h_{Q_i}(y)+h_{Q_i}(-y),\qquad
                        L_i(y)=\sum_{e=0}^2 W_{ie}(y).
\end{equation}
The first equality defines a translation-invariant seminorm.
The second defines the total first moment of coordinate $i$, with
the summation ranging over its three labels from zero onward.
The linear terms cancel when the target is negated, giving
\begin{equation}\label{eq:moment-width-identity}
                         L_i(y)+L_i(-y)=3w_i(y).
\end{equation}
Each of the three label versions in
\eqref{eq:moment-support-representation} contributes the same width,
which proves the equality.

\paragraph{Changing or duplicating the inserted color.}
Keep the other colors fixed and compare an inserted generic centered
triple with its negative. Let $\kappa^-$ be the covering sum for
the negated triple. The width is unchanged, since the support
polytope is fixed up to translation. Applying
\eqref{eq:moment-cover-support} to both signs yields
\begin{equation}\label{eq:moment-flip-width}
                         \sum_{e=0}^2w_i(a_{ie})=\kappa+\kappa^-.
\end{equation}
The sum includes labels zero through two. The equality adds the support
values in both opposite directions; translations cancel against the
centered three-label sum. For any
one label $e$, denote the other two by $f,g$. Subadditivity of a
support function and centering give
\begin{equation}\label{eq:moment-flip-subadditivity}
             h_{Q_i}(a_{ie})
                   \le h_{Q_i}(-a_{if})+h_{Q_i}(-a_{ig}).
\end{equation}
The inequality applies subadditivity to the identity expressing
$a_{ie}$ as the negative sum of the other two columns. Summing it
over labels shows that $\kappa^-$ is at most twice $\kappa$.
Consequently
\begin{equation}\label{eq:moment-own-color-width}
                         \sum_{e=0}^2w_i(a_{ie})\le3\kappa.
\end{equation}
The sum ranges over all three labels starting at zero. The inequality
substitutes the preceding comparison into \eqref{eq:moment-flip-width}.

This last inequality also holds if the inserted centered triple
makes some colorful squares singular. Perturb only that triple to
a sequence of generic centered triples. Such triples are dense:
each retained facet matrix has independent columns, so each forbidden
completion determinant is a nonzero linear form in the inserted
triple's two free columns. There are only finitely many such
zero sets to avoid. The width function is
fixed by the Hessian argument, so its values converge. To see that
the covering sums converge, choose one target outside the boundary
hyperplanes of every square in the countable perturbation sequence
and of every nonsingular limiting square. A countable union of
hyperplanes has measure zero, so such a target exists. For a
nonsingular limiting square, the positive-cone indicator is locally
constant and the determinant is continuous. A singular limiting
square contributes at most its absolute determinant, which tends
to zero. There are only finitely many choices. Their sums therefore
converge, proving \eqref{eq:moment-own-color-width} for the inserted
limit, even if its covering sum is zero. No inverse moment is passed
through a singular limit.

\begin{lemma}[Convex gluing]
Let $\Phi$ be a convex continuously differentiable function on the
closed nonnegative orthant, with locally bounded derivatives. Assume
that its derivative into each missing coordinate is nonnegative on
that coordinate face. At generic targets define
\begin{equation}\label{eq:moment-general-gluing}
 M_\Phi(y)=\sum_{\sigma\in\mathcal{C}(y)}
                  |\det A_\sigma|\,\Phi(A_\sigma^{-1}y).
\end{equation}
The equality defines the sum of the same convex potential in inverse
coordinates over all active choices. It has a continuous convex
extension. If all the stated boundary derivatives vanish, this
extension is continuously differentiable.
\end{lemma}

\begin{proof}
Use the same facet coordinates as in
\eqref{eq:moment-facet-decomposition}. Values and tangential
derivatives match across the facet, because the positive and
negative sums of $t_e$ agree in magnitude. In the notation
$\Phi(s,0)$, insert zero into missing coordinate $j$ and order
the retained coordinates $s$ as in $B$. Let $\nabla_s$ denote
the gradient in retained coordinates and $\partial_j$ the derivative
in the missing coordinate. The normal derivative jump is
\begin{equation}\label{eq:moment-general-jump}
 \Delta\sum_{e=0}^2
       \bigl[-\nabla_s\Phi(s,0)\cdot b_e+\partial_j\Phi(s,0)\bigr]
                     =3\Delta\,\partial_j\Phi(s,0).
\end{equation}
The sum starts at label zero and includes the three completions.
The equality cancels the retained-coordinate terms by the centered
sum of the $b_e$ and retains one missing-coordinate derivative from
each completion.
This derivative is nonnegative by hypothesis. Each chamber formula
is convex, and coincident facets have disjoint completion groups
away from the smaller intersections. The line and continuity
argument in the first-moment proof therefore proves convexity.
If the missing-coordinate derivatives vanish, all gradient traces
match. The finitely many continuously differentiable chamber
formulas then give a continuous gradient also at intersections.
\end{proof}

\subsection{A multiscale Gaussian derivative estimate}

Fix any positive definite $N$-by-$N$ matrix $H$. For a vector $x$, write
$\|x\|_H$ for the norm induced by this matrix, and use $H^{-1/2}$
for the inverse of its positive definite square root. Let $Y$ be a
centered Gaussian vector with covariance $H^{-1}$. Let $\omega_i$ be nonnegative coordinate weights in this subsection,
allowing zero weights.
This permits application to one distinguished inverse coordinate.
No coordinate weight will be divided by. If all weights vanish,
every function and bound below is zero.

For a positive cap $t$, let $\Phi_t$ be the following piecewise quadratic
convex function on the nonnegative half-line, and let $\psi_t$ be its derivative:
\begin{equation}\label{eq:moment-huber}
 \Phi_t(s)=
 \begin{cases}
 s^2/2,&0\le s\le t,\\
 ts-t^2/2,&s\ge t,
 \end{cases}
 \qquad \psi_t(s)=\min\{s,t\}.
\end{equation}
The first equality defines the potential. In the first case the
lower bound specifies its nonnegative domain, and the upper bound
selects arguments through the cap. The second case applies from
the cap onward; the formulas and their first derivatives agree
there. The last equality defines the derivative of this potential.
For an active choice, write $s$ for its inverse coordinates.
Define the capped moment $F_t$, the first moment $L_\omega$, and the
quadratic moment $E_\omega$ by
\begin{equation}\label{eq:moment-three-potentials}
\begin{aligned}
 F_t(y)&=\sum_{\sigma\in\mathcal{C}(y)}|\det A_\sigma|
                                 \sum_i \omega_i\Phi_t(s_i),\\
 L_\omega(y)&=\sum_{\sigma\in\mathcal{C}(y)}|\det A_\sigma|
                                 \sum_i \omega_i s_i,\\
 E_\omega(y)&=\sum_{\sigma\in\mathcal{C}(y)}|\det A_\sigma|
                                 \sum_i \omega_i s_i^2.
\end{aligned}
\end{equation}
The first equality defines the sum of capped potentials. The
second defines the sum of first powers of the inverse coordinates.
The third defines their quadratic sum. The convex
gluing lemma makes $F_t$ and $E_\omega$ convex and continuously
differentiable: their derivatives into a missing coordinate vanish
on its face. The function $L_\omega$ is convex and positively homogeneous.

For a direction $d$, denote directional differentiation by
$\partial_d$ and write $u$ for the inverse of $d$ in the current
selected matrix. Indicators are denoted by $\mathbf1$. Almost everywhere,
\begin{equation}\label{eq:moment-capped-hessian}
 \partial_d^2F_t(y)
    =\sum_{\sigma\in\mathcal{C}(y)}|\det A_\sigma|
                 \sum_i \omega_i u_i^2\mathbf1_{\{s_i<t\}}.
\end{equation}
The equality differentiates the chamber formula twice. The indicator
retains the coordinates below the cap, where the second derivative
of the potential is one. The matching first derivatives at both
colorful facets and cap boundaries leave no additional singular
part of this Hessian.

Let $K$ be a number of at least one that bounds the Euclidean norm
of every row of $A_\sigma^{-1}H^{-1/2}$ over the square families in
use. Choose a rational $R$ satisfying
\begin{equation}\label{eq:moment-scale-cutoff}
                         R\ge\max\{1,K\sqrt{N+1}\}.
\end{equation}
The inequality is the chosen cutoff that will control the quadratic
remainder. For rational input such a cutoff can be computed without
enumerating choices: nonzero determinant lower bounds, adjugate
upper bounds, and a rational upper bound on the covariance norm
give a uniform choice whose logarithm is polynomial in the input
length.

For positive $s$, the following scalar comparison isolates the
effect of large inverse coordinates:
\begin{equation}\label{eq:moment-scalar-multiscale}
 \frac{\psi_1(s)^2}{\Phi_1(s)}
   \le\frac{2}{\max\{1,s\}}
   \le2\int_1^R t^{-2}\mathbf1_{\{s<t\}}\,\mathrm{d}t+\frac2R.
\end{equation}
For the first inequality, the ratio is two below the cap and is
the reciprocal of $s-1/2$ above the cap, which is at
most $2/s$. For the second inequality, evaluating the integral gives
equality when $s$ does not exceed $R$, and the remainder is an upper
bound otherwise. The indicator condition selects scales larger than
$s$.

Define the sum of absolute coordinate derivatives, before any
signed cancellation, by
\begin{equation}\label{eq:moment-split-absolute}
 S_\omega(y,d)=\sum_{\sigma\in\mathcal{C}(y)}|\det A_\sigma|
                            \sum_i \omega_i|u_i|\psi_1(s_i).
\end{equation}
The equality defines the nonnegative sum to be bounded. Also define
the integrated directional Hessian $B_R$ by
\begin{equation}\label{eq:moment-integrated-hessian}
 B_R(y,d)=2\int_1^Rt^{-2}\partial_d^2F_t(y)\,\mathrm{d}t
                                  +R^{-1}\partial_d^2E_\omega(y).
\end{equation}
The equality combines the cap scales and the quadratic remainder
in the scalar comparison. Weighted Cauchy--Schwarz gives
\begin{equation}\label{eq:moment-pointwise-cauchy}
                         S_\omega(y,d)^2\le F_1(y)B_R(y,d).
\end{equation}
Apply it to the choice-coordinate pairs, using $\Phi_1(s_i)$ in
the first factor; \eqref{eq:moment-scalar-multiscale} bounds the
second factor by \eqref{eq:moment-integrated-hessian}. Coordinates
with zero weight contribute zero and require no division by that
weight. This estimates the sum of absolute contributions itself.

Move one derivative onto the Gaussian density in coordinates whitened
by $H$. This gives
\begin{equation}\label{eq:moment-gaussian-huber-trace}
 \mathbb{E}\operatorname{tr}\!\left(H^{-1}\nabla^2F_t(Y)\right)
       =\mathbb{E}[Y\cdot\nabla F_t(Y)]
       \le2\mathbb{E}F_t(Y)
       \le2t\,\mathbb{E}L_\omega(Y).
\end{equation}
For the equality, move one derivative onto the density of the centered
Gaussian with covariance $H^{-1}$. The first inequality applies the scalar bound
$s\psi_t(s)\le2\Phi_t(s)$ term by term, which follows directly
from the two cases in the definition of $\Phi_t$. The second uses that the
capped potential is at most $ts$ on its nonnegative domain.
For the quadratic moment, the same integration gives
\begin{equation}\label{eq:moment-gaussian-quadratic-trace}
 \mathbb{E}\operatorname{tr}\!\left(H^{-1}\nabla^2E_\omega(Y)\right)
                             =2\mathbb{E}E_\omega(Y).
\end{equation}
For the equality, move one derivative onto the Gaussian density and
apply degree-two homogeneity of $E_\omega$. These integrations are valid for
the global continuously differentiable functions: their finite
chamber formulas have polynomial growth, their Hessians have no
facet atoms, and Gaussian tails justify cutoffs and smoothing in
the integration-by-parts formula.

Every Hessian here is positive semidefinite. Its directional
contraction is at most $\|d\|_H^2$ times its whitened trace,
because a positive semidefinite matrix is bounded above by its
trace times the identity. Also,
\begin{equation}\label{eq:moment-quadratic-pointwise}
                         E_\omega(y)\le K\|y\|_H L_\omega(y).
\end{equation}
Each active inverse coordinate is nonnegative and at most
$K\|y\|_H$ by the row-norm bound, so its square is bounded by
that quantity times the coordinate.

Let $\chi_N$ denote the Euclidean norm of a standard Gaussian in
$N$ dimensions. Polar integration and homogeneity of $L_\omega$ imply
\begin{equation}\label{eq:moment-gaussian-radial}
 \mathbb{E}[\|Y\|_H L_\omega(Y)]
      =\frac{N}{\mathbb{E}\chi_N}\mathbb{E}L_\omega(Y)
      \le\sqrt{N+1}\,\mathbb{E}L_\omega(Y).
\end{equation}
For the equality, radius and direction are independent, the first
moment supplies one radial factor, and the second radial moment is
$N$. For the inequality, Cauchy--Schwarz and the recurrence for
the third radial moment give
\begin{equation}\label{eq:moment-chi-bound}
                   N^2\le(\mathbb{E}\chi_N)
                                  (\mathbb{E}\chi_N^3)
                         =(N+1)(\mathbb{E}\chi_N)^2.
\end{equation}
The inequality applies Cauchy--Schwarz to the half and three-halves
powers of $\chi_N$. The equality uses its Gaussian radial-moment
recurrence, obtained by integrating the radial density once by
parts. This proves the claimed upper bound on the radial ratio.

Combining the trace estimates with the definition of $B_R$ gives
\begin{equation}\label{eq:moment-expected-integrated-hessian}
 \mathbb{E}B_R(Y,d)
   \le\|d\|_H^2\left(4\log R\,\mathbb{E}L_\omega(Y)
                                   +\frac2R\mathbb{E}E_\omega(Y)\right)
   \le\|d\|_H^2(4\log R+2)\mathbb{E}L_\omega(Y).
\end{equation}
The first inequality bounds each directional Hessian by
$\|d\|_H^2$ times its $H^{-1}$-weighted trace, since that Hessian
is positive semidefinite. It then integrates $4t/t^2$ over the
cap scales and uses the quadratic trace formula for the remainder. The second
uses \eqref{eq:moment-quadratic-pointwise},
\eqref{eq:moment-gaussian-radial}, and the chosen cutoff
\eqref{eq:moment-scale-cutoff}. A final Cauchy--Schwarz inequality
therefore yields
\begin{equation}\label{eq:moment-gaussian-derivative}
 \mathbb{E}S_\omega(Y,d)
       \le\|d\|_H\sqrt{4\log R+2}\,\mathbb{E}L_\omega(Y).
\end{equation}
Apply Cauchy--Schwarz in expectation to
\eqref{eq:moment-pointwise-cauchy}, use
\eqref{eq:moment-expected-integrated-hessian}, and use that
$F_1$ is at most $L_\omega$. The dependence on the uniform inverse
bound is only through the logarithm of $R$.

\paragraph{The single-coordinate bound at an arbitrary small cap.}
Let $a$ be a positive cap at most one and fix a coordinate $i$.
Recall that $L_i$ is the first moment of that coordinate, as defined
in \eqref{eq:moment-width-definition}. Then the form used by the
transition analysis is
\begin{equation}\label{eq:moment-gaussian-derivative-cap}
 \mathbb{E}\sum_{\sigma\in\mathcal{C}(Y)}|\det A_\sigma|
       |(A_\sigma^{-1}d)_i|
       \min\left\{\frac{(A_\sigma^{-1}Y)_i}{a},1\right\}
   \le \|d\|_H\sqrt{4\log(R/a)+2}\,\mathbb{E}L_i(Y).
\end{equation}
Apply \eqref{eq:moment-gaussian-derivative} with just coordinate
$i$ weighted, to the centered columns multiplied by $a$. The
inverse coordinates and inverse directions are divided by $a$,
while every determinant is multiplied by $a^N$. Both the absolute
derivative sum and the first moment therefore acquire the same
factor $a^{N-1}$. The row bound becomes $K/a$, so the valid cutoff
is $R/a$. Cancelling the common positive factor proves the displayed
inequality. This argument works for any positive definite metric,
and hence for the distinct covariance matrices used with different
distinguished colors.

\subsection{Gaussian first moments in the balanced parent}

Return to the parent with $n$ colors in dimension $N$, one more
color than the dimension. Assume every omitted square is
nonsingular. Let $\rho$ be a real number of at least one, and suppose
the positive covering sums have largest-to-smallest ratio at most $\rho$. Write
$\mathcal{K}$ for their sum and define the physical Gaussian metric by
\begin{equation}\label{eq:moment-parent-metric}
 \mathcal{K}=\sum_i\kappa_i,\qquad
                 H=\left(\sum_{i,e}d_{ie}d_{ie}^{\top}\right)^{-1}.
\end{equation}
The first equality defines the total covering sum. The second defines
the metric from all the parent columns; the covariance matrix is
positive definite because these columns span the ambient space.
Let $Y$ again be a centered Gaussian of covariance $H^{-1}$.
The metric satisfies
\begin{equation}\label{eq:moment-parent-column-norms}
                         \sum_{i,e}\|d_{ie}\|_H^2=N.
\end{equation}
The equality takes the trace of the product of $H$ with its inverse.
Each column separately has $H$-norm at most one: its rank-one
outer product is a positive semidefinite summand of the covariance,
so whitening bounds that outer product by the identity.

For distinct colors $i,j$, let $w_{ij}$ be the support-width
seminorm for the square family omitting $j$ and with distinguished
coordinate $i$. It depends only on the other colors, so it is
symmetric in $i,j$. Let $L_j$ be the total first moment of all
inverse coordinates in the square family omitting $j$. The width
identity gives
\begin{equation}\label{eq:moment-parent-width-identity}
                         L_j(y)+L_j(-y)=3\sum_{i\ne j}w_{ij}(y).
\end{equation}
The equality sums \eqref{eq:moment-width-identity} over all
retained coordinates; the index restriction omits the absent
color $j$.

Applying the own-color bound to the two possible inserted colors
gives
\begin{equation}\label{eq:moment-parent-own-widths}
 \sum_{e=0}^2w_{ij}(d_{ie})\le3\kappa_j,\qquad
 \sum_{e=0}^2w_{ij}(d_{je})\le3\kappa_i.
\end{equation}
The first sum begins at label zero and includes all three labels.
Its inequality inserts color $i$ into the fixed family outside
$i,j$, giving the square that omits $j$. The second sum uses
the same label range. Its inequality inserts color $j$ and gives
the square omitting $i$. For a color $k$ outside those two, insert a second labeled
copy of $k$. The limiting form of the own-color bound and the
duplicated-cover estimate give
\begin{equation}\label{eq:moment-parent-cross-width}
                 \sum_{e=0}^2w_{ij}(d_{ke})
                   \le3q_{k;ij}
                   \le\frac{12\kappa_i\kappa_j}{\kappa_k}.
\end{equation}
The sum includes the three labels of the inserted copy, starting
at zero. The first inequality applies \eqref{eq:moment-own-color-width}
to that copy; singular choices
are covered by the preceding continuity proof. The second applies
\eqref{eq:cover-duplicate-bound} and divides by the positive
ordinary covering sum $\kappa_k$.

Let $c_G$ be the expected absolute value of a standard normal
variable. Its value is
\begin{equation}\label{eq:moment-normal-absolute}
                             c_G=\sqrt{2/\pi}.
\end{equation}
The equality evaluates the one-dimensional Gaussian integral on
the positive half-line and doubles it. A sum
of the parent columns with independent standard normal
coefficients has exactly the distribution of $Y$, by the
covariance definition in \eqref{eq:moment-parent-metric}.
Subadditivity and absolute homogeneity of a seminorm therefore give
\begin{equation}\label{eq:moment-gaussian-width}
 \mathbb{E}w_{ij}(Y)
    \le c_G\sum_{k,e}w_{ij}(d_{ke})
    \le3c_G\left(\kappa_i+\kappa_j
          +4\kappa_i\kappa_j
                         \sum_{k\notin\{i,j\}}\kappa_k^{-1}\right).
\end{equation}
The first inequality bounds the seminorm of the Gaussian column sum
by the sum of seminorms and then takes expectations. The second
uses \eqref{eq:moment-parent-own-widths} for the two distinguished
colors and \eqref{eq:moment-parent-cross-width} for the others.

Gaussian symmetry in \eqref{eq:moment-parent-width-identity}
now implies
\begin{equation}\label{eq:moment-parent-first-moment}
 \mathbb{E}L_j(Y)
   \le\frac{9c_G}{2}\sum_{i\ne j}
       \left(\kappa_i+\kappa_j
          +4\kappa_i\kappa_j
                         \sum_{k\notin\{i,j\}}\kappa_k^{-1}\right)
   \le\frac{9c_G}{2}\bigl[1+\rho+4\rho(n-2)\bigr]\mathcal{K}.
\end{equation}
For the first inequality, symmetry makes the two expectations on
the left of the width identity equal, and the preceding Gaussian
width bound supplies each summand. The index restriction excludes
the absent color $j$. For the second inequality, balance bounds
$\kappa_j$ by $\rho\kappa_i$ and each ratio
$\kappa_j/\kappa_k$ by $\rho$; there are $n-2$ indices in the
inner sum, and the remaining sum of $\kappa_i$ is at most
$\mathcal{K}$. This is the Gaussian first-moment estimate used by
the source and transition analysis.

\paragraph{The individual-coordinate interface.}
For distinct parent colors $j,i$, let $L_{j,i}$ be the first
moment of coordinate $i$ in the square family omitting $j$.
Thus it is the sum of the three functions $W_{ie}$ for that
square family. Define the common constant for these moment
bounds by
\begin{equation}\label{eq:moment-individual-constant}
       B_0=\frac{9c_G}{2}\bigl[1+\rho+4\rho(n-2)\bigr].
\end{equation}
The equality names the coefficient in
\eqref{eq:moment-parent-first-moment}. The more precise
coordinate estimate is
\begin{equation}\label{eq:moment-individual-interface}
 \mathbb{E}L_{j,i}(Y)
       =\frac32\mathbb{E}w_{ij}(Y)
       \le B_0\kappa_i.
\end{equation}
The equality applies Gaussian symmetry to the single-coordinate
width identity. The inequality applies
\eqref{eq:moment-gaussian-width} and bounds each covering-sum
ratio by $\rho$, retaining $\kappa_i$ rather than summing over
$i$. This is the estimate used when the search charges a
single distinguished coordinate.

The same upper bound holds for any centered Gaussian whose
covariance is dominated by $H^{-1}$ in Loewner order. Indeed,
add an independent centered Gaussian with the covariance
difference to obtain the distribution of $Y$. Conditional Jensen's
inequality for the convex function $L_{j,i}$ shows that this
addition can only increase its expected first moment. Together
with \eqref{eq:moment-gaussian-derivative-cap}, this supplies
the derivative and moment bounds for the smaller covariance
matrices associated with individual distinguished colors.

\section{A positive flow on colorful choices}
\label{sec:flow-search}

This section converts the geometric bounds for covering sums into a
short random search.  We first define the ideal process and prove its
expected work bound.  Later sections implement its initial distribution and
its transition weights with finite precision.

Let \(N\) be an integer of at least two, and let \(n\) be the number
one larger than \(N\).  Number the colors from one through \(n\),
and number their three labels zero, one and two.  Use \(e\) for a label
index from zero through two.  For each color \(i\), let
\(d_{i0},d_{i1},d_{i2}\) be rational vectors in \(\mathbb{R}^N\)
whose sum is zero.  Assume that every colorful square matrix formed
by omitting one color is nonsingular.  Let \(\kappa_i\) be the
positive determinant-weighted covering sum for the square system
omitting color \(i\), as defined in the preceding section.  Let
\(\rho\) be an upper bound for the ratio of the largest of these
constants to the smallest.  The implementation will ensure that
this ratio is at most two on its successful balancing event.

For a colorful choice \(\sigma\), let \(D_\sigma\) be its selected
rectangular matrix, with columns in color order, and let
\(D_{\sigma,-i}\) denote deletion of its column of color \(i\).
Define its signed
cofactor vector \(c\) by
\begin{equation}
 c_i=(-1)^{i-1}\det D_{\sigma,-i},\qquad
 D_\sigma c=0.
 \label{eq:flow-cofactors}
\end{equation}
The first equality defines the signed cofactor.  The second is the
cofactor expansion of a determinant with one repeated row.  Every
coordinate is nonzero by the genericity assumption.  The choice is
feasible precisely when these coordinates have one coherent sign:
its kernel is one dimensional, and feasibility is the existence of
a nonzero nonnegative kernel vector.  Otherwise call the choice
infeasible.  Multiplying the entire cofactor vector by negative one
does not change any construction below.

\subsection{One common cap for all Gaussian sources}

For each omitted color \(i\), let \(L_{-i}\) collect all three
vectors of each remaining color.  Define its covariance \(G_i\)
and its right inverse \(L_{-i}^{\dagger}\) by
\begin{equation}
 G_i=L_{-i}L_{-i}^{\top},\qquad
 L_{-i}^{\dagger}=L_{-i}^{\top}G_i^{-1}.
 \label{eq:flow-covariance}
\end{equation}
The first equality defines a positive definite covariance because
the matrix contains an invertible colorful square.  The second
defines its minimum-norm right inverse.  For a vector \(y\), let
\(\mathcal{L}_i(y)\) be the sum of the first inverse-coordinate
moments in the square system omitting color \(i\).  Every positive
colorful inverse is a preimage of \(y\) under \(L_{-i}\).  Its
coordinate sum is at least its Euclidean norm, and this norm is at
least that of the minimum-norm preimage.  Let \(w_{ji}\) denote the width seminorm
for retained color \(j\) in the system omitting \(i\).
Applying these observations at both targets gives
\begin{equation}
 2\kappa_i\|L_{-i}^{\dagger}y\|
       \le \mathcal{L}_i(y)+\mathcal{L}_i(-y)
       =3\sum_{j\ne i}w_{ji}(y).
 \label{eq:flow-cap-width}
\end{equation}
The inequality averages the two minimum-norm bounds with the
determinant weights.  The equality is the width identity
proved for the first moments.
The summation condition excludes the omitted color.
Sum this relation over the three vectors of color \(i\) and use
the own-color width bound from the preceding section.  It gives
\begin{equation}
 \sum_{e=0}^2\sqrt{d_{ie}^{\top}G_i^{-1}d_{ie}}
       \le\frac92\sum_{j\ne i}\frac{\kappa_j}{\kappa_i}
       \le\frac92N\rho.
 \label{eq:flow-common-cap-bound}
\end{equation}
The first summation starts at label zero and ends at label two.
The first inequality divides the summed width bound by the positive
covering constant; the squared minimum-norm preimage is the displayed
quadratic form.  The next summation excludes the omitted color.
The final inequality uses the ratio bound for each of the
\(N\) retained colors.

When the ratio is at most two, choose a common cap \(a\) by
\begin{equation}
                         a=\frac1{9N}.
 \label{eq:flow-common-cap}
\end{equation}
This equality defines the cap.  The preceding bound ensures that
the product of the cap and each displayed Gaussian norm is at most
one.  For any selected color, label, and cap coordinate \(t\), with
\(t\) in the interval from zero to \(a\), define the
mean vector \(m\) by
\begin{equation}
 m=-tL_{-i}^{\top}G_i^{-1}d_{ie},\qquad
 L_{-i}m=-td_{ie},\qquad
 \|m\|^2=t^2d_{ie}^{\top}G_i^{-1}d_{ie}\le1.
 \label{eq:flow-mean}
\end{equation}
The first equality defines the mean.  The second multiplies by the
matrix and substitutes its covariance.  The third computes the
squared norm using that same covariance, and the final inequality
uses the cap bound.  Each retained color block of this mean sums to zero, because the
three corresponding columns of \(L_{-i}\) sum to zero.  For the
implemented dyadic cap coordinate, the mean is rational.  Compute its
squared norm exactly and abort if it exceeds one.  This test
preserves the initializer's input promise even after inaccurate
balancing estimates, and never aborts on the successful balancing
event.

\subsection{Positive mass and local conservation}

Let \(\phi_i\) be the centered Gaussian density with covariance
\(G_i\).  For a nonnegative real coordinate \(s\), define the
clipped function \(\psi\) by
\begin{equation}
                   \psi(s)=\min\{s/a,1\}.
 \label{eq:flow-clipped-coordinate}
\end{equation}
This equality defines the continuous clipping at the common cap.
For a colorful choice, use coordinates \(x\) in the nonnegative
orthant of \(\mathbb{R}^n\), and define a vector field \(F_\sigma\)
by
\begin{equation}
 F_\sigma(x)=c\sum_i c_i\psi(x_i)\phi_i(D_\sigma x).
 \label{eq:flow-field}
\end{equation}
The equality defines the field.  The Gaussian factors are constant
along its kernel direction, by \eqref{eq:flow-cofactors}.  Define
\(\mu_\sigma\) as the integral of its weak divergence over the
orthant.  The divergence and total positive mass are
\begin{equation}
 \begin{aligned}
 \operatorname{div}F_\sigma(x)
   &=\sum_i\frac{c_i^2}{a}
             \mathbf1_{\{0<x_i<a\}}\phi_i(D_\sigma x),\\
 \mu_\sigma
   &=\sum_i\frac{c_i^2}{a}
       \int_{\substack{x\ge0\\x_i\le a}}
                            \phi_i(D_\sigma x)\,\mathrm{d}x.
 \end{aligned}
 \label{eq:flow-positive-mass}
\end{equation}
The first equality differentiates the clipped coordinate along the
cofactor vector.  The first indicator condition requires a positive
coordinate; the second restricts it below the cap.
The second equality defines total mass by integrating this
nonnegative divergence.  The first domain condition selects the
nonnegative orthant.  The second selects the capped coordinate strip.
Continuity of the clipped function means that there is no additional
measure on the cap surface.

Each distinguished-color contribution to this mass is positive and
finite.  Introduce the physical target by
\(y=D_\sigma x\), which defines the image of the nonnegative
coordinates, and the cap coordinate by \(t=x_i\), which retains
the distinguished coordinate.  This change of variables has forward Jacobian of absolute
value \(|c_i|\), by the determinant of the augmented matrix, so
\(\mathrm{d}x=|c_i|^{-1}\,\mathrm{d}y\,\mathrm{d}t\) by the change-of-variables formula.
Dropping the remaining coordinate restrictions bounds that
contribution by \(|c_i|\), because the Gaussian integrates to one
and the interval has length \(a\).  A small open box with positive
coordinates and distinguished coordinate strictly between zero and
the cap proves strict positivity.

Fix a facet color \(j\), a colorful square matrix \(A\) on the
other colors, and a distinct distinguished color \(i\).  For each
completion label \(q\), write \(c^{(q)}\) for its rectangular
cofactor vector, oriented in color
order.  The cofactor \(c_j\) is common to the three completions;
the three values of \(c_i\) sum to zero by centering of color
\(j\).  For a real argument, a subscript \(+\) denotes its maximum
with zero.  Define coefficients \(b_q\), their positive sum \(S_+\),
and the common positive facet integral \(I_{ij}(A)\) by
the following formulas.  Let \(s\) denote the nonnegative coordinate
vector on this facet, indexed by the retained colors.
\begin{equation}
 \begin{aligned}
 b_q&=-c_jc_i^{(q)},&
 S_+&=\sum_{q=0}^2(b_q)_+,\\
 I_{ij}(A)&=\int_{s\ge0}\psi(s_i)\phi_i(As)\,\mathrm{d}s.
 \end{aligned}
 \label{eq:flow-facet-data}
\end{equation}
The first equality defines the outward coefficient.  The second
defines the total positive coefficient.  Its summation starts at
label zero and ends at label two.  The last equality defines the
common facet integral.  Its domain condition restricts the
coordinates to the nonnegative orthant.  This integral is
finite because \(A\) is nonsingular and the clipped factor is at
most one.  It is positive on an open subset of that orthant.

For two distinct completion labels \(q\) and \(t\), route a
nonnegative amount \(A^{ij}_{qt}\) according to
\begin{equation}
 A^{ij}_{qt}=
 \begin{cases}
 (b_q)_+(-b_t)_+I_{ij}(A)/S_+,&S_+>0,\\
 0,&S_+=0.
 \end{cases}
 \label{eq:flow-routing}
\end{equation}
The equality defines the routing.  The first case applies when some
outward coefficient is positive and distributes its mass among the
negative coefficients.  The second case handles a zero total, when
all coefficients vanish because their sum is zero.  Each row sum is
its positive outward coefficient times the common integral, and
each column sum is the corresponding incoming magnitude times that
integral.  Thus the construction conserves each distinguished color's supply and
demand.  The sums use positive quantities throughout.

For two distinct colorful choices \(\sigma\) and \(\tau\), define
the transition flow \(A_{\sigma\tau}\) by summing these amounts over
distinguished colors and facets.  Only choices differing in one color have a nonzero flow.
A row has at most twice the number of colors as possible destinations
and at most twice the product of the number of colors and the
dimension as constituent terms.  At a feasible choice all cofactor
products have positive sign, so every outward coefficient is
negative and no flow leaves it.

\subsection{The source identity on an infeasible choice}

Fix an infeasible choice and abbreviate its matrix by \(D\).
Cauchy--Binet gives
\begin{equation}
                      \|c\|^2=\det(DD^{\top}).
 \label{eq:flow-fiber-normalization}
\end{equation}
The equality sums the squared maximal minors, which are precisely
the squared signed cofactors.  For a target \(y\), define the
orthogonal transverse section \(\bar{x}(y)\) and its kernel
coordinate \(t\) by
\begin{equation}
 \bar{x}(y)=D^{\top}(DD^{\top})^{-1}y,\qquad
 x=\bar{x}(y)+tc,\qquad \mathrm{d}x=\mathrm{d}y\,\mathrm{d}t.
 \label{eq:flow-fiber-coordinates}
\end{equation}
The first equality defines the minimum-norm section.  The second
parametrizes its affine kernel fiber.  The last equality combines
the transverse Jacobian, the reciprocal square root of the
determinant in \eqref{eq:flow-fiber-normalization}, with the speed
\(\|c\|\) of the kernel coordinate.  Their product is one.

Because the cofactor vector has both signs, its intersection with
the nonnegative orthant is empty or a compact interval.  Let its
endpoints be \(t_-(y)\) and \(t_+(y)\) when it is nonempty, and
let \(v(t;y)\) be the scalar multiplier of \(c\) in
\eqref{eq:flow-field} on this fiber.  At the lower endpoint the
vanishing coordinate has positive cofactor, and at the upper
endpoint it has negative cofactor.  The fundamental theorem of
calculus gives
\begin{equation}
 \int_{t_-(y)}^{t_+(y)}
       \operatorname{div}F_\sigma(\bar{x}(y)+tc)\,\mathrm{d}t
                      =v(t_+(y);y)-v(t_-(y);y).
 \label{eq:flow-fiber-balance}
\end{equation}
The equality integrates the derivative of the scalar multiplier
along the fiber.  A facet-to-target change of variables divides by
the absolute cofactor of the facet, so the right side is exactly
the signed outward boundary flux.

All boundary terms are integrable: for the facet omitting color
\(j\), change variables by its invertible square matrix.  Its
Jacobian cancels the absolute facet cofactor, and the remaining
integral is bounded by \(|c_i|\) for distinguished color \(i\).
Ties between facet endpoints lie in a finite union of lower
dimensional target subspaces and have Gaussian measure zero.
Let \(O_\sigma\) denote total flow leaving the choice.
Consequently integration over targets and the exact routing yield
\begin{equation}
 O_\sigma-\sum_{\tau\ {\text{infeasible}}}A_{\tau\sigma}
                         =\mu_\sigma>0.
 \label{eq:flow-source-identity}
\end{equation}
The equality sums the signed facet fluxes, with outgoing and incoming
parts separated before summing over distinguished colors.  The
strict inequality is the positivity of the strip mass proved above.
The summation restricts incoming flow to infeasible choices because
feasible choices emit none.

\subsection{The total source and the initial distribution}

For fixed distinguished color \(i\), fix its selected label \(e\)
and its cap coordinate \(t\).  The change of variables used for
\eqref{eq:flow-positive-mass} leaves one absolute determinant.
Summing over all omitted colorful squares whose inverse image of
the shifted target is nonnegative gives \(\kappa_i\).  Summing
also over the three labels and integrating the normalized Gaussian
and cap coordinate gives the following masses.
Let \(T_i\) denote total mass from distinguished color \(i\), and
let \(T\) denote the mass from all colors.  Then
\begin{equation}
 T_i=3\kappa_i,\qquad
 T=\sum_i T_i=3\sum_i\kappa_i.
 \label{eq:flow-total-source}
\end{equation}
The first equality is this change-of-variables computation for one
distinguished color.  The next equality defines total mass by
summing those contributions.  The final equality substitutes their
values.  Feasible choices are included in this source mass.

To sample the normalized contribution of a fixed distinguished
color, choose its label uniformly, choose the cap coordinate
uniformly, and independently draw a physical centered Gaussian with
covariance \(G_i\).  Sample an omitted colorful square with weight
its absolute determinant among those giving a nonnegative inverse
of the shifted target.  Equation~\eqref{eq:flow-mean} expresses this
target as the image under \(L_{-i}\) of a standard Gaussian with
the supplied bounded mean.  The initializer section implements
exactly the resulting finite-choice marginal to prescribed total
variation accuracy.

Define an ideal initial distribution \(\nu\) by choosing the
distinguished color uniformly.  Denote the component of \(\mu_\sigma\) from color
\(i\) by \(\mu_{\sigma,i}\).  Then
\begin{equation}
 \nu_\sigma=\frac1n\sum_i\frac{\mu_{\sigma,i}}{3\kappa_i}
                  \le\rho\frac{\mu_\sigma}{T}.
 \label{eq:flow-source-domination}
\end{equation}
The equality normalizes each selected component using
\eqref{eq:flow-total-source}.  The inequality bounds the ratio of
the mean covering constant to each individual one by \(\rho\),
using their assumed maximum-to-minimum ratio.  This is the sole
domination property needed by the search.

\subsection{Bounding the total outgoing flow}

Let \(G\) be the covariance formed from all vectors, and let
\(Y_i\) and \(Y\) be centered Gaussians with covariances \(G_i\)
and \(G\), respectively.  For distinct colors \(i,j\), let
\(L_{j,i}\) be the first inverse-coordinate moment at coordinate
\(i\) in the square system omitting \(j\).  Convexity of this
function and addition of the independent missing Gaussian component
give the following estimate.  Let \(B_0\) denote the first-moment
constant specified in its last equality.
\begin{equation}
 \mathbb{E} L_{j,i}(Y_i)\le\mathbb{E} L_{j,i}(Y)
                  \le B_0\kappa_i,\qquad
 B_0=\frac{9\sqrt{2/\pi}}2[1+\rho+4\rho(n-2)].
 \label{eq:flow-first-moment}
\end{equation}
The first inequality is conditional Jensen.  The second is the
width and repeated-color estimate proved in the preceding section.
The equality defines its explicit constant.

Choose a rational number \(R_f\), at least one, that
simultaneously bounds the product of \(\sqrt{N+1}\) and the largest
row norm of \(A^{-1}G_i^{1/2}\), over every square matrix and
distinguished color that can occur on a facet.  Rational determinant
bounds give such a value with polynomial binary length, without
enumerating those matrices.  Define a factor \(C_f\) by
\begin{equation}
                     C_f=\sqrt{4\log(R_f/a)+2}.
 \label{eq:flow-logarithmic-factor}
\end{equation}
This equality defines the factor in the multiscale derivative
estimate.  Fix distinct colors \(i,j\), a direction \(v\) in
the physical space, and the square matrices \(A\) that omit
color \(j\).  Write \(u_A=A^{-1}Y_i\), which defines the inverse
coordinates of this Gaussian target.  The multiscale estimate
from the preceding section states
\begin{equation}
 \mathbb{E}\sum_{A:\,u_A>0}|\det A|\,
       |(A^{-1}v)_i|\min\{(u_A)_i/a,1\}
 \le C_f\sqrt{v^{\top}G_i^{-1}v}\,
                          \mathbb{E} L_{j,i}(Y_i).
 \label{eq:flow-directional-charge}
\end{equation}
The summation condition selects the
colorful squares whose inverse target is strictly positive; boundary
targets have probability zero.  The inequality is the Gaussian
directional bound with the stated inverse-row bound and cap.
The index \(i\) is the retained
color coordinate within each square.

For completion label \(e\) of color \(j\), let \(c^{(e)}\)
be the cofactor vector of the completed rectangular matrix.  Its
kernel equation gives
\begin{equation}
              c_i^{(e)}=-c_j(A^{-1}d_{je})_i.
 \label{eq:flow-facet-cofactor-ratio}
\end{equation}
This equality solves the cofactor kernel equation for the retained
coordinate.  Indeed \(A c_{-j}^{(e)}=-d_{je}c_j\) is the kernel equation
with the facet column separated; solve it using the invertible
facet matrix.  In the facet integral the target
Jacobian divides by \(|c_j|\), while the outward coefficient
is \(-c_jc_i^{(e)}\).  The resulting positive term is
\(|\det A|[(A^{-1}d_{je})_i]_+\) times the expected clipped
coordinate restricted to the event \(A^{-1}Y_i>0\), which
selects all positive retained inverse coordinates.
Thus \eqref{eq:flow-directional-charge} bounds
each distinguished-color facet contribution by its direction norm, the
factor \(C_f\), and the first moment in
\eqref{eq:flow-first-moment}.

All facet directions from colors other than \(i\) occur in its
covariance.  Thus
\begin{equation}
 \sum_{j\ne i,e}d_{je}^{\top}G_i^{-1}d_{je}=N,\qquad
 \sum_{j\ne i,e}\sqrt{d_{je}^{\top}G_i^{-1}d_{je}}
                          \le\sqrt3\,N.
 \label{eq:flow-directions}
\end{equation}
The first summation excludes the distinguished color and includes
all three labels.  Its equality takes the trace of the covariance
identity.  The second summation uses the same retained colors and
labels.  Its inequality is Cauchy--Schwarz over the three labels of
each of the \(N\) retained colors.
At a fixed facet the three signed directional derivatives sum to
zero, so their positive parts sum to half their absolute values.
Let \(O_i\) be total outgoing flow from distinguished color \(i\),
and let \(O\) be total outgoing flow from all colors.  Let
\(P_*\) denote the dimension-and-encoding upper bound for their
normalized total, specified in the last equality below.
The derivative estimate and \eqref{eq:flow-directions} imply
\begin{equation}
 O_i\le\tfrac12 C_fB_0\kappa_i\sqrt3\,N,\qquad
 \frac OT\le P_*,\qquad
 P_*=\frac{3\sqrt{6/\pi}}4
        [1+\rho+4\rho(n-2)]N C_f.
 \label{eq:flow-global-bound}
\end{equation}
The first inequality sums the distinguished-color directional bounds and uses
the one-half positive-part identity.  The second sums over colors
and divides by \eqref{eq:flow-total-source}.  The last equality
defines the resulting explicit upper bound after substituting
\eqref{eq:flow-first-moment}.  With constant balance, this quantity
is polynomial in the dimension and the binary input length because
only a logarithm of the inverse-matrix bound occurs.

\subsection{A finite telescoping argument}

Let \(\mathcal{B}\) be the finite set of infeasible colorful choices
and let \(\mathcal{G}\) be the feasible set.  Define row vectors
\(\pi,v\) on \(\mathcal{B}\) and a matrix \(P\) on that set by
\begin{equation}
 \pi_\sigma=\mu_\sigma/T,\qquad
 v_\sigma=O_\sigma/T,\qquad
 P_{\sigma\tau}=A_{\sigma\tau}/O_\sigma.
 \label{eq:flow-transition-matrix}
\end{equation}
The first equality defines normalized new mass on infeasible
choices.  The second defines normalized outgoing mass.  The last
defines transition probabilities before absorption.  The
denominator is positive by \eqref{eq:flow-source-identity}; the
missing row mass is the probability of moving to a feasible choice.
The same identity gives
\begin{equation}
                              \pi=v-vP.
 \label{eq:flow-row-balance}
\end{equation}
The equality rewrites incoming mass as the row-vector product,
using the definition of the transition probabilities.
For a positive integer \(k\), multiplication and telescoping give
\begin{equation}
              \sum_{j=0}^{k-1}\pi P^j=v-vP^k\le v.
 \label{eq:flow-telescope}
\end{equation}
The summation index enumerates the first \(k\) powers beginning
with the identity matrix.  The equality sums successive copies of \eqref{eq:flow-row-balance}
multiplied by powers of the matrix.  The inequality drops a
nonnegative row vector.

Start with the normalized source distribution and stop immediately at a feasible
choice.  Let \(J\) count the actual transitions, including the
final transition into a feasible choice, and let \(\mathbf1\) be
the all-ones column indexed by the infeasible choices.  Monotone convergence
and the preceding bound give
\begin{equation}
 \mathbb{E}_{\mu/T}J
      =\sum_{j\ge0}\pi P^j\mathbf1
      \le\sum_{\sigma\in\mathcal{B}}v_\sigma
      =O/T\le P_*.
 \label{eq:flow-expected-steps}
\end{equation}
The first equality is the tail-sum identity for the number of
transitions.  Its index condition includes all nonnegative integers.
The next inequality applies \eqref{eq:flow-telescope} and monotone
convergence.  The second equality substitutes the outgoing-mass
definition; feasible choices have no outgoing flow.  The last
inequality is \eqref{eq:flow-global-bound}.
The same argument and \eqref{eq:flow-source-domination} imply
\begin{equation}
                         \mathbb{E}_\nu J\le\rho P_*.
 \label{eq:flow-dominated-steps}
\end{equation}
The inequality multiplies the pointwise domination by each
nonnegative transition-matrix power and sums the resulting tail
probabilities.  This proves almost-sure absorption under the ideal
initial distribution and gives the polynomial jump cap used by the finite
algorithm.  The algorithm never forms this matrix, enumerates the
choice set, or evaluates a source mass: it computes only the
positive local outgoing terms at its current choice.

\section{A rational mixed-discriminant primitive}
\label{sec:explicit-md-bit-bound}

The counting input in this subsection is the homogeneous theorem of
Chen--Liu~\cite[Theorem~5.1 and Remark~A.4]{ChenLiuCommonBases2026}.  We make its
dependence explicit for rational positive semidefinite (PSD) matrices.
Logarithms in encoding bounds have base two.

\begin{lemma}[Rational PSD coefficient oracle]
Let \(s\) be a positive integer and let \(A_1,\ldots,A_s\) be rational
positive semidefinite matrices of order \(s\), of total binary encoding
length \(L\).  Matrix indices run from one through \(s\).  Let
\(x_1,\ldots,x_s\) be commuting indeterminates, and use
\(\operatorname{len}\) for the binary encoding length of a rational
argument.  Given rational relative error and failure allowances
\(\epsilon\) and \(\delta\), both strictly between zero and one half,
consider the coefficient
\[
 \mathcal{D}(A_1,\ldots,A_s)
   =[x_1\cdots x_s]\det\!\left(\sum_i x_iA_i\right).
\]
This equality defines the unnormalized mixed discriminant by
coefficient extraction.  Define also
\(D_s(A_1,\ldots,A_s)=\mathcal{D}(A_1,\ldots,A_s)/s!\), which
specifies our normalized mixed discriminant.  For any rational matrix
\(A\) of order \(s\), \(D_s(A,\ldots,A)=\det A\), because the
squarefree coefficient in the \(s\)th power of the sum of the variables
is \(s!\).  Either normalization admits a relative-error estimate with
failure probability at most \(\delta\), using
\begin{equation}
 O\!\left(\operatorname{len}(\epsilon)+\operatorname{len}(\delta)\right)
 +\widetilde{O}\!\left(
   s^{36}\bigl(L+\log(s+1)+\log(1/\epsilon)+1\bigr)^4
   \epsilon^{-2}\log(2/\delta)\right)
 \label{eq:PB1}
\end{equation}
bit operations and random bits on every execution.  The bound follows
from the homogeneous counting theorem and the integer implementation
proved below; the tilde suppresses only polylogarithmic factors.
A zero coefficient is returned as zero on every execution.
\end{lemma}

\begin{proof}
Read the rational tolerances and replace each by a dyadic number
between one half of it and itself.  Binary length comparisons take
linear time in their encodings.  The smaller tolerances strengthen
the guarantees and change \eqref{eq:PB1} by only an absolute factor.  All
subsequent tolerance encodings are these short dyadic ones.

Let \(Q\) be the product of the positive input denominators.  Define
the integer matrices \(B_i\), the entry bound \(U\), and the minor
bound \(H\) by
\begin{equation}
 B_i=QA_i,\qquad
 U=\max\{1,\max_{i,j,k}|(B_i)_{jk}|\},\qquad
 H=\max\{2,s!U^s\}.
 \label{eq:PB2}
\end{equation}
The first equality clears all input denominators.  The second defines
a common bound for the integer entries.  The third bounds every minor
by its determinant expansion, while ensuring a positive logarithmic
scale.  The logarithms of \(Q\) and \(U\) are consequently bounded
by a constant multiple of \(L\), and that of \(H\) by a constant
multiple of \(s(L+\log(s+1))\).

Perform symmetric pivoted rational elimination on each
\(B_i\), pivoting on a positive diagonal of the remaining Schur
complement.  A positive semidefinite matrix with zero diagonal is
zero, so elimination stops without dividing by zero.  In one such
factorization, let \(\Delta_k\) be the positive determinant of the
leading pivoted principal submatrix at its \(k\)th retained column;
let \(\Delta_0\) denote one.  For each matrix index \(i\), let
\(E_i\) label its retained columns, with disjoint labels across
matrices.  For the label \(e\) of the \(k\)th retained column,
the bordered-minor formula supplies a rational vector \(v_e\), a
positive rational coefficient \(c_e\), and an integer vector \(W_e\)
with
\begin{equation}
 A_i=\sum_{e\in E_i}c_ev_ev_e^\top,\qquad
 c_e=\frac{\Delta_k}{Q\Delta_{k-1}},\qquad
 W_e:=\Delta_kv_e\in\mathbb{Z}^s,\qquad
 \|W_e\|_\infty\le H.
 \label{eq:PB3}
\end{equation}
The first equality is the factorization.  The second is the
successive-principal-minor formula for the pivot, divided by \(Q\).
The third defines the column after multiplying by its common
denominator; the bordered-minor formula proves its integrality.
The fourth bounds these integer numerators by \eqref{eq:PB2}.  The same
principal minor clears the whole column.

If any \(E_i\) is empty, return zero.  Otherwise let \(E\) be their
disjoint union and \(m\) its cardinality.  There are at most \(s^2\)
labels, because every matrix contributes at most \(s\) columns.
Let \(V\) be the matrix with columns \(v_e\) in label order, and let
\(V_S\) denote the columns indexed by a subset \(S\) of \(E\).
If \(V\) fails the exact rank test for rank \(s\), return zero.
Both zero branches are valid because the determinant polynomial
then has zero squarefree coefficient.

Define weights \(\mu\) and \(\nu\) on subsets of \(E\).  For
an \(s\)-element subset \(S\), and an arbitrary subset \(T\), put
\begin{equation}
 \mu(S)=\det(V_S)^2\prod_{e\in S}c_e,
 \qquad
 \nu(T)=\mathbf1\{E_i\setminus T\text{ has one element for every }i\}.
 \label{eq:PB4}
\end{equation}
The first equality defines the squared-determinant weight.  The
second defines the indicator of omitting one element from each
block.  Set \(\mu\) to zero on all other subsets.  These weights
are homogeneous of degrees \(s\) and \(m-s\), respectively.
Let \(x_e\), indexed by \(E\), be a new family of commuting
indeterminates, and let \(x\) denote their tuple.  For any weight
\(\rho\) on subsets, write
\(g_\rho(x)=\sum_S\rho(S)\prod_{e\in S}x_e\); this defines its
generating polynomial, with the sum over all subsets of \(E\).
Use \(x^E\) for the product of all indexed indeterminates, \(e_j\)
for the elementary symmetric polynomial of nonnegative integer
degree \(j\), and \(x_{E_i}\) for the tuple of variables in block
\(E_i\).  Then
\begin{equation}
 \begin{split}
 g_\mu(x)
   &=\det\!\left(\sum_{e\in E}c_ex_ev_ev_e^\top\right),\\
 g_\nu(x)&=\prod_i e_{|E_i|-1}(x_{E_i}),\\
 [x^E]\bigl(g_\mu(x)g_\nu(x)\bigr)
   &=\sum_S\mu(S)\nu(E\setminus S)\\
   &=\sum_{\substack{S\text{ chooses one element}\\\text{from every block}}}
         \det(V_S)^2\prod_{e\in S}c_e
     =\mathcal{D}(A_1,\ldots,A_s).
 \end{split}
 \label{eq:PB4a}
\end{equation}
The first equality is Cauchy--Binet applied to
\(V\operatorname{diag}(c_ex_e)V^\top\).  The second enumerates
all ways to omit one element of each block.  The third pairs
complementary subsets when extracting the squarefree coefficient.
The fourth uses the indicator \(\nu(E\setminus S)\) to retain
precisely the transversals of the blocks.  The fifth groups the
variables of the first determinant by their blocks and then uses
the definition of \(\mathcal{D}\).

Both generating polynomials are log-concave on the positive orthant.
The affine matrix for \(g_\mu\) in \eqref{eq:PB4a} is positive definite there:
the columns span \(\mathbb{R}^s\) and the coefficients are positive.
Let \(k\) be the integer size of a block, with \(k\) at least two,
and let \(\mathbf1\) now be the vector of \(k-1\) ones.  Write
\(x_1,\ldots,x_k\) for its block variables.  Its polynomial has the representation
\begin{equation}
 e_{k-1}(x_1,\ldots,x_k)
   =\det\!\left(\operatorname{diag}(x_1,\ldots,x_{k-1})
                   +x_k\mathbf1\mathbf1^\top\right).
 \label{eq:PB4b}
\end{equation}
This equality follows from the matrix determinant lemma: its
expansion consists of the product of the first \(k-1\) variables,
and the \(k-1\) products containing \(x_k\) and omitting one of
them.  The affine matrix is positive definite on the positive
orthant.  For a positive definite matrix \(M\), a symmetric
matrix \(C\) of the same order, and a scalar line parameter \(t\),
\begin{equation}
 \left.\frac{\mathrm{d}^2}{\mathrm{d}t^2}\log\det(M+tC)\right|_0
   =-\operatorname{tr}(M^{-1}CM^{-1}C)\le0.
 \label{eq:PB4c}
\end{equation}
The equality follows by differentiating log determinant twice.
The inequality holds because the trace is the sum of the squares
of the eigenvalues of \(M^{-1/2}CM^{-1/2}\).  A singleton block
contributes the constant one; taking logarithms in the product
for \(g_\nu\) adds the concave logarithms.  This verifies the
ordinary homogeneous log-concavity hypotheses of the counting
theorem without an additional basis-polynomial theorem.

Let \(S_0\) be an independent \(s\)-element set obtained by an exact
greedy rank computation.  Its \(\mu\)-weight is positive.
Choose one element of every block and let \(T_0\) be the complement
of those choices.  Its \(\nu\)-weight is one.  These are the two
supported initial states required by the theorem.  If \(m\) equals
\(s\), every block is a singleton and \(\nu\) has degree zero.
In that case \eqref{eq:PB4a} is the single value \(\mu(E)\), computed by
one exact rational determinant.  Otherwise both degrees are positive.
Every requested weight, including exact zeros, can be evaluated by
one determinant or by block-membership tests.  The algorithm does
not expand either generating polynomial.

For a column \(e\), denote the consecutive positive principal
minors \(\Delta_k,\Delta_{k-1}\) by \(h_e,g_e\), respectively.
For an \(s\)-element subset \(S\), let \(W_S\) be the square matrix
whose columns are the integer vectors \(W_e\) indexed by \(S\),
in their fixed ground-set order.  Define the integer multiplier
\(D\) and the rescaled weight \(\mu_{\mathrm{int}}\) by
\begin{equation}
 D=\prod_{e\in E}h_eg_e,\qquad
 \mu_{\mathrm{int}}(S)=D Q^s\mu(S)
   =\frac{D}{\prod_{e\in S}h_eg_e}\det(W_S)^2.
 \label{eq:PB5}
\end{equation}
The first equality defines the positive integer multiplier.
The second defines a constant rescaling of \(\mu\).  The third
cancels one column-denominator factor against its pivot numerator
using \eqref{eq:PB3}.  The resulting denominator is a subproduct of \(D\),
so the weight is an integer.  This rescaling preserves support,
log-concavity, and coefficient range.  Divide the counting answer
by the known integer \(DQ^s\) afterward.

For a nonzero weight \(\rho\), let \(R_\rho\) be the ratio of
its largest positive value to its smallest positive value.  For
every supported \(s\)-element set \(S\), \eqref{eq:PB2}--\eqref{eq:PB5} give
\begin{equation}
 H^{-2s}\le Q^s\mu(S)\le(s!)^2H^{2s},\qquad
 R_\mu\le (s!)^2H^{4s},\qquad R_\nu=1.
 \label{eq:PB6}
\end{equation}
The first lower bound uses a nonzero integer determinant of absolute
value at least one and a denominator at most \(H^{2s}\).
The next upper bound uses the determinant expansion and a positive
integer denominator.  Dividing these two bounds gives the range
bound for \(\mu\).  The final equality holds because all positive
\(\nu\)-weights are one.  \eqref{eq:PB5} also bounds the integer-weight
length by \(O((m+s)\log H+s\log(s+1))\) bits.

Define the counting theorem's gap bound \(B\), its positive
overlap penalty \(t\), and its coordinate-update cap \(K\) by
\begin{equation}
 B=2m+\left\lceil\log_2((s!)^2H^{4s})\right\rceil,\qquad
 t=(256m^2)^{-1},\qquad
 K=\left\lceil128B(4m)^2\right\rceil+1.
 \label{eq:PB7}
\end{equation}
The first choice is the theorem's gap bound with \eqref{eq:PB6} substituted.
The second is its prescribed overlap penalty.  The third is its
unconditional coordinate-update cap.  Thus
\begin{equation}
 B=O\!\left(s^2(L+\log(s+1))\right),\qquad
 K=O(m^2B).
 \label{eq:PB8}
\end{equation}
The first estimate substitutes the bound on \(\log H\) and the
at most \(s^2\) column labels into \eqref{eq:PB7}.  The second expands the
ceiling in the definition of the cap.

Let \(a\) be the positive rational update factor and \(k_e\)
the signed number of updates to coordinate \(e\).  The source
uses \(a=(32m+1)/(32m)\), which specifies its arithmetic update
factor.  Define its field coordinate by \(z_e=a^{k_e}\), because each
update multiplies or divides that coordinate by the factor.
The sum of the absolute exponents is at most \(K\).
Define a common denominator \(D_a\) and integer field numerators
\(Z_e\) by
\begin{equation}
 D_a=((32m+1)(32m))^K,\qquad
 Z_e=(32m+1)^{K+k_e}(32m)^{K-k_e},\qquad z_e=Z_e/D_a.
 \label{eq:PB9}
\end{equation}
The first equality chooses a denominator that covers all capped
fields.  The second defines its integer numerators; their exponents
are nonnegative by the update cap.  The third cancels equal powers
and recovers the field coordinate.  A field update is an exact
integer multiplication and division.  For a current subset \(S\), removed element \(u\), and
reinserted element \(e\), the reinsertion weights are the
integers \(Z_e\mu_{\mathrm{int}}(S-u+e)\), or the analogous
weights for \(\nu\).  Sums of at most \(m\) such integers add
only \(\log m\) bits.

For a terminal state or the normalization by the product \(z^E\)
of all field coordinates, compute the single combined exponent
of \(a\).  Its absolute value is at most \(2K\), since each
element occurs at most twice in a pair of subsets.  Compute that
power by repeated squaring, rather than multiplying the common
denominator separately for every element.  The remaining factors
are powers of \(t\), one integer weight, and at most \(2m\)
empirical frequencies.  Choose an operand-length bound \(X\) satisfying
\begin{equation}
 \begin{aligned}
 X&=O\!\left(
    m^2B\log(m+1)+(m+s)\log H
       +m\log\frac{2B}{\epsilon}+1\right)\\
   &=\widetilde{O}\!\left(s^6
       (L+\log(s+1)+\log(1/\epsilon)+1)\right).
 \end{aligned}
 \label{eq:PB10}
\end{equation}
The first estimate accounts, in order, for field powers, integer
weights, and products of empirical frequencies.  The second
substitutes \eqref{eq:PB8}, the at most \(s^2\) labels, and the bound on
\(\log H\).

Chen--Liu Theorem~5.1 bounds arithmetic operations and value queries
at constant confidence by
\begin{equation}
 O\!\left(m^{10}B^2\epsilon^{-2}
             \log^2\frac{2B}{\epsilon}\right).
 \label{eq:PB11}
\end{equation}
This is the proved homogeneous bound for the cited algorithm.  It is
distinct from the resource bound of the current executable Lean backend;
the formalization scope is specified in the AI Use Statement.
One coefficient query computes
a determinant on \(s\) rows with entries bounded by \(H\), using
integer elimination with exact divisions, followed by the integer
products and divisions of \eqref{eq:PB5}.
Cubic elimination on minors of
\(O(s(\log H+\log(s+1)))\) bits gives query bit cost
\(\widetilde{O}(s^7(L+\log(s+1))^2)\).  Other rational operations
cost \(\widetilde{O}(X^2)\) with schoolbook arithmetic.  The latter
bound dominates the query cost.  In \eqref{eq:PB11} the column count contributes
\(s^{20}\), the squared gap contributes \(s^4\), and \eqref{eq:PB10}'s
squared operand length contributes \(s^{12}\).  Their product is
the power of \(s\) in \eqref{eq:PB1}; repeated squaring contributes only
logarithmic factors.

Implement rational choices by fair coins with the source's fixed
logarithmic cap per choice.  A union bound allocates at most one
sixty-fourth additional failure probability.  The pre-cap confidence
is at least fifteen sixteenths, so the capped confidence remains
strictly greater than one half.  Independent median amplification
supplies the factor \(\log(2/\delta)\) in \eqref{eq:PB1}.

Every state remains supported on every history: exchange transitions
assign exactly zero probability to zero-weight states.  When the
source conditions on memberships, a supported sampled state in the
empirically selected branch supplies its next supported initial
state even if the estimate was inaccurate.  By the nonnegative
summands of \eqref{eq:PB4a}, a zero target has no supported complementary pair.
The final complementary-pair statistic is then identically zero,
including on capped runs, which return zero.  For a positive target,
the imported counting theorem supplies the relative guarantee.
Dividing by the exact factorial \(s!\) gives the normalized oracle
with the same bounds.
\end{proof}

\section{Explicit estimation for centered Gale triangles}
\label{sec:gale-value}

The cover values used by the search are mixed volumes of triangles.
Their individual affine dimensions may be smaller than the ambient
dimension.  The following construction exploits their explicit vertices
and avoids individual inner-radius assumptions.

Let \(D\) be a positive integer.  For each color index \(i\) among the
first \(D\) positive integers, let \(P_i\) be the convex hull of three
rational vectors \(v_{i0},v_{i1},v_{i2}\) in \(\mathbb{R}^D\).
Assume that their sum is zero and each vector has Euclidean norm at
most two.  Let \(E\) be an invertible matrix whose column of color
\(i\) is the difference of two vertices of that color.  Write \(V\)
for mixed volume normalized to equal ordinary volume on repeated
arguments, and write \(B_D\) for the unit Euclidean ball.
Define the target value \(m_0\), the common sum \(S\), and a positive
lower bound \(v_*\) by
\begin{equation}
 m_0=V(P_1,\ldots,P_D),\qquad
 S=\sum_i P_i,\qquad v_*=\frac{|\det E|}{D!}.
 \label{eq:gale-value-input}
\end{equation}
The first equality defines the target mixed volume.  The second
defines the Minkowski sum of the triangles.  The third defines the
determinant lower bound that will be justified next.
The selected edge segments lie in their respective triangles.
Translation invariance, the parallelotope volume formula, and
monotonicity of mixed volume give
\begin{equation}
                m_0\ge v_*>0.
 \label{eq:gale-value-lower}
\end{equation}
The first inequality applies monotonicity to those actual edge segments
and then translates each segment to the origin.  The strict inequality
uses the assumed invertibility of \(E\).

\subsection{A bounded balancing witness}

For each color, let \(P_{-i}\) denote the tuple of all other triangles,
and define a positive scale \(t_i^*\) by
\begin{equation}
             t_i^*=\frac{V(P_{-i},S)}{m_0}.
 \label{eq:gale-value-witness}
\end{equation}
This equality defines the witness; it is used in the proof and need
not be computed.  Multilinearity, nonnegativity, and containment in
the radius-two ball imply
\begin{equation}
        1\le t_i^*\le\frac{D4^D}{v_*}.
 \label{eq:gale-value-witness-range}
\end{equation}
The first inequality keeps the term in which the final argument is
\(P_i\).  For the second, replace every triangle by its containing
ball, use that \(S\) lies in the radius-\(2D\) ball, bound the volume
of the radius-two ball by that of its containing cube, and apply
\eqref{eq:gale-value-lower}.

For two distinct colors \(i,j\), a bilinear consequence of the
Alexandrov--Fenchel inequality gives
\begin{equation}
 V(P_{-i},P_j)V(P_{-j},S)
              \le 2m_0 V(P_{-i},S).
 \label{eq:gale-value-balance}
\end{equation}
This is \eqref{eq:cover-reverse-af} with the first triangle, the
second triangle, and the common sum as its three specified bodies;
the tuple of other colors remains fixed.  The proof there covers
lower-dimensional bodies by continuity.  The positive denominator
in \eqref{eq:gale-value-lower} permits division.  Consequently every
single replacement ratio of the scaled tuple \((t_i^*P_i)_i\) is at
most two.  In dimension one only self-replacement occurs, and its
ratio is one by cancellation.

\subsection{Exact rational rounding of a field}

Let \(t\) be a vector of positive rational scales and let \(S(t)\)
denote the sum of the scaled triangles.  Define a rational matrix
\(M(t)\) by
\begin{equation}
 S(t)=\sum_i t_iP_i,\qquad
 M(t)=\sum_i t_i^2\sum_{e=0}^2v_{ie}v_{ie}^{\top}.
 \label{eq:gale-value-covariance}
\end{equation}
The first equality defines the scaled Minkowski sum.  The second
defines its associated quadratic form.  The inner sum starts at
label zero to enumerate all three labeled vertices.
The matrix is positive definite because a vector in its kernel is
orthogonal to every selected edge and hence vanishes by invertibility
of \(E\).  Let \(h_{S(t)}\) denote the support function of the scaled sum,
and let \(x\) be an arbitrary direction in \(\mathbb{R}^D\).
A centered triple of real numbers has maximum between
its Euclidean norm divided by \(\sqrt6\) and its Euclidean norm.
Let \(a\) be its maximum, which is nonnegative.  The other two
coordinates sum to its negative and each lies between its negative
double and itself.  Their squared sum is largest at the endpoints,
so the total squared norm is at most six times the squared maximum.
The upper bound follows by retaining the maximal coordinate in the
squared norm.
Apply this scalar fact to each color and then use Cauchy--Schwarz:
\begin{equation}
 \frac1{\sqrt6}\sqrt{x^{\top}M(t)x}
       \le h_{S(t)}(x)
       \le \sqrt D\sqrt{x^{\top}M(t)x}.
 \label{eq:gale-value-ellipsoid}
\end{equation}
The first inequality sums the scalar lower bounds and uses that a
sum of nonnegative numbers dominates their Euclidean norm.  The
second sums the scalar upper bounds and applies Cauchy--Schwarz over
the colors.

For diagonal indices \(j\) from one through \(D\), compute an
exact rational factorization of \(M(t)\) into a unit lower
triangular matrix \(L\), a positive diagonal with entries \(p_j\),
and the transpose of \(L\).  For each diagonal entry, let \(a_j\) be
its binary exponent, and define a dyadic scale \(\alpha_j\) and a
linear map \(T\) by
\begin{equation}
 a_j=\lfloor\log_2p_j\rfloor,\qquad
 \alpha_j=2^{-\lceil a_j/2\rceil},\qquad
 T=\operatorname{diag}(\alpha_j)L^{-1}.
 \label{eq:gale-value-dyadic-rounding}
\end{equation}
The first equality defines the exponent, the second the dyadic
scale, and the third the linear map.  Numerator and
denominator bit lengths followed by one rational comparison determine
the exponent exactly.  If the exponent is even, the scaled pivot lies
between one and two; if it is odd, it lies between one half and one.
Let \(I\) denote the identity matrix of order \(D\).  Then
\begin{equation}
       \tfrac12 I\preceq TM(t)T^{\top}\preceq2I.
 \label{eq:gale-value-rounded-matrix}
\end{equation}
The lower Loewner bound follows from the lower diagonal bound and
the factorization.  The upper Loewner bound follows from the upper
diagonal bound in the same factorization.  Combining them with
\eqref{eq:gale-value-ellipsoid} shows that the transformed sum contains
the ball of radius one quarter and lies in the ball of radius
\(2\sqrt D\).

Let \(\beta\) be positive and at most one, which is the padding range
used below.  Define the common linear map \(F_t\) and padded bodies
\(K_i(t)\) by
\begin{equation}
 F_t=(4/\beta)T,\qquad
 K_i(t)=F_t\bigl(t_iP_i+\beta S(t)\bigr).
 \label{eq:gale-value-rounded-bodies}
\end{equation}
The first equality defines the common linear map.  The second
defines each transformed Minkowski sum.
Since each centered triangle contains the origin, each scaled
triangle lies in the scaled sum.  Let \(R\) denote their common
containing radius.  Then
\begin{equation}
 B_D\subseteq K_i(t)\subseteq R B_D,
       \qquad R=16\lceil\sqrt D\rceil/\beta.
 \label{eq:gale-value-radius}
\end{equation}
The first inclusion uses the padded copy of the transformed sum.
The second uses its outer radius and the padding range.  The equality
defines a convenient rational upper bound on the resulting radius.
All support values are obtained by taking maxima of three rational
linear forms for each color and then adding the indicated summands.
The inverse linear change of variables divides the mixed volume by
the exact positive number \(|\det F_t|\).

\subsection{A bounded convex optimization problem}

Fix a requested relative error \(\varepsilon\) between zero and one
half; this range leaves room for the error allocations below.  Choose
the least integer \(b\) at least one and at least the binary logarithm of
the witness upper bound in \eqref{eq:gale-value-witness-range}.
Let \(C\) be the closed box in \(\mathbb{R}^D\) with each
coordinate between zero and \(b\).  For a vector \(y\) in
\(\mathbb{R}^D\), define the padding \(\beta\), the positive polynomial
\(Z_\beta\), and the objective \(f\) by
\begin{equation}
 \beta=\frac{\varepsilon}{32D^2},\qquad
 Z_\beta(t)=V\bigl(t_iP_i+\beta S(t):i\bigr),\qquad
 f(y)=\log Z_\beta(\exp y)-\sum_i y_i.
 \label{eq:gale-value-objective}
\end{equation}
The first equality defines the padding.  The second defines the
mixed-volume polynomial.  The third defines the logarithmic
objective, with exponentiation applied coordinatewise.  The polynomial has
nonnegative coefficients and is homogeneous of degree \(D\), by
multilinearity of mixed volume.  Its unpadded monomial implies
\begin{equation}
                       f(y)\ge\log m_0.
 \label{eq:gale-value-objective-lower}
\end{equation}
The inequality keeps that monomial before taking the logarithm.
The logarithms of the witness scales lie in the box, because natural
logarithms are no larger than binary logarithms for arguments at
least one.  The balanced-padding inequality yields
\begin{equation}
 0\le f(\log t^*)-\log m_0
      \le-\log(1-\varepsilon/16)
      \le 2\varepsilon/31.
 \label{eq:gale-value-padding-error}
\end{equation}
The first inequality is \eqref{eq:gale-value-objective-lower}.
The second applies the padding bound to the two-balanced witness.
The last uses the integral bound for the logarithm and the declared
accuracy range.

The Hessian of the logarithm of a positive polynomial in exponential
coordinates is the covariance of its exponent vectors under the
normalized monomial weights.  Each exponent vector has nonnegative
entries whose sum is \(D\), and hence norm at most \(D\).
It follows that
\begin{equation}
                0\preceq\nabla^2f(y)\preceq D^2 I.
 \label{eq:gale-value-smooth-convex}
\end{equation}
The first bound is covariance positivity.  The second bounds each
directional variance by its second moment and the squared exponent
norm.  The subtracted linear function has zero Hessian.

Define a gradient-error allowance \(\eta\), a finite-difference step
\(h\), a log-value error \(\nu\), and an iteration count \(J\) by
\begin{equation}
 \eta=\frac{\varepsilon}{128Db},\qquad
 h=\frac{\eta}{8D^3},\qquad
 \nu=\frac{\eta h}{16D},\qquad
 J=\max\{2,\lceil32D^3b^2/\varepsilon\rceil\}.
 \label{eq:gale-value-optimization-parameters}
\end{equation}
The first equality defines the gradient-error allowance.  The second
chooses the forward-difference step.  The third allocates error to
each logarithmic value query.  The fourth fixes the iteration cap.
A forward
difference has Euclidean bias at most one quarter of \(\eta\), by
the Hessian bound and the chosen step.  Errors of at most \(\nu\)
in each queried log-value contribute less than another quarter of
\(\eta\).  The remaining allowance covers arithmetic and iterate
rounding.  Forward differences may query a coordinate just beyond
the box; the same value routine applies there.

Use projected gradient with step size the reciprocal of \(D^2\),
starting at the origin.  Keep iterates on a common dyadic grid whose
spacing is at most \(\eta/(8D^3)\), which limits the equivalent
gradient perturbation from rounding to one quarter of the allowance.
The box endpoints lie on that grid.  Coordinatewise clipping commutes
with this rounding, so every computed update is an exact projected
step with Euclidean gradient error at most \(\eta\).
Let \(\bar{y}\) denote the average of the \(J\) projected iterates,
and return it.
For a minimizer \(u\) in the box, the projection inequality, smoothness,
and convexity give
\begin{equation}
 f(\bar{y})-f(u)
       \le \frac{D^3b^2}{2J}+\eta\sqrt D\,b
       \le\frac{3\varepsilon}{128}.
 \label{eq:gale-value-optimization-error}
\end{equation}
The first inequality sums the squared-distance telescoping inequality
for the projected steps and applies convexity to their average; the
box diameter bounds the gradient-error term.  The second substitutes
the iteration count and the error allowance and uses that the
dimension is positive.  Together with
\eqref{eq:gale-value-padding-error}, this places the final objective
within one eighth of the requested accuracy above \(\log m_0\).

Each iteration reuses its value at the current point and uses one
additional value per coordinate.  Consequently it makes
\begin{equation}
 O(D^4b^2/\varepsilon)\quad\text{value calls},\qquad
 \nu^{-1}=2^{21}D^6b^2\varepsilon^{-2}.
 \label{eq:gale-value-call-count}
\end{equation}
The bound multiplies the iteration count by the number of forward
differences.  The equality substitutes the definitions of the three
tolerances.  Evaluate exponentials as positive rational fields with
log-coordinate error a sufficiently small constant multiple of
\(\nu/D\).  Every monomial changes in logarithm by at most that
constant multiple of \(\nu\), because its total degree is \(D\).
This controls the polynomial value by the same multiplicative factor.
At the averaged iterate, use the same positive rational field and
return the final estimate of \(Z_\beta(t)\) divided by the exact
product of its coordinates.  This avoids a final exponential.
Choose the log-field error at most \(\nu/(16D)\), the relative
value error at most \(\nu/8\), and the log-evaluation error at
most \(\nu/8\); these are sufficient separate error allocations
for the log oracle.  The degree bound controls the numerator, while
the coordinate product controls the denominator.  Together with
\eqref{eq:gale-value-optimization-error}, the final exact rational
ratio has the requested relative accuracy on the simultaneous
success event of its value calls.

Every iterate stays in the fixed box, every inner estimate is clipped
to the elementary containing-ball volume bounds before taking its
logarithm, and every call has a predetermined time and output-length
cap.  These conventions bound all executions, including histories
on which numerical estimates are inaccurate.  Conditional guarantees
with fresh randomness and a union bound cover the deterministic
number of adaptive calls.

\subsection{An explicit binary bound for the cover estimates}
\label{sec:gale-value-resources}

We now give a deliberately conservative numerical exponent for the
preceding value routine.  Let \(\Gamma\) be the total binary encoding
length of its rational triangle vertices.  The relative accuracy in
this subsection is fixed to one sixteenth, as required for balancing.
All asymptotic constants are absolute.  A tilde over an upper bound
suppresses powers of logarithms of the displayed positive parameters.

\begin{lemma}[Explicit triangle-value bound]
The mixed volume of the centered triangles in
Section~\ref{sec:gale-value} has a relative one-sixteenth approximation.
Given any requested failure probability \(\delta\) between zero and
one half, this approximation uses
\begin{equation}
 O(\operatorname{len}(\delta))+
 \widetilde{O}\bigl(D^{1000}(\Gamma+1)^{150}\log(2/\delta)\bigr)
 \label{eq:gale-value-final-cost}
\end{equation}
bit operations and random bits on every execution.  This bound follows
from the explicit counts below; it is an upper bound for the specified
implementation, rather than an optimal exponent.  Dimensions one and
two can instead be evaluated exactly: use interval lengths in the
first case, and the area polarization identity for the two triangles
and their Minkowski sum in the second.
\end{lemma}

\begin{proof}
We prove the bound at constant confidence and then use independent
median amplification.  Read the requested confidence and round it
down to a dyadic number within a factor of two.  This accounts for
the separate input-reading term.  The two exact low-dimensional
constructions leave only dimensions of at least three to consider.

For an inner well-rounded value query, let \(\omega\) be its requested
relative accuracy and \(R\) its containing radius.  The support
functions are available by exact finite maxima as explained above.
Use the Gaussian smoothing of Chen--Liu
\cite[Propositions~4.3--4.7]{ChenLiuMixedVolumes2026}.  Define its inflation allowance
\(\xi\), curvature padding \(\lambda\), smoothing scale \(\tau\),
curvature upper bound \(\Lambda\), third-derivative bound \(M\),
and log-density Lipschitz bound \(\zeta\) by
\begin{equation}
 \begin{aligned}
 \xi&=\omega/(100D),& \lambda&=\xi/2,&
 \tau&=\xi/(2RD),\\
 \Lambda&=2R/\tau+\lambda,& M&=15R/\tau^2,&
 \zeta&=DM/\lambda.
 \end{aligned}
 \label{eq:gale-value-smoothing-cost}
\end{equation}
The first equality allocates the inflation error.  The second chooses
the curvature padding, and the third chooses the Gaussian scale.
The fourth is the curvature bound of the cited propositions; the fifth
is their third-derivative bound.
The last is the mixed-discriminant log-density bound, obtained by
differentiating each matrix argument and using its positive curvature
lower bound.  The smoothed bodies contain the original bodies and lie
in their dilations by one plus \(\xi\), so their mixed volume changes
by only the allocated smoothing error.

Here is the product identity used for these smooth bodies, including
its normalization.  Write \(\widehat{K}_i\) for the smoothed body,
\(h_i\) for its support, \(Q_i\) for its tangent curvature, and
\(I[k]\) for \(k\) repeated identity arguments.  Let
\(\sigma_{D-1}\) denote unnormalized surface area measure on the
unit sphere in dimension \(D\).  Its total mass is
\(D\operatorname{Vol}_D(B_D)\), by polar integration.  For each integer
\(j\) from zero through \(D-3\), define
\begin{equation}
\begin{split}
 V_j&=V_D(\widehat{K}_1,\ldots,\widehat{K}_j,B_D[D-j]),\\
 \psi_j&=D_{D-1}(Q_1,\ldots,Q_j,I[D-1-j]),\qquad
 \mathrm{d}\mu_j=\frac{\psi_j}{D V_j}\,\mathrm{d}\sigma_{D-1} .
\end{split}
\label{eq:gale-value-reference-measures}
\end{equation}
The first equality defines a mixed volume with the remaining
arguments unit balls; square brackets indicate the number of
repeated arguments.  The second defines its tangent mixed
discriminant.  The last normalizes it: the mixed-area formula
gives integral \(D V_j\), because one remaining ball supplies
support one.  Every such density has at least two identity
arguments.  Alexandrov--Fenchel gives Poincar\'e constant one,
as in Chen--Liu, Corollary~3.6; the direct proof in
Lemma~\ref{lem:init:poincare} applies to this same form.

Define the final test by
\begin{equation}
 g=h_D\,\frac{D_{D-1}(Q_1,\ldots,Q_{D-1})}{\psi_{D-3}} .
\label{eq:gale-value-final-test}
\end{equation}
This equality defines the positive function.  The mixed-area
formula and cancellation of consecutive volume ratios give
\begin{equation}
 V_D(\widehat{K}_1,\ldots,\widehat{K}_D)
   =\operatorname{Vol}_D(B_D)
       \left(\prod_{j=0}^{D-4}\mathbb{E}_{\mu_j}h_{j+1}\right)
       \mathbb{E}_{\mu_{D-3}}g .
\label{eq:gale-value-product}
\end{equation}
The equality substitutes the mixed-area expectation ratios and
cancels consecutive denominators.  Each factor in the product is
\(V_{j+1}/V_j\), by the mixed-area formula.  The last expectation is
the full target volume divided by \(V_{D-3}\), by
\eqref{eq:gale-value-final-test}.  These ratios telescope and
the first denominator is the unit-ball volume.  The product is
indexed starting at zero because that initial tuple consists
entirely of balls; in dimension three it is empty, with value one
by convention.  This
reproduces the precise identity of Chen--Liu, Section~3.2, using
at most \(D\) expectations.

The ordinary tests are the smoothed support functions.  Their values
are estimated as the mean of the original support at the Gaussian
perturbation, plus the curvature padding.  The same Gaussian batch
used for the Hessian below supplies this scalar mean.  Its variance
is bounded by twice the squared containing radius, so the Hessian
sample count also covers the finer relative precision needed in
the final normalized test.
The final test is the support function times the ratio of the full
mixed discriminant to the reference mixed discriminant, which has two
identity arguments.  Divide that final test by \(\lambda^2\).
Every resulting test has expectation at least one.  Define a common
range bound \(A\), test accuracy \(e\), endpoint error \(\beta_s\),
and test Lipschitz bound \(L_g\) by
\begin{equation}
 A=2R\Lambda^2/\lambda^2,\qquad
 e=\omega/(100D),\qquad
 \beta_s=e/(100A),\qquad L_g=10A(1+\zeta+R).
 \label{eq:gale-value-test-budgets}
\end{equation}
The first equality gives an upper bound for all tests by monotonicity
in their matrix arguments and the smoothed support bound.  The second
allocates product accuracy, the third allocates endpoint error, and
the last bounds derivatives of the support and the two
mixed-discriminant ratios by the product rule.  Multiplying back the
known factor \(\lambda^2\) restores the final expectation.

Use the finite sphere endpoint construction with coordinate error at
most \(e/(100L_g)\) and total variation error at most \(\beta_s\).
Let \(T_s\) be its number of steps and let \(\eta_s\) be the relative
error allowed in each density query.  The finite endpoint proof gives
the sufficient bounds
\begin{equation}
 T_s=\widetilde{O}\bigl(D^2(D+\zeta)^2(1+\zeta)\bigr),\qquad
 \eta_s^{-1}=\widetilde{O}(T_s^2/\beta_s).
 \label{eq:gale-value-endpoint-cost}
\end{equation}
The first bound substitutes Poincar\'e constant one into the sphere
mixing schedule.  The second is its stepwise coupling allocation;
coordinate accuracy enters only through the number of precision bits.
Density queries use fresh randomness with failure at most a fixed
small multiple of \(\eta_s\).  Their failures are included in the
endpoint coupling.  Let \(S\) denote the number of independent
endpoints for each expectation.  We use
\begin{equation}
                 S=\widetilde{O}(A^2e^{-2}).
 \label{eq:gale-value-expectation-samples}
\end{equation}
This follows from Hoeffding's inequality for a test clipped to its
known range; the suppressed logarithm gives the required confidence.
The distributional, coordinate, and value errors contribute at most
a small fixed fraction of \(e\) to its expectation.  Independent runs
permit concentration for the implemented distribution itself, so no
union bound over all endpoint couplings is needed.

Here a direct second-order Gaussian estimator is sufficient for every
tangent Hessian query.  For a unit query direction \(\theta\), let
\(Z\) be a standard \(D\)-dimensional Gaussian and let \(h_K\) be
the exactly evaluable support of the body being smoothed.  For matrix
indices \(a,b\) from one through \(D\), define the entry estimator
\(X_{ab}\) by
\begin{equation}
 X_{ab}=\tau^{-2}(Z_aZ_b-\mathbf1_{a=b})h_K(\theta+\tau Z).
 \label{eq:gale-value-hessian-estimator}
\end{equation}
The equality defines the Gaussian score estimator.  The equality
inside its indicator selects coinciding matrix indices.
Differentiating the convolution density shows
that its expectation is the corresponding ordinary Hessian entry.
Gaussian second, fourth, and sixth moments, together with the support
Lipschitz bound and the smoothing choice, bound its second moment by
an absolute constant times \(R^2\tau^{-4}\).
The homogeneous tangent Hessian is obtained by projection and by
adding the trace correction times \(\tau^2\), together with the
curvature padding.  The trace correction is essential.  Round each
score sample to a common dyadic grid before averaging and round the
resulting entries to the prescribed common grid; each rounding
receives a fixed portion of the entry-error allowance.  Use an exact
rational tangent basis and divide each mixed-discriminant value by
the determinant of the basis Gram matrix, as in the initializer.
This correction is retained
when comparing densities at different sphere points; it cancels
only in ratios taken at the same point.  Factorial normalizations
also cancel in the mixed-discriminant ratios.

Let \(u\) be the absolute accuracy per ordinary Hessian entry, and let
\(S_H\) be the sample count per body.  Sufficient choices are
\begin{equation}
 u=\eta_s\lambda/(100D^2),\qquad
 S_H=\widetilde{O}(R^2\tau^{-4}u^{-2}).
 \label{eq:gale-value-hessian-cost}
\end{equation}
The first equality converts entry error to a relative Loewner error
small enough for all mixed-discriminant arguments, using the
curvature lower bound.  The second uses median-of-means with the
preceding second-moment bound.  Gaussian cutoffs and dyadic rounding
receive fixed portions of this allowance.  Since the support is
Lipschitz and is a finite maximum and sum, its evaluation requires no
argmax separation assumption.  Check the rational tangent form for
positive semidefiniteness, and use a positive scalar multiple of its
Gram matrix on any failed structural check.  Thus every input to the
counting primitive is admissible, on every history.

For clarity, the following table gives the numerical powers for
the outer accuracy fixed to one sixteenth.  Its entries are upper
bounds up to logarithmic factors.  Each row substitutes the earlier
rows into the formulas just proved.
\begin{center}
\begin{tabular}{lll}
\hline
Quantity & Power bound & Substitution\\
\hline
\(R\) & \(D^{5/2}\) & explicit covariance rounding\\
\(\omega^{-1}\) & \(D^6b^2\) & finite-difference value precision\\
\(\lambda^{-1},\tau^{-1}\) & \(D^7b^2,\ D^{21/2}b^2\) & smoothing choices\\
\(\Lambda,M,\zeta\) & \(D^{13}b^2,\ D^{47/2}b^4,\ D^{63/2}b^6\) & derivative bounds\\
\(A,e^{-1},\beta_s^{-1}\) & \(D^{85/2}b^8,\ D^7b^2,\ D^{99/2}b^{10}\) & test budgets\\
\(T_s,S\) & \(D^{193/2}b^{18},\ D^{99}b^{20}\) & mixing and averaging\\
\(\eta_s^{-1},u^{-1}\) & \(D^{485/2}b^{46},\ D^{503/2}b^{48}\) & value tolerances\\
\(S_H\) & \(D^{550}b^{104}\) & Gaussian Hessian samples\\
\(DST_s\) & \(D^{393/2}b^{38}\) & all density queries per value\\
\hline
\end{tabular}
\end{center}

We next include binary arithmetic.  Clear all input denominators
once.  The exact factorization for covariance rounding consists of
principal and bordered minors of a matrix whose entries have
encoding length polynomial in \(\Gamma+b\).  The dyadic diagonal
scales have bit length bounded by those pivots.  Let \(P\) be a
sufficient bit-length bound for a common-denominator representation
of all transformed vertices.  A loose bound is
\begin{equation}
                    P=O\bigl(D^{10}(\Gamma+b+1)\bigr).
 \label{eq:gale-value-data-bits}
\end{equation}
To see this explicitly, the covariance matrix has a common integer
denominator with bit length linear in the input and field lengths.
Its principal and bordered minors have an additional factor of the
dimension in their bit lengths.  Clearing every triangular-factor
entry denominator, even redundantly, gives a cubic dimension factor;
an adjugate formula for its inverse gives a fourth-power factor.
Clearing the linear map denominators adds at most two further powers,
and storing and transforming all vertices adds at most four.  The
dyadic pivot scales fit the same bounds.  Thus the tenth-power bound
covers even this deliberately redundant representation.  No repeated transformation is
composed across the convex-optimization iterations: each query is
formed anew from the same original data and its current bounded field.

A support evaluation uses a quadratic number of arithmetic operations
on at most a constant multiple of \(P\) bits, up to logarithmic
precision terms.  Round each scalar sample to a common dyadic grid
before accumulation.  Its sum adds only the logarithm of the sample
count to the encoding length.  All sphere coordinates and all final
Hessian entries use only logarithmically many bits in the numerical
parameters in the table.  Exact rational tangent projection and Gram
correction therefore give mixed-discriminant input length bounded by
a cubic power of \(D\), up to these logarithms.
The rational PSD coefficient bound in Section~\ref{sec:explicit-md-bit-bound}
then costs at most
\begin{equation}
 \widetilde{O}(D^{48}\eta_s^{-2})
                 =\widetilde{O}(D^{533}b^{92})
 \label{eq:gale-value-md-cost}
\end{equation}
per density query.  The first bound substitutes the cubic total
matrix encoding length into the proved degree-thirty-six coefficient
bound.  The equality substitutes the density tolerance from the table.
Clipping and fixed-mantissa rounding to the known determinant range
keep even failed numerical outputs within these size bounds.

Computing all Hessian samples is more expensive.  There are at most
\(D\) bodies per query, and the support and score computations each
use a quadratic number of arithmetic operations.  Ordinary integer
arithmetic therefore bounds one density query by
\begin{equation}
 \widetilde{O}(D^3S_HP^2)
   =\widetilde{O}\bigl(D^{573}b^{104}(\Gamma+b+1)^2\bigr).
 \label{eq:gale-value-query-bit-cost}
\end{equation}
The first bound counts bodies, samples, and the quadratic-bit cost
of each arithmetic operation.  The equality substitutes
\eqref{eq:gale-value-data-bits} and the Hessian sample count.
It dominates \eqref{eq:gale-value-md-cost}, the finite Gaussian
generation, the proposal rejection loops, and test evaluations.

Multiplying this bound by the last table row and by the outer
value-call count gives
\begin{equation}
 \widetilde{O}\bigl(D^{1547/2}b^{144}(\Gamma+b+1)^2\bigr)
       \subseteq \widetilde{O}\bigl(D^{1000}(\Gamma+1)^{150}\bigr).
 \label{eq:gale-value-total-bit-cost}
\end{equation}
The first expression multiplies the powers in the query bound, the
endpoint count, and the convex-optimization call count.
For the inclusion, a nonzero rational edge determinant has logarithmic
reciprocal bounded by a constant multiple of \(D\Gamma\), after
clearing the input denominators.  Hence the chosen box bound is at
most a constant multiple of \(D(\Gamma+\log(D+1))\).
Substituting this bound gives a dimension exponent at most
\(1840/2\) and an input-length exponent at most one hundred forty-six,
up to logarithms; the displayed rounded exponents are larger.
Elementary logarithm, exponential, determinant, and rational grid
computations have smaller polynomial costs than this bound.

All numerical routines use the fixed counters and clipping rules
already described.  Allocate constant overall failure among the
bounded number of inner value estimates.  This changes only
logarithmic factors in their independent averaging counts.  Finally,
independent median amplification gives the confidence factor in
\eqref{eq:gale-value-final-cost}.
\end{proof}

\subsection{Bounded dyadic cover scales on every execution}
\label{sec:fixed-mantissa-cover-scales}

Let \(N\) be the dimension of a generic centered-triple instance.
Suppose its entries have a common positive integer denominator
\(Q\) and absolute value at most a positive integer \(U\).
For an omitted color \(i\), let \(\kappa_i\) be the positive
covering sum.  It satisfies
\begin{equation}
 Q^{-N}\le\kappa_i\le 3^N N!U^N.
 \label{eq:FS1}
\end{equation}
The lower bound uses a covering basis with a nonzero determinant,
whose denominator divides \(Q^N\).  The upper bound counts at most
\(3^N\) bases and bounds each determinant by its expansion into
\(N!\) products of entries.  Neither bound requires enumeration.

Ask the cover-value routine for relative error at most one sixteenth.
Enforce its predetermined time, random-bit, and output-length caps;
abort before reading more than the allowed output length.  Reject
malformed or negative outputs.  For a nonnegative rational output
\(v_i\), let \(\ell\) and \(u\) be the clipping endpoints, chosen by
\begin{equation}
 [\ell,u]=[Q^{-N},\,3^N N!U^N].
 \label{eq:FS2}
\end{equation}
This equality defines the interval using the proven bounds in \eqref{eq:FS1}.
Let \(v'_i\) be the output after clipping to this interval.
Since the true value lies in the interval, clipping cannot increase
its absolute error from that fixed value, or its relative error.
The clipped output is strictly positive on every history.

Let \(j_i\) be the unique integer binary exponent of \(v'_i\), so
\[
             2^{j_i}\le v'_i<2^{j_i+1}.
\]
The lower inequality is the defining lower endpoint of its binary
interval; the strict upper inequality selects that interval uniquely.
Binary length comparisons compute the exponent without a real
logarithm.  Define the integer significand \(M_i\) and dyadic scale
\(s_i\) by
\begin{equation}
 M_i=\left\lfloor 2^{6-j_i}v'_i\right\rfloor,\qquad
 s_i=M_i2^{j_i-6}.
 \label{eq:FS3}
\end{equation}
The first equality chooses the significand by downward integer
rounding.  The second restores its binary exponent to define the
scale.  The significand is between \(64\) and \(127\), and the
rounding error is less than one sixty-fourth of \(v'_i\).
On the cover routine's success event,
\begin{equation}
 \frac78\kappa_i
 <\frac{15}{16}\frac{63}{64}\kappa_i
 \le s_i\le\frac{17}{16}\kappa_i<\frac98\kappa_i.
 \label{eq:FS4}
\end{equation}
The first comparison multiplies the fractions and uses positivity
of \(\kappa_i\).  The second combines the successful lower
relative estimate with the downward-rounding loss.  The third
uses the successful upper relative estimate and that rounding
never increases it.  The fourth compares the positive fractions.

Scale all three columns of color \(i\) by \(s_i\), and let
\(\kappa_i^{\mathrm{new}}\) denote the resulting covering sum
when that color is omitted.  Products and extrema below range
over all colors.  Then
\begin{equation}
 \kappa_i^{\mathrm{new}}
     =\left(\prod_j s_j\right)\frac{\kappa_i}{s_i},
 \qquad
 \frac{\max_i\kappa_i^{\mathrm{new}}}
      {\min_i\kappa_i^{\mathrm{new}}}
 \le\frac{9/8}{7/8}=\frac97<2.
 \label{eq:FS5}
\end{equation}
The first equality scales every omitted determinant by the product
of the retained color scales.  The inequality cancels the common
product and applies the two scale bounds in \eqref{eq:FS4}.  The next equality
cancels the denominator eight.  The final strict inequality compares
nine with twice seven.  This balance conclusion is used only when
all cover estimates succeed.

On every history, \eqref{eq:FS1}--\eqref{eq:FS3} bound each scale's numerator and
denominator lengths by
\begin{equation}
 O\!\left(N(\log Q+\log(U+1)+\log(N+1))+1\right).
 \label{eq:FS6}
\end{equation}
The clipping endpoints bound the magnitude of \(j_i\), and the
significand uses a fixed number of bits.  Since all scale denominators
are powers of two, their largest one is a common denominator for
the scales.  Its product with the old denominator \(Q\) is a
common denominator for the scaled array.  This estimate is independent of the representation
returned by the value routine; its reading time is controlled by
the output-length guard stated above.

In the integer-input preprocessing, let \(p\) be the exponent of
the dyadic generic-perturbation denominator.  Thus the old common
denominator is \(2^p\).  Define the integer \(Q_{\mathrm{new}}\)
by the next display.  A common denominator for the scaled array divides it:
\begin{equation}
 Q_{\mathrm{new}}=2^{(N+1)p+6}.
 \label{eq:FS7}
\end{equation}
This equality defines a denominator divisible by every resulting
entry denominator.  Indeed \eqref{eq:FS2} bounds each scale exponent below
by \(-Np\); \eqref{eq:FS3} therefore gives scale denominator dividing
\(2^{Np+6}\).  Multiplying by the old denominator proves the
claimed divisibility.

After choosing the common cap, compute each proposed mean
by exact rational arithmetic and test its squared Euclidean norm.
Abort if that squared norm exceeds one.  The balance-to-cap bound
makes this guard inactive on successful cover estimates.  On every
other history it prevents a call to the bounded-mean initializer
outside its domain.  All later numerical loops retain their
predetermined caps on every history.

\section{Sampling a Gaussian-averaged colorful choice}
\label{sec:init:main}

The search requires one colorful choice drawn from a specified
Gaussian average.  We construct this finite distribution by a
positive mixed-discriminant formula, a smooth auxiliary measure on
the sphere, and one bounded rejection loop.  Heights and inverse
coordinates are integration variables in the proof.  They are not
outputs of the algorithm.

\subsection{The distribution to be sampled}

Throughout this section, let \(N\) be the dimension of the centered
triples and assume \(N\ge2\), the dimensional range of the construction.
Start with a generic parent of \(N+1\) centered triples whose positive
omitted covering sums have ratio at most two.  Omit one parent
color and relabel the remaining colors by the integers from one to
\(N\).  Let \(L\) be the matrix of their \(3N\) columns, let
\(\kappa\) be this square family's covering sum, and let
\(\mathcal{J}\) be its colorful choices.  For a choice \(J\), the
square matrix \(L_J\) contains its chosen columns in color order.
The genericity assumption makes every such matrix nonsingular.

The other input is a rational vector \(m\) of \(3N\) height means,
centered within each color.  Its norm is assumed at most one and
is checked exactly before the routine starts.  Let \(h\) be a
Gaussian vector with mean \(m\) and identity covariance.  Define
the target distribution on colorful choices by
\begin{equation}
 \nu(J)=\frac{|\det L_J|}{\kappa}
             \Pr\{L_J^{-1}Lh>0\},
       \qquad J\in\mathcal{J} .
 \label{eq:init:target}
\end{equation}
The equality defines the target probability.  The inequality inside
the event selects the strictly positive inverse.  The constant-cover
identity shows that the probabilities sum to one; Gaussian
boundaries have probability zero since the matrices are nonsingular.

\begin{theorem}[Finite Gaussian-averaged choice sampler]
\label{thm:init:sampler}
Given the preceding rational data and a rational error allowance
strictly between zero and one quarter, an algorithm using a fixed
polynomial amount of binary work returns a colorful choice or a
failure symbol.  Its complete output distribution, including failure, has
total variation distance at most the allowance from the target distribution.
The polynomial is uniform in the dimension, the rational input
encoding length, and the reciprocal error allowance.
The explicit dependence is quantified at the end
of this section.  The value primitive is the rational positive
semidefinite mixed-discriminant approximation algorithm, and the
sphere routine is the finite endpoint construction of
Chen--Liu~\cite[Appendix~B.2]{ChenLiuMixedVolumes2026}.
\end{theorem}

We use normalized mixed discriminants.  For an ambient tangent
dimension \(s\), let \(A\) be a real symmetric matrix of order
\(s\).  Write \(D_s\) for the symmetric multilinear polarization
of the determinant, normalized by
\(D_s(A,\ldots,A)=\det A\); this equality specifies the convention.
The rational primitive accepts a list of \(s\) rational positive
semidefinite matrices of order \(s\), a relative tolerance, and a
failure allowance.  It returns a relative approximation with the
specified confidence, and returns zero on every execution when the
coefficient vanishes.  A positive coefficient may receive a zero estimate
on an unsuccessful run.  Its binary bound is proved in the counting-oracle section
using Chen--Liu's homogeneous theorem~\cite[Theorem~5.1]{ChenLiuCommonBases2026}.
All calls below use that bounded implementation and fresh randomness.

\subsection{A positive formula for the finite marginal}

Let \(C\) denote the color-incidence matrix of \(L\).  Its column
for a label of color \(i\) is the \(i\)th coordinate vector.
Let \(I\) denote the identity matrix or identity operator on the
space specified by its surrounding expression.
Choose a rational matrix \(V\) whose rows form a basis of the
intersection of the kernels of \(L\) and \(C\), and normalize this
basis so that
\begin{equation}
 LV^{\top}=0,\qquad CV^{\top}=0,\qquad
                 \tfrac12 I\preceq VV^{\top}\preceq2I .
 \label{eq:init:frame}
\end{equation}
The first equality imposes the physical kernel constraint.
The second imposes the color-incidence kernel constraint.
The first matrix inequality is the required lower normalization;
the second is the required upper normalization.
For an exact construction, let \(V_0\) be a rational
kernel basis obtained by elimination.  Let \(T_0\) be the
unit lower triangular factor.  For a row index \(j\) of \(V_0\),
let \(p_j\) be the positive pivot in rational symmetric elimination.
That elimination gives
\(V_0V_0^{\top}=T_0\operatorname{diag}(p_j)T_0^{\top}\),
by its Gram factorization.  Define dyadic row scales
and the normalized frame by
\begin{equation}
 a_j=2^{-\lceil\lfloor\log_2p_j\rfloor/2\rceil},
 \qquad V=\operatorname{diag}(a_j)T_0^{-1}V_0 .
 \label{eq:init:dyadic-frame}
\end{equation}
The first equality chooses the scale by integer lengths
and rational comparisons.  The second applies the inverse
triangular factor and those scales.  Each diagonal value
\(a_j^2p_j\) lies between one half and two, by separating
the even and odd values of the binary exponent.
This proves the frame normalization with exact rational
arithmetic while preserving both kernel equalities.
The joint kernel has dimension \(N\),
because the two full-rank row spaces are orthogonal by centering.

Write \(v_{ie}\) for the column of \(V\) in color \(i\) and label
\(e\), and write \(h_{ie}\) and \(m_{ie}\) for the corresponding
coordinates of \(h\) and \(m\).  The three
labels are zero, one and two.  The frame gives centered triples of
Gale vertices with norm at most two.  Let \(P_i\) be their convex
hull.  For a pair of labels \(a,b\) of a fixed color, let \(c\)
be the remaining label, and define the edge, complementary vector
and mean differences by
\begin{equation}
 e_{iab}=v_{ib}-v_{ia},\quad
 p_{iab}=(v_{ia}+v_{ib})/2-v_{ic},\quad
 \Delta_{iab}=m_{ib}-m_{ia},\quad
 c_{iab}=m_{ic}-(m_{ia}+m_{ib})/2 .
 \label{eq:init:edge-data}
\end{equation}
The first equality defines the edge difference.  The second
defines its exposure direction.  The third defines the difference
of the two tied means.  The fourth defines the remaining mean
relative to their average.  Let \(\Phi_{\mathrm{G}}\) and \(\phi_{\mathrm{G}}\) denote the
standard normal distribution function and density, respectively.
For a chart point \(u\) in \(N\)-dimensional Euclidean space, put
\begin{equation}
 w_{iab}(u)=\frac{1}{\sqrt{4\pi}}
      \exp\!\left(-\frac{(e_{iab}\cdot u-\Delta_{iab})^2}{4}\right)
      \Phi_{\mathrm{G}}\!\left(\sqrt{\frac23}
                  (p_{iab}\cdot u+c_{iab})\right).
 \label{eq:init:weights}
\end{equation}
The equality defines a positive Gaussian PDF/CDF product.
Its first factor is the density of a height difference of variance
two.  Conditional on that difference, the remaining height relative
to the tied pair's average has variance three halves, giving the
second factor and its exposure inequality.

Let \(g_i\) be the expected maximum of the three affine Gaussian
scores of color \(i\).  Define its Hessian \(H_i\) and the
coefficient density \(Q\) by
\begin{equation}
 g_i(u)=\mathbb{E}\max_e(v_{ie}\cdot u-h_{ie}),\qquad
 H_i(u)=\nabla^2g_i(u)
       =\sum_{\{a,b\}}w_{iab}(u)e_{iab}e_{iab}^{\top} .
 \label{eq:init:hessian}
\end{equation}
The first equality defines the expected maximum.  The second
defines its Hessian.  The last equality is the distributional
tie-wall Hessian convolved with the independent Gaussian heights;
the preceding conditional variance calculation evaluates each
tie-wall weight.
Let \(t_1,\ldots,t_N\) be formal coefficient variables.
Let \(E\) range over choices of one unordered edge \(E_i\)
in each color, and also denote by \(E\) the matrix of
those chosen edge columns.
\begin{equation}
 Q(u)=[t_1\cdots t_N]\det\!\left(\sum_i t_iH_i(u)\right)
      =\sum_E \det(E)^2\prod_i w_{iE_i}(u).
 \label{eq:init:coefficient}
\end{equation}
The first equality defines \(Q\) by coefficient extraction.
The second expands the positive rank-one sums over the
edge choices just defined.  No cancellation occurs.

Let \(\gamma\) be the rational constant supplied by the
complementary-minor identity, independent of the choice, such that an edge
selection complementary to a colorful choice \(J\) satisfies
\begin{equation}
             |\det E|=\gamma|\det L_J| .
 \label{eq:init:complement}
\end{equation}
The equality is the complementary-minor identity for the row spaces
of \(L\) and the combined Gale/color-incidence matrix.  One
nonsingular colorful choice computes the factor.
Integrating the Gaussian tie constraints gives
\begin{equation}
 \int_{\mathbb{R}^N}Q(u)\,\mathrm{d}u=\gamma\kappa,\qquad
 \frac{1}{\gamma\kappa}\int_{\mathbb{R}^N}
                 \det(E)^2\prod_iw_{iE_i}(u)\,\mathrm{d}u=\nu(J).
 \label{eq:init:coarea}
\end{equation}
In the first equality, the \(N\) tie constraints contribute the
reciprocal absolute edge determinant, leaving the determinant
weight of each mixed cell; these weights sum to the constant
covering sum after the complementary factor.  In the second,
the exposure inequalities identify exactly the positive
complementary inverse, yielding the probability in the target
distribution.  Fubini is justified by nonnegativity.  Thus sampling the
density proportional to \(Q\), followed by its positive edge
conditional distribution, gives the required finite marginal
without sampling heights.

More explicitly, fix a nonsingular edge tuple and a
height vector.  Its \(N\) tie equations determine a
unique chart point, with absolute Jacobian determinant
\(|\det E|\).  Let \(s\) be supported on the complementary
labels and equal there to the slack below the tied
exposed affine scores.  Let \(\ell\) be the vector of the
common affine-score levels, one per color.  The tie equations
and exposure inequalities are equivalent to
\(h-s=V^{\top}u-C^{\top}\ell\) with those slacks nonnegative;
this equality collects the tie equations and their complementary
slacks in one vector identity.
Multiplication by \(L\) gives \(Lh=L_Js_J\),
because both kernel terms vanish and the slack is supported on \(J\).
Conversely, if the complementary inverse is positive,
the vector \(h-s\) lies in the kernel of \(L\).
The row spaces of \(V\) and \(C\) form that kernel,
by their orthogonality and dimensions, so the same
tie-level representation exists and gives the
exposed edge tuple.  Integrating the Gaussian
tie densities contributes the reciprocal Jacobian,
turning \(\det(E)^2\) into \(|\det E|\).
This proves the second coarea identity directly,
including its exposure event and its normalization.

\subsection{A chart tail bound from inverse-coordinate moments}

The first-moment estimate proved for the parent supplies the
following dimension-only constant at cover ratio two.  Define
\begin{equation}
 C_h=9(8N-5)(N+1),\qquad B_1=4N+2+8C_h .
 \label{eq:init:tail-constants}
\end{equation}
The first equality specializes that estimate to ratio two; the
second defines the resulting chart bound.  In the ideal
coarea experiment, let \(s\) be the inverse vector on the
complementary choice, extended by zero to the other labels.
The lower-plane equation and the Gale constraints give
\begin{equation}
 u=(VV^{\top})^{-1}V(h-s),\qquad
                      \|u\|\le2(\|h\|+\|s\|).
 \label{eq:init:chart-bound}
\end{equation}
The equality is the Gale projection of the lower-plane equation.
The inequality uses the frame's smallest singular-value bound
and the triangle inequality.

The unweighted first moment of inverse coordinates is a nonnegative
sublinear function.  Applying the parent first-moment estimate and
Gaussian covariance domination to the omitted family bounds its
centered Gaussian expectation by \(C_h\kappa\).  A bounded mean
costs only a constant factor.  Indeed, for any nonnegative
sublinear function \(a\), let \(M_a\) be its maximum on the unit
ball and let \(Z\) be a standard Gaussian in its domain.
Its support-set representation and a point of maximum norm
give
\begin{equation}
 \mathbb{E}a(Z)\ge M_a/\sqrt{2\pi},\qquad
 \mathbb{E}a(Z+m)\le(1+\sqrt{2\pi})\,\mathbb{E}a(Z)<4\mathbb{E}a(Z).
 \label{eq:init:shift}
\end{equation}
The first inequality integrates the positive part of the supporting
linear functional against \(Z\).
The next inequality uses subadditivity, the norm bound on \(m\),
and that first inequality.  The last is the numerical estimate
on the displayed constant.  Apply this to the inverse-coordinate
moment composed with \(L\).  The cover normalization, the
Gaussian norm expectation, and the chart bound then imply
\begin{equation}
                    \mathbb{E}_{Q/\int Q}\|u\|\le B_1 .
 \label{eq:init:tail}
\end{equation}
This inequality follows by bounding the expected coordinate sum
of \(s\) by \(4C_h\) and the expected norm of \(h\) by \(2N+1\)
in the preceding chart bound.

Let \(\xi\) denote the requested finite-output error and define
the tail allowance, chart radius and positive-hemisphere margin by
\begin{equation}
 \eta=\xi/8,\qquad R=B_1/\eta,\qquad
                  \delta_0=[4(1+2R)]^{-1}.
 \label{eq:init:cutoff-parameters}
\end{equation}
The first equality allocates a tail-error budget, the second
uses the expectation bound, and the third leaves a quantitative
margin from the equator on the entire retained chart.
Use the radial cutoff
\begin{equation}
 \chi(u)=
 \begin{cases}
 1,&\|u\|\le R,\\
 2-\|u\|/R,&R<\|u\|<2R,\\
 0,&\|u\|\ge2R .
 \end{cases}
 \label{eq:init:cutoff}
\end{equation}
The equality defines the cutoff.  The first norm inequality
selects its inner ball.  The next inequality is the lower boundary
of its transition annulus; the following inequality is the upper
boundary of that annulus.  The last inequality selects the exterior.
Its Lipschitz constant is \(1/R\), by its piecewise linear
radial definition.  Markov's inequality and the tail bound
show that weighting \(Q\) by \(\chi\) changes its normalized
distribution by at most \(\eta\) in total variation.

\subsection{Lifted bodies and controlled smoothing}

Put \(q=N+1\), the lifted ambient dimension, and let \(B\)
be the Euclidean unit ball in that dimension.  Let \(\omega\)
be surface area on its unit sphere.  For a homogeneous support
function \(h\), write \(D^2h(\theta)\) for its ambient Hessian
restricted to the tangent space at a unit vector \(\theta\).
Let \(x\) be a horizontal vector in \(N\)-dimensional space,
and let \(z\) be the scalar vertical coordinate.  Let \(e_q\)
be the last coordinate vector, and define the vertical segment
and its support by
\begin{equation}
                  K_0=[-e_q,e_q],\qquad h_0(x,z)=|z|.
 \label{eq:init:vertical-segment}
\end{equation}
The first equality defines the segment and the second evaluates
its support.  Define the other lifted bodies and their supports by
\begin{equation}
 h_i(x,z)=h_{K_i}(x,z)
       =\mathbb{E}\max_e\{v_{ie}\cdot x-z h_{ie}\}.
 \label{eq:init:lifted-support}
\end{equation}
The first equality abbreviates the support of \(K_i\).
The second defines it by the expected maximum.  Each support is the
Minkowski expectation of a Gaussian lifted triangle.  Subtracting
the average height within a realization centers that triangle and
changes its support by a linear function of expectation zero.
Thus every body contains the origin.  Since the block means are
centered and have norm at most one, the Gaussian norm bound controls
the bodies.  Define their sum and a conservative inner radius by
\begin{equation}
                  S=\sum_{i=0}^N K_i,\qquad r_0=1/100 .
 \label{eq:init:sum-body}
\end{equation}
The first equality defines the Minkowski sum.  The sum index
starts at zero to include the vertical segment.  The second
equality chooses the inner radius.
Then
\begin{equation}
 K_i\subseteq P_i+4K_0\subseteq6B,\qquad
 r_0B\subseteq S\subseteq6qB .
 \label{eq:init:radii}
\end{equation}
The first inclusion uses
\(\mathbb{E}\max_e|h_{ie}|\le1+\sqrt3<4\), where the first
inequality uses the mean bound and Cauchy--Schwarz, and the second
compares the two numerical constants.  The second uses the Gale vertex
norm bound.  The third relation follows from the horizontal support
estimate and the vertical Gaussian maximum estimate proved next.
The fourth follows by adding the individual
outer-radius bounds.

The centered Gale frame gives a projected support sum at least
\(\|x\|/(2\sqrt6)\): for three centered real numbers their
maximum is at least their Euclidean norm divided by \(\sqrt6\),
and the frame controls the combined Euclidean norm.
Jensen's inequality therefore gives a lifted support sum at least
\(\|x\|/(2\sqrt6)-\sqrt N|z|\).  Independently, a centered
deterministic shift minimizes the expected maximum of identically
distributed Gaussians at zero, by convexity and permutation
symmetry.  The expected maximum of two standard Gaussians is
\(1/\sqrt\pi\), by the expectation of their absolute difference;
it exceeds one half.  Including the segment, the sum support is
therefore at least
\begin{equation}
 \max\{\|x\|/(2\sqrt6)-\sqrt N|z|,\ (N/2+1)|z|\}.
 \label{eq:init:inner-support}
\end{equation}
This lower bound combines the preceding two estimates.  Since
\(N/2+1\ge\sqrt N\), by squaring or completing a square, it
is at least \(\|x\|/(4\sqrt6)\) and at least \(|z|\).
These two lower bounds imply the claimed inner radius.

For a unit vector \(\theta\) on the upper hemisphere, let
\(\theta_q\) denote its last coordinate.  Use the chart
\begin{equation}
 \theta=(u,1)/\sqrt{1+\|u\|^2},\qquad
 \rho(\theta)=h_0(\theta)
       D_N(D^2h_1(\theta),\ldots,D^2h_N(\theta)).
 \label{eq:init:sphere-density}
\end{equation}
The first equality defines the chart.
The second defines the original mixed-area density.
The perspective Hessian and the
spherical Jacobian give
\begin{equation}
 \rho(\theta)\,\mathrm{d}\omega(\theta)=\frac{Q(u)}{N!}\,\mathrm{d}u,
 \qquad
 \rho(\theta)=\frac{Q(u)}{N!\,\theta_q^{N+1}} .
 \label{eq:init:chart-density}
\end{equation}
For the first equality, the tangent congruence of the Hessians
contributes the factor
\((1+\|u\|^2)^{(N+2)/2}\), while the vertical support and
surface Jacobian cancel it; the factor \(N!\) converts a
normalized mixed discriminant to its coefficient.  The second
equality uses the surface Jacobian
\(\mathrm{d}\omega=(1+\|u\|^2)^{-(N+1)/2}\mathrm{d}u\).
That Jacobian follows by taking the determinant of the chart's
Gram matrix.  By the coarea identity, the upper hemisphere has
mass \(\gamma\kappa/N!\).  Reflection gives the same calculation
with mean \(-m\) on the lower hemisphere, so the two hemisphere
masses agree.  We retain the upper hemisphere to preserve the
specified mean \(m\).

\begin{lemma}[Derivatives of the Gaussian lift]
\label{lem:init:lift-derivatives}
For unit ambient directions \(a,b,c\), write \(D_a\) for directional
differentiation in direction \(a\), and similarly for \(b,c\).
For every lifted body and every point with nonzero last coordinate, the Hessian and third
derivative satisfy
\begin{equation}
 \|\nabla^2h_i(x,z)\|_{\mathrm{op}}\le\frac{12}{|z|},
 \qquad
 |D_aD_bD_ch_i(x,z)|\le\frac{120}{|z|^2}.
 \label{eq:init:local-derivatives}
\end{equation}
The first inequality follows by moving one derivative onto the
Gaussian density and applying the second-moment bounds in the proof.  The second follows
from a second integration by parts and the polynomial-moment bounds
in that proof.  Unit directions specify the ambient trilinear norm.  They also hold for the
segment support away from the equator, where both derivatives
vanish.
\end{lemma}

\begin{proof}
Fix one nonsegment body.  Let \(A\) have its three Gale vertices
as rows, let \(m_i\) be its mean block, and let \(Z\) be a
standard Gaussian vector in three dimensions.  Let \(y\) range
over \(\mathbb{R}^3\).  Put
\begin{equation}
 f(y)=\max_e y_e,\qquad
 Y=Ax-zm_i+zZ,\qquad p=\nabla f .
 \label{eq:init:lift-ibp-data}
\end{equation}
The first equality defines the maximum.  The second defines
its Gaussian argument.  The third defines its almost-everywhere
gradient.  The gradient has norm at most
one.  Gaussian symmetry identifies \(h_i(x,z)\) with
\(\mathbb{E} f(Y)\).  The Gale frame and mean guard give operator norm at most
\(\sqrt2\) for \(A\) and norm at most one for \(m_i\).
For a unit ambient direction \(a=(a_x,a_z)\), with the equality
separating its horizontal and vertical coordinates, define
\begin{equation}
 q_a=Aa_x-m_i a_z,\quad
 Q_a=q_a+a_zZ,\quad
 H_a=Z\cdot q_a+a_z(\|Z\|^2-3).
 \label{eq:init:ibp-polynomials}
\end{equation}
The first equality defines the deterministic part of the direction
vector.  The second defines the directional derivative of \(Y\).
The third defines the scalar factor associated with that derivative.  Cauchy--Schwarz gives
\(\|q_a\|\le\sqrt3\le2\), using the frame and mean bounds for
the first inequality and comparing the constants for the second.
Gaussian second moments then give
\begin{equation}
 \mathbb{E}\|Q_a\|^2\le7,\qquad
 \mathbb{E}H_a^2\le10 .
 \label{eq:init:ibp-moments}
\end{equation}
The first bound uses
\(\mathbb{E}\|Q_a\|^2=\|q_a\|^2+3a_z^2\),
by the zero Gaussian mean and the sum of its three coordinate variances.
The second uses zero covariance between a linear Gaussian and
its centered squared norm, whose variance is six.

Consider positive \(z\); reflection handles negative \(z\).
Define the vector polynomials
\begin{equation}
 T_{ab}=Q_aH_b-a_zQ_b,\qquad
 S_{abc}=T_{ab}(H_c-c_z)-(\nabla_ZT_{ab})Q_c .
 \label{eq:init:ibp-tensors}
\end{equation}
The first equality defines the vector in the second-derivative
integration-by-parts formula.  The second defines the vector in
the third-derivative formula.
Differentiating the expected maximum and integrating by parts
in the Gaussian coordinates yields
\begin{equation}
 D_aD_bh_i=z^{-1}\mathbb{E}[p(Y)\cdot T_{ab}],
 \qquad
 D_cD_aD_bh_i=z^{-2}\mathbb{E}[p(Y)\cdot S_{abc}] .
 \label{eq:init:ibp-identities}
\end{equation}
For the first equality, integration by parts replaces the
derivative of \(p\) by the factor \(H_b\);
differentiating \(Q_a\) contributes the subtracted vector.
Repeating this step and differentiating \(z^{-1}\) gives the
second equality.  The first identity and the preceding second
moments bound the Hessian by Cauchy--Schwarz.  Its resulting bound
is \((\sqrt{70}+\sqrt7)/z<12/z\), since the numerator on the
left is less than twelve and the denominator is positive.

For completeness, the moments needed for the second identity
can be bounded without dimension-dependent constants.  Expanding
the polynomials gives
\begin{equation}
 \begin{split}
 \mathbb{E}\|Q_aH_b\|^2
 ={}&\|q_a\|^2\|q_b\|^2+6b_z^2\|q_a\|^2
       +5a_z^2\|q_b\|^2\\
    &+42a_z^2b_z^2+8a_zb_z\,q_a\cdot q_b
 \le134 .
 \end{split}
 \label{eq:init:ibp-fourth-moment}
\end{equation}
The equality uses the radial Gaussian moments \(3,15,105\)
of orders two, four and six, and, for arbitrary vectors \(u,v\)
in \(\mathbb{R}^3\), the contraction identity
\(\mathbb{E}[(u\cdot Z)(v\cdot Z)\|Z\|^2]=5u\cdot v\),
obtained by expanding independent coordinates.  The inequality
uses the bounds on \(q_a,q_b,a_z,b_z\).
Thus the square root of the expected squared norm of \(T_{ab}\) is less than fifteen,
by the triangle inequality and the moment of \(Q_b\).
Define the scalar factor \(D_{bc}\) by the first equality below.
Polynomial differentiation and Gaussian moments then give
\begin{equation}
 \begin{split}
 D_{bc}&=(q_b+2b_zZ)\cdot Q_c,\\
 (\nabla_ZT_{ab})Q_c
 &=a_zQ_cH_b+Q_aD_{bc}-a_zb_zQ_c,\\
 \mathbb{E}D_{bc}^2&\le160 .
 \end{split}
 \label{eq:init:ibp-last-moment}
\end{equation}
The first equality defines the scalar factor.  The second is
polynomial differentiation.  For the last bound, the constant,
linear and radial squares contribute at most \(16,36,60\);
the sole nonzero cross term contributes at most \(48\).
All odd cross moments vanish by Gaussian symmetry.
Cauchy--Schwarz in the five terms of \(S_{abc}\) now gives
\begin{equation}
 \mathbb{E}\|S_{abc}\|
 \le15\sqrt{10}+15+\sqrt{70}+\sqrt{1120}+\sqrt7<120 .
 \label{eq:init:ibp-third-bound}
\end{equation}
The first inequality bounds its products with \(H_c\), with
\(c_z\), and the three differentiated-polynomial terms by the
five displayed moment bounds.  The strict inequality compares
the resulting numerical sum with 120.  This proves the
third-derivative estimate.
All calculations apply first to a smooth convex one-Lipschitz
mollification of \(f\).  Its gradients remain bounded by one;
the integrands are bounded by fixed Gaussian polynomials.
Dominated convergence justifies the displayed formulas for
the original maximum, locally away from the equator.
\end{proof}

For a convex body \(K\) in \(\mathbb{R}^q\), write \(V_q\) for
the symmetric mixed volume normalized by
\(V_q(K,\ldots,K)=\operatorname{Vol}_q(K)\); the equality fixes
its normalization.  Let \(M_0\) be the mixed volume of the
tuple consisting of the segment and the \(N\) lifted bodies.
It is positive by the chart mass identity.  The parent cover
comparison gives a first-replacement bound.  Set \(B_0=16N\);
this equality chooses the common upper bound proved next.  For
argument indices \(a,b\) from zero through \(N\),
\begin{equation}
 \frac{V_q(K_0,\ldots,K_{a-1},K_b,K_{a+1},\ldots,K_N)}
      {M_0}\le B_0 .
 \label{eq:init:first-replacement}
\end{equation}
The inequality follows from the duplicated-cover comparison
for nonsegment replacements and from the lifted-body containment
for a replacement of the segment, as detailed next.  It holds
for every pair of argument indices.  Replacing one nonsegment body
by another retains the segment, so projection identifies the
ratio with a duplicated projected mixed-volume ratio.
To display its normalization, denote the omitted parent color
by \(r_*\) and its omitted covering sums by \(\kappa_j\),
so the current square covering sum is \(\kappa_{r_*}=\kappa\),
by the definition of the omitted parent color.
For distinct retained colors \(a,b\), let \(q_{a;br_*}\)
be the covering sum obtained from the parent by omitting
colors \(b,r_*\) and taking two labeled copies of color \(a\).
Write \(P_b[2]\) for two copies in the mixed-volume tuple.
Let \(\ell\) range over the retained colors other than \(a,b\).  Then
\begin{equation}
 \frac{V_N(P_b[2],P_\ell:\ell\ne a,b)}
      {V_N(P_1,\ldots,P_N)}
    =\frac{q_{a;br_*}}{2\kappa_{r_*}}
    \le2\frac{\kappa_b}{\kappa_a}\le4 .
 \label{eq:init:projected-replacement}
\end{equation}
The unequal-index condition omits the replaced color and the
color already present twice.  The equality is the
complementary-minor identity, including the factor two for the
repeated argument.  The first inequality is the duplicated-cover comparison
with duplicated color \(a\); the second uses parent balance.
Replacing a nonsegment body by the
segment gives two parallel segments and zero mixed volume.
For a replacement of the segment, expand the inclusions in
\eqref{eq:init:radii}.  Exactly one vertical segment survives.
The two copies of the replacing color contribute two base
terms; each of the other \(N-1\) choices contributes at most
four.  The resulting ratio is at most
\(4[2+4(N-1)]\le16N\), because the expanded left side is
eight less than the right side.  A replacement by the same argument has ratio one.

We derive the padding estimate, including its short
differential proof.  If a tuple of \(q\) bodies has positive
mixed volume and every first replacement has ratio at most
\(B_0\), let \(t\) be nonnegative and let \(Z(t)\) be the mixed volume after adding \(tS\)
to each argument.  Let \(Z_i(t)\) and \(Z_{ij}(t)\) replace,
respectively, one argument and two distinct arguments of that padded tuple by
\(S\).  Multilinearity and the positive-sum consequence of
Alexandrov--Fenchel in \eqref{eq:cover-reverse-af} give
\begin{equation}
 Z'=\sum_iZ_i,\qquad Z''=\sum_{i\ne j}Z_{ij},\qquad
 ZZ_{ij}\le2Z_iZ_j .
 \label{eq:init:padding-differential}
\end{equation}
The first equality differentiates each argument once.  The
second differentiates the resulting sum once more.  The
unequal-index restriction follows because each argument is affine
in the padding parameter.  The inequality applies
\eqref{eq:cover-reverse-af} to the two varying arguments and
\(S\), with the other arguments fixed.
Consequently the positive logarithmic derivative \(Z'/Z\)
has derivative at most its square, since summing the last
inequality gives \(ZZ''\le2(Z')^2\), by adding its ordered
pair bounds and then the nonnegative diagonal terms.  Initially it is at
most \(B_0q^2\), by summing the first replacements.
Integrating its reciprocal and then the logarithmic derivative
gives
\begin{equation}
 1\le\frac{Z(t)}{Z(0)}
       \le\frac1{1-B_0q^2t}
       \quad\text{when }0\le t<(B_0q^2)^{-1}.
 \label{eq:init:padding}
\end{equation}
The lower bound is monotonicity.  The upper bound follows
from the two integrations.  The nonnegative lower restriction
is the domain of Minkowski padding.  The strict upper restriction
keeps the denominator positive.

Choose the ball radius and local regularity constants by
\begin{equation}
 \lambda=\min\{1/4,r_0/(16B_0q^2)\},\qquad
 \Lambda_0=100/\delta_0,\qquad M_0'=5000/\delta_0^2 .
 \label{eq:init:local-smoothing-parameters}
\end{equation}
The first equality reserves a constant mixed-volume inflation.
The second chooses a local Hessian bound.  The third chooses
a local third-derivative bound.  The latter two bounds hold
whenever the last coordinate has magnitude at least
\(\delta_0/2\).  Define further rational or integer parameters by
\begin{equation}
 \begin{split}
 e_0&=\min\{\delta_0/4,\lambda/[16(M_0'+\Lambda_0)]\},\\
 b_0&=\min\{b\in\mathbb{Z}_{>0}:
             2^b\ge8q^2\max\{1,\Lambda_0\}/\lambda\},\\
 t_0&=\lceil\sqrt{2b_0}\rceil,\qquad L_0=qt_0,\\
 \tau&=\min\{e_0/L_0,\lambda/(6q),1/q\}.
 \end{split}
 \label{eq:init:smoothing-schedule}
\end{equation}
The first equality gives the local perturbation tolerance.
The second selects the least integer meeting the two stated
conditions.  The index restriction requires a positive integer.
The inequality is the required Gaussian-tail threshold.
The next equality rounds the entry cutoff up.  The following
equality converts it to a matrix-norm cutoff.  The last equality
enforces the three smoothing-scale bounds.
Binary lengths and an integer square root compute all these
parameters with polynomial binary work.

Let \(W\) be a matrix of \(q^2\) independent standard
Gaussians.  For a vector \(x\) in the full lifted ambient space,
define the homogeneous smoothed supports by
\begin{equation}
 \widetilde{h}_i(x)
      =\mathbb{E} h_i((I+\tau W)x)+\lambda\|x\|.
 \label{eq:init:homogeneous-smoothing}
\end{equation}
The equality defines a support function because each summand
is a support function and expectation preserves convexity
and positive homogeneity.  Denote its body by
\(\widetilde{K}_i\).  Jensen's inequality and the
six-Lipschitz property of \(h_i\) give
\begin{equation}
 K_i\subseteq\widetilde{K}_i\subseteq K_i+2\lambda B .
 \label{eq:init:smoothing-inclusion}
\end{equation}
The first inclusion uses the mean identity
\(\mathbb{E}(I+\tau W)x=x\), because the matrix entries are
centered, and the added ball.
For the second, the expected support change is at most
\(6\tau\sqrt q\,\|x\|\le\lambda\|x\|\), by the
Gaussian norm bound and the chosen scale, and the added
ball contributes one further \(\lambda\).
Since \(r_0B\) is contained in \(S\), padding with
\(t=2\lambda/r_0\), the amount covering the added ball,
and \eqref{eq:init:padding} yield
\begin{equation}
 V_q(\widetilde{K}_0,\ldots,\widetilde{K}_N)
                   \le e^{1/4}M_0 .
 \label{eq:init:volume-inflation}
\end{equation}
Indeed the normalized padding parameter
\(2B_0q^2\lambda/r_0\) is at most one eighth, and on
that interval the negative logarithm of one minus the
parameter is at most twice the parameter.

The smoothing also dominates the original curvature on the
retained chart.  The entrywise Gaussian tail bound gives
\begin{equation}
 \Pr\{\|W\|_{\mathrm{op}}>L_0\}
 \le2q^2e^{-t_0^2/2}
 \le2q^2\,2^{-b_0}
 \le\frac{\lambda}{4\max\{1,\Lambda_0\}} .
 \label{eq:init:matrix-tail}
\end{equation}
The inequality inside the event selects a matrix whose operator
norm exceeds the cutoff.  The first probability bound is a union
bound: entrywise magnitude at most \(t_0\) implies Frobenius norm
at most \(qt_0\).
The second uses the definition of \(t_0\) and \(e>2\),
which follows from the first three exponential-series terms.
The last is the threshold defining \(b_0\).
On the complementary event the perturbation has operator
norm at most \(e_0\).  For any unit \(\theta\) with
last coordinate at least \(\delta_0\), the entire perturbed
segment remains in the annulus with norm between one half
and two and last coordinate at least \(\delta_0/2\).
The product rule and the local derivative estimates give
\begin{equation}
 \begin{split}
 &\|(I+\tau W)^{\top}\nabla^2h_i((I+\tau W)\theta)
                   (I+\tau W)-\nabla^2h_i(\theta)\|_{\mathrm{op}}\\
 &\qquad\le4(M_0'+\Lambda_0)e_0\le\lambda/4 .
 \end{split}
 \label{eq:init:pullback-error}
\end{equation}
For the first inequality, insert the pullback of the
unperturbed Hessian; its two errors are bounded by
\((1+e_0)^2M_0'e_0\) and
\((2e_0+e_0^2)\Lambda_0\).
The last inequality is the chosen perturbation tolerance.
Discarding the bad event loses at most another
\(\lambda/4\) in Loewner order, by
\eqref{eq:init:matrix-tail} and the local Hessian bound.
The bad-event expectation is itself convex, hence has a
positive semidefinite Hessian measure.  The full smoothing
is smooth away from zero, and the good-event part is smooth
on this cap, so that measure is a positive semidefinite
classical Hessian there.  The added ball supplies the
remaining buffer.  Thus
\begin{equation}
 D^2\widetilde{h}_i(\theta)\succeq D^2h_i(\theta)
       \quad\text{throughout the retained upper chart}.
 \label{eq:init:loewner-domination}
\end{equation}
The inequality is the preceding buffered lower bound.
It requires no positive lower eigenvalue for the original
Hessian.

\begin{lemma}[Global regularity after smoothing]
\label{lem:init:global-regularity}
Define
\begin{equation}
                  \Lambda=12/\tau+\lambda,\qquad M=90/\tau^2 .
 \label{eq:init:global-constants}
\end{equation}
The first equality defines the upper curvature constant.
The second defines the third-derivative constant.
At every unit vector, the smoothed support and its tangent
Hessian satisfy
\begin{equation}
 \lambda\le\widetilde{h}_i\le7,\qquad
 \lambda I\preceq D^2\widetilde{h}_i\preceq\Lambda I,\qquad
                    \|\nabla^3\widetilde{h}_i\|\le M .
 \label{eq:init:global-bounds}
\end{equation}
The support lower bound follows from origin containment and
the added ball.  The support upper bound follows from
\eqref{eq:init:smoothing-inclusion} and the original outer radius.
The curvature lower bound is the added-ball contribution.
The curvature upper bound follows from the Gaussian Hessian
estimate and the heat correction computed below.  The
third-derivative bound follows from the third Gaussian derivative
and the radial terms of the homogeneous extension computed below.
\end{lemma}

\begin{proof}
Fix a six-Lipschitz input support \(h\).  For a standard
Gaussian vector \(Z\) in \(q\) dimensions define
\begin{equation}
 g_\tau(x)=\mathbb{E}h(x+\tau Z),\qquad H_\tau=\nabla^2g_\tau .
 \label{eq:init:gaussian-convolution}
\end{equation}
The first equality defines ordinary Gaussian convolution
and the second its Hessian.  Moving a derivative from the bounded gradient onto the Gaussian
density gives
\begin{equation}
 0\preceq H_\tau,\qquad
 \|H_\tau\|_{\mathrm{op}}\le6/\tau,\qquad
                    \|\nabla^3g_\tau\|\le6\sqrt2/\tau^2 .
 \label{eq:init:convolution-derivatives}
\end{equation}
Convexity gives the first inequality.  For the second,
one derivative of the Gaussian kernel contributes a
standard normal with first absolute moment at most one.
For the third, let \(a,b\) be unit vectors in \(\mathbb{R}^q\).
Two derivatives contribute
\((a\cdot Z)(b\cdot Z)-a\cdot b\), whose second moment
is \(1+(a\cdot b)^2\le2\), since Cauchy--Schwarz bounds
the absolute inner product of two unit vectors by one.
Cauchy--Schwarz and the bounded gradient give the constants.

Positive homogeneity and the heat equation give
\begin{equation}
 g_\tau(x)-x\cdot\nabla g_\tau(x)
              =\tau\partial_\tau g_\tau(x)
              =\tau^2\operatorname{tr}H_\tau(x).
 \label{eq:init:heat-euler}
\end{equation}
The first equality differentiates
\(g_\tau(x)=\tau g_1(x/\tau)\), which follows by
homogeneity of \(h\).  The second is the Gaussian heat
equation, obtained by differentiating the convolution
kernel and integrating by parts.
At a unit \(\theta\), let \(P\) be the orthogonal tangent
projector and put \(c=\tau^2\operatorname{tr}H_\tau(\theta)\);
this equality names the heat correction.
Since \(W\theta\) is a standard Gaussian vector, the
homogeneous smoothing without its ball equals
\(\|x\|g_\tau(x/\|x\|)\).  Differentiating this
homogeneous extension therefore gives
\begin{equation}
 D^2\widetilde{h}(\theta)=
       PH_\tau(\theta)P+(c+\lambda)P,\qquad
                    0\le c\le6\tau\sqrt q .
 \label{eq:init:tangent-heat}
\end{equation}
The equality is the Hessian of the extension together
with \eqref{eq:init:heat-euler}.  The lower bound is
convexity.  For the upper bound, integration by parts
gives
\(\tau\operatorname{tr}H_\tau
 =\mathbb{E}[Z\cdot\nabla h(\theta+\tau Z)]\),
by differentiating the Gaussian kernel once;
Cauchy--Schwarz bounds the expectation by \(6\sqrt q\).
The scale choice and \eqref{eq:init:convolution-derivatives}
give the claimed curvature interval.

To bound the third derivative, move tangent vectors by
parallel transport along a unit-speed great circle.
Their ambient derivatives are radial.  Differentiating
\eqref{eq:init:tangent-heat} and the first expression
for \(c\) in \eqref{eq:init:heat-euler} gives the following expression.
For three tangent unit directions \(a,b,c_1\), the third derivative is
\begin{equation}
 \nabla^3g_\tau[a,b,c_1]
 -(a\cdot b)H_\tau[\theta,c_1]
 -(a\cdot c_1)H_\tau[\theta,b]
 -(b\cdot c_1)H_\tau[\theta,a] .
 \label{eq:init:third-tangent}
\end{equation}
The expression follows because the directional derivative
of \(g_\tau-\theta\cdot\nabla g_\tau\) in direction
\(a\) is \(-H_\tau[\theta,a]\); the two moving frame
vectors give the other radial Hessian terms.
The added ball has zero third derivative on three
tangent directions.  Formula
\eqref{eq:init:convolution-derivatives} bounds the
absolute value by \(6\sqrt2/\tau^2+18/\tau<27/\tau^2\),
because the smoothing scale is at most one and the two numerical
coefficients sum to less than twenty-seven.
Homogeneity gives a third derivative with one radial
argument equal to the negative tangent Hessian, and
with two radial arguments equal to zero, by
differentiating the identity
\(\nabla^2\widetilde{h}(\theta)\theta=0\),
the differentiated Euler identity for a homogeneous support.
Decomposing three arbitrary unit directions into radial
and tangent components therefore adds at most
\(3\Lambda\).  Use \(\tau\le1,\ \lambda\le1/4\), where
the first inequality follows from the smoothing-scale choice and
the second from the ball-radius choice.  The total is less than
\(90/\tau^2\), proving the bound.
\end{proof}

\subsection{The auxiliary sphere measure}

For each smoothed body, write
\(Q_i(\theta)=D^2\widetilde{h}_i(\theta)\); this equality
defines its tangent curvature matrix.  Define the auxiliary density,
its normalizing constant, and its probability measure by
\begin{equation}
 \psi(\theta)=D_N(I,I,Q_1(\theta),\ldots,Q_{N-2}(\theta)),
 \qquad
 Z_\psi=\int\psi\,\mathrm{d}\omega,
 \qquad
 \mathrm{d}\mu(\theta)=\frac{\psi(\theta)}{Z_\psi}\,\mathrm{d}\omega(\theta).
 \label{eq:init:base-density}
\end{equation}
The first equality defines a mixed discriminant with two
identity slots; for dimension two its remaining list is
empty.  The second equality defines its positive normalizing
constant.  The third defines the probability measure.
Only the listed \(N-2\) body Hessians are needed
for its evaluation.

For smooth functions on the unit sphere, write \(\nabla_S\) and
\(\nabla_S^2\) for the spherical gradient and Hessian.
Use \(\langle\cdot,\cdot\rangle_\mu\) for the inner product
obtained by integrating the product of its arguments against \(\mu\).

\begin{lemma}[Analytic bounds for the auxiliary measure]
\label{lem:init:poincare}
The auxiliary measure satisfies the Poincaré inequality with
constant one.
Define its logarithmic-gradient bound by
\begin{equation}
                         \zeta=qM/\lambda .
 \label{eq:init:zeta}
\end{equation}
This equality fixes a convenient upper bound.  For every
smooth real function \(f\) on the sphere,
\begin{equation}
 \operatorname{Var}_\mu(f)
       \le\int\|\nabla_S f\|^2\,\mathrm{d}\mu,\qquad
                 \|\nabla_S\log\psi\|\le\zeta .
 \label{eq:init:sphere-analytic-bounds}
\end{equation}
The first inequality specifies the Poincaré convention and
follows from the Alexandrov--Fenchel Dirichlet-form estimate
proved below.  The second follows by differentiating the
positive mixed discriminant slot by slot, also proved below.
\end{lemma}

\begin{proof}
Let \(f\) and \(g\) be smooth real functions on the unit sphere.
Extend them homogeneously to the punctured ambient space,
and use \(D^2f\) for the tangent
Hessian of that extension.  Thus
\(D^2f=\nabla_S^2f+fI\), by differentiation of the
homogeneous extension.  Define an operator and a symmetric
bilinear form by
\begin{equation}
 \begin{split}
 \mathcal{A}f&=\frac{D_N(D^2f,I,Q_1,\ldots,Q_{N-2})}{\psi},\\
 \mathcal{B}(f,g)&=\frac1q
      \int fD_N(D^2g,I,Q_1,\ldots,Q_{N-2})\,\mathrm{d}\omega .
 \end{split}
 \label{eq:init:af-operator}
\end{equation}
The first equality defines the operator and the second
defines the form.  To justify its symmetry for arbitrary
smooth functions, add a sufficiently large constant to
each function so that its homogeneous extension is a
support function with positive curvature.  The mixed-area
formula then identifies the form with a mixed volume,
which is symmetric.  Subtracting the added constants
extends that identity by bilinearity.
The same formula gives
\begin{equation}
 \mathcal{A}1=1,\qquad
 \mathcal{B}(1,1)=Z_\psi/q,\qquad
 \langle f,\mathcal{A}g\rangle_\mu
                =\mathcal{B}(f,g)/\mathcal{B}(1,1) .
 \label{eq:init:af-normalization}
\end{equation}
The first equality substitutes the identity tangent
Hessian of a constant-one support.  The second substitutes
the base density.  The third uses its normalization.

Choose a real constant \(t\) large enough to make the homogeneous
extension of \(f+t\) convex.  Apply Alexandrov--Fenchel to this
support, the unit ball, and the fixed remaining bodies.  It gives
\begin{equation}
             (\mathbb{E}_\mu f+t)^2
       \ge\langle f+t,\mathcal{A}(f+t)\rangle_\mu .
 \label{eq:init:af-gap}
\end{equation}
This inequality is Alexandrov--Fenchel divided by the
positive square of \(\mathcal{B}(1,1)\).
Symmetry and \(\mathcal{A}1=1\), as proved in
\eqref{eq:init:af-normalization}, cancel the linear and
quadratic terms in \(t\), leaving the same inequality
for \(f\) without the shift.

For every symmetric tangent matrix \(H\), define the mixed
cofactor tensor \(\mathcal{C}(\theta)\) by
\begin{equation}
 \operatorname{tr}(\mathcal{C}H)
       =D_N(H,I,Q_1,\ldots,Q_{N-2}).
 \label{eq:init:mixed-cofactor}
\end{equation}
This relation defines the tensor as the linear functional
in the first slot.  Positivity on positive semidefinite
matrices makes \(\mathcal{C}\) positive semidefinite, and
substituting \(H=I\), which selects the identity test matrix,
gives its trace \(\psi\).
Define \(\mathcal{L}\) by the second relation below.  Consequently
\begin{equation}
 0\preceq\mathcal{C}/\psi\preceq I,\qquad
 \mathcal{L}f:=(\mathcal{A}-I)f
              =\operatorname{tr}(\mathcal{C}\nabla_S^2f)/\psi .
 \label{eq:init:diffusion}
\end{equation}
The matrix lower bound follows from positivity of the mixed
cofactor tensor and of the density.  The upper bound follows
because the largest eigenvalue of a positive semidefinite matrix
is at most its trace.  The next equality defines \(\mathcal{L}\);
the last substitutes the homogeneous Hessian formula.
The operator is symmetric and annihilates constants,
by the corresponding properties of \(\mathcal{A}\).
Integrating its product rule therefore gives
\begin{equation}
 -\langle f,\mathcal{L}g\rangle_\mu
       =\int(\nabla_S f)^{\top}(\mathcal{C}/\psi)\nabla_Sg\,\mathrm{d}\mu .
 \label{eq:init:dirichlet}
\end{equation}
Indeed the product rule contributes twice the displayed
gradient product, and symmetry equates the two other
integrated terms.  The shifted Alexandrov--Fenchel
inequality with \(g=f\), which uses the same function in both
slots, now bounds the variance by this
energy.  The matrix upper bound in
\eqref{eq:init:diffusion} bounds it in turn by the
ordinary spherical gradient energy.  This proves the
Poincaré statement.

For the logarithmic-gradient bound, move an orthonormal
tangent frame by parallel transport along a unit-speed
great circle.  Its ambient derivatives are radial and
are annihilated by every homogeneous Hessian.
Thus each derivative \(Q_i'\) in that frame has
operator norm at most \(M\), by
Lemma~\ref{lem:init:global-regularity}.  Since the
curvatures are at least \(\lambda I\), this implies
\begin{equation}
       -(M/\lambda)Q_i\preceq Q_i'
                            \preceq(M/\lambda)Q_i .
 \label{eq:init:relative-curvature-derivative}
\end{equation}
The lower inequality uses the negative operator-norm bound
on the derivative and the curvature lower bound.  The upper
inequality uses the positive operator-norm bound and the same
curvature lower bound.  Differentiate the positive
mixed discriminant one slot at a time.  Multilinearity
and monotonicity bound its absolute logarithmic
derivative by \((N-2)M/\lambda\), which is at most
\(\zeta\).  Since the great-circle direction was
arbitrary, this proves the gradient estimate.
\end{proof}

We use the following finite version of the spherical
walk.  It is the endpoint coupling constructed in
Chen--Liu~\cite[Appendix~B.2]{ChenLiuMixedVolumes2026}, applied to the
preceding analytic bounds.  Stating the coupling
explicitly separates its mixing accuracy from its
coordinate accuracy.

\begin{lemma}[Finite endpoint interface]
\label{lem:init:endpoint}
Let \(\beta\) be a rational tolerance between zero and
one quarter, and let \(h_{\mathrm{end}}\) be a positive
rational coordinate tolerance.  For a positive smooth
sphere density with the bounds in
\eqref{eq:init:sphere-analytic-bounds}, set
\begin{equation}
 \begin{split}
 \alpha&=(q+\zeta)^{-1},\\
 C_P&=24\{1+3(q-1)(q+3)/\alpha^2\},\\
 T_S&=\left\lceil C_P(2\zeta+\log(16/\beta)+2)\right\rceil .
 \end{split}
 \label{eq:init:endpoint-parameters}
\end{equation}
The first equality defines the proposal scale.  The second
defines the reciprocal spectral-gap bound.  The third defines
a step budget dominating the source's mixing bound.
An upper binary approximation to the logarithm gives
an equally valid integer budget.

Fix a sufficiently small positive absolute rational constant
\(c_{\mathrm{end}}\) for which the following holds.  Define the relative tolerance and conditional failure allowance
\(\epsilon_{\mathrm{den}}\) by
\begin{equation}
              \epsilon_{\mathrm{den}}
                    =c_{\mathrm{end}}\beta/(T_S+1)^2 .
 \label{eq:init:endpoint-density-tolerance}
\end{equation}
This equality specifies the per-call accuracy budget.
The finite routine makes \(O(T_S)\) density-value calls with
this tolerance and failure allowance.  The routine returns a nonzero rational direction or
failure within a fixed polynomial binary-work and
random-bit budget.  Its normalized direction couples
within Euclidean distance \(h_{\mathrm{end}}\) of an ideal
walk endpoint except with probability at most \(\beta\).
The ideal endpoint has total variation distance at
most \(\beta\) from the specified sphere measure.
Every queried density argument has polynomial
description length, even on unsuccessful histories.
\end{lemma}

The relevant precision allocation follows directly from
the source's proof.  Its coordinate scale is taken at
most both \(h_{\mathrm{end}}\) and
\((1+\pi\zeta)^{-1}\); these restrictions ensure the
requested coupling and density-ratio stability.
The local coupling budget is proportional to
\(\beta/(T_S+1)^2\).  Its density-value tolerance is
proportional to that local budget and is independent
of the coordinate scale.  Equivalently, apply the
source's integration formulation to the constant
function one, declaring a Lipschitz upper bound large
enough to force its coordinate scale below
\(h_{\mathrm{end}}\).  That bound affects coordinate bits,
while the displayed density tolerance is unchanged.
In particular, replacing \(\beta\) by the smaller
coordinate tolerance in the denominator of
\eqref{eq:init:endpoint-density-tolerance} is unnecessary.
The proof below supplies all the density values by
finite rational procedures.

\subsection{Finite positive-semidefinite density values}

We next give the value procedure used at every sphere
query.  It estimates tangent curvature directly, without
estimating support values.  Let \(w\) be a nonzero
rational representative of a queried direction, and let
\(\theta=w/\|w\|\); this equality defines its ideal
unit representative.  A rational square-root computation
approximates that representative to any required absolute
accuracy.  For the fixed color currently queried, let
\(g_\tau\) denote the ordinary Gaussian convolution
of its lifted support, and let \(H_\tau=\nabla^2g_\tau\);
the equality defines the Hessian being estimated.
Let \(G\) be a standard
Gaussian vector of three heights and let \(Z\) be an
independent standard Gaussian vector in the lifted ambient
space.  Let \(a,b\) be coordinate indices from one through
\(q\).  Define random vertices and a score sample by
\begin{equation}
 \begin{split}
 A_e&=(v_{ie},-m_{ie}-G_e),\qquad
 Y=\theta+\tau Z,\\
 e_*&\in\operatorname{argmax}_e A_e\cdot Y,\qquad
 A=A_{e_*},\\
 J_{ab}&=(Z_aA_b+Z_bA_a)/(2\tau).
 \end{split}
 \label{eq:init:first-order-sample}
\end{equation}
The first equality defines each random lifted vertex.  The
second defines the Gaussian query point.  The next equality
defines the vertex selected by the displayed maximization.
The last equality defines the symmetrized matrix sample.
The algorithm uses a fixed tie-breaking rule.  Almost surely
there is no tie: the last coordinate of \(Y\) has a
Gaussian density, and conditional on its nonzero value,
each label-score difference has nonzero Gaussian height
variance.  This argument also covers repeated Gale
vertices.

Differentiating the random maximum once gives its
selected vertex.  Moving the derivative in \(Z\) onto its Gaussian
density then gives
\begin{equation}
 \mathbb{E}J_{ab}=(H_\tau(\theta))_{ab},\qquad
                  \mathbb{E}J_{ab}^2<23\tau^{-2}.
 \label{eq:init:first-order-moments}
\end{equation}
The first equality is the first-order Gaussian score
identity, symmetrized because the target Hessian is
symmetric.  It is justified by dominated convergence,
since every selected vertex has norm at most
\(3+\|G\|\).  For the second inequality, the square of
an average is at most the average of its squares.
Bound each vertex coordinate pointwise by
\(3+\|G\|\), then use independence of \(G\) and \(Z\)
before selecting the label.  The resulting second
moment is
\(\mathbb{E}(3+\|G\|)^2
 \le12+6\sqrt3<23\),
where the first inequality uses the three-dimensional Gaussian
second moment and Cauchy--Schwarz, and the second compares the
numerical constants.
Thus selection-induced dependence causes no loss.

\begin{lemma}[Finite tangent-curvature oracle]
\label{lem:init:curvature-oracle}
Given a nonzero rational direction, a relative
tolerance \(\epsilon\) and a failure allowance
\(\delta\), both between zero and one half, the
following bounded procedure returns a rational
positive semidefinite matrix with the exact radial
null vector.  Except with probability at most
\(\delta\), its restriction to the tangent space
lies between \(1-\epsilon\) and \(1+\epsilon\)
times the true smoothed curvature.  It uses
\begin{equation}
 O\!\left(\tau^{-2}q^2\lambda^{-2}\epsilon^{-2}
                                    \log(q/\delta)\right)
 \label{eq:init:curvature-sample-cost}
\end{equation}
Gaussian samples.  The expression follows from the
block parameters below.  Each sample and every
arithmetic operation use polynomially many bits in
the input length and the logarithms of the displayed
parameters.
\end{lemma}

\begin{proof}
Set the entry tolerance, block size, number of
blocks and total sample count to
\begin{equation}
 \epsilon_0=\frac{\epsilon\lambda}{8q},\qquad
 s_0=\left\lceil100\tau^{-2}\epsilon_0^{-2}\right\rceil,
 \qquad
 b=\text{the least odd integer at least }
       8\left\lceil\log_2\frac{4q^2}{\delta}\right\rceil,
 \qquad S=s_0b .
 \label{eq:init:median-parameters}
\end{equation}
The first equality reserves the entry tolerance for a
relative tangent-matrix approximation.  The second
chooses the Chebyshev block size.  The third chooses
the least odd block count satisfying the stated confidence
bound, and the last counts their total samples.
The second-moment bound and Chebyshev's inequality
make an ideal block mean fail its entry tolerance
with probability below one quarter.  Taking a
median of the independent block means and then a
union bound over the entries makes all ideal entry
errors at most \(\epsilon_0\), except with probability
at most \(\delta/4\).  The same blocks are used for
the two copies of each symmetric entry.

The selected label is discontinuous, so finite
arithmetic must preserve it outside a charged event.
Define the single-sample separation budgets by
\begin{equation}
 \delta_s=\frac{\delta}{16S},\qquad
 a_0=\frac{\delta_s\tau}{8},\qquad
 v_0=\frac{\delta_s a_0}{12}.
 \label{eq:init:argmax-parameters}
\end{equation}
The first equality defines the per-sample failure allowance.
The second defines the small-coordinate threshold.  The third
defines the score-gap threshold.  The density of \(Y_q\) is
at most \(1/\tau\).  Conditional on \(Y\) with
\(|Y_q|\ge a_0\), excluding the small-coordinate event,
a score difference has variance
\(2Y_q^2\) and density at most \(1/(2|Y_q|)\).
Integrating these densities and taking a union
bound over the three unordered label pairs yields the following
bounds.  In the minimum, let \(e,f\) range over distinct labels.
\begin{equation}
 \begin{split}
 \Pr\{|Y_q|<a_0\}&\le\delta_s/4,\\
 \Pr\{\min_{e\ne f}|A_e\cdot Y-A_f\cdot Y|\le v_0,\
                         |Y_q|\ge a_0\}&\le\delta_s/4 .
 \end{split}
 \label{eq:init:argmax-anticoncentration}
\end{equation}
The first event inequality selects a small last coordinate.
The first probability bound integrates its density over length
\(2a_0\) and uses the chosen threshold.  The unequal-index
restriction ranges over distinct labels, even when their Gale
vertices coincide.  The next event inequality selects a score
gap below the threshold.  The following inequality retains a
last coordinate outside the small-coordinate event.  The last
probability bound integrates each conditional density over length
\(2v_0\), takes the three-pair union bound, and substitutes the
chosen budgets.

Choose the least positive integer \(b_{\mathrm{G}}\) for which
\(2^{b_{\mathrm{G}}}\ge32qS/\delta\); this inequality fixes a
binary Gaussian-tail threshold.  Set
\(B_{\mathrm{G}}=q\lceil\sqrt{2b_{\mathrm{G}}}\rceil\); this equality
defines a rational norm cutoff.  There are at most \(2Sq\)
scalar Gaussian coordinates, since the lifted dimension is
at least three.  Their union tail is at most \(\delta/8\):
each scalar tail is at most twice the exponential of the negative
half squared cutoff, and the binary threshold bounds their sum.
The cutoff is polynomial in the dimension and the logarithm
of \(S/\delta\), and is computed by an integer square root.
Let \(\kappa_{\mathrm{ar}}\) be a positive Euclidean error tolerance.
Couple the finite Gaussian vectors and normalized query vector
to their ideal values within that tolerance.  Choose it as the largest
power of two, allowing negative integer exponents, satisfying
\begin{equation}
 \kappa_{\mathrm{ar}}\le\min\left\{1,\
       \frac{\delta_s^2\tau}{2048(B_{\mathrm{G}}+4)},\
       \frac{\epsilon_0\tau}{8(B_{\mathrm{G}}+4)}\right\}.
 \label{eq:init:sample-bit-precision}
\end{equation}
This inequality prescribes sufficient arithmetic
precision.  Its three terms impose a unit coupling
error, a score-margin error and a matrix-entry error,
respectively.  Allocate total Gaussian-generation
coupling failure at most \(\delta/8\).
On the norm-cutoff event, a computed score has
absolute error at most
\(8(B_{\mathrm{G}}+4)\kappa_{\mathrm{ar}}<v_0/2\),
by the triangle inequality in its vertex-vector
product and the chosen precision.  Therefore
the selected label agrees with its ideal value
outside \eqref{eq:init:argmax-anticoncentration}.
When that label agrees, the computed matrix
sample has entry error at most
\(6(B_{\mathrm{G}}+4)\kappa_{\mathrm{ar}}/\tau<\epsilon_0\),
by the same product estimate.  Summing the
exceptional label probabilities over the samples
costs less than \(\delta/16\).

These are binary-precision requirements, not
rejection limits proportional to inverse gap
probabilities.  To implement them, truncate a
scalar normal at a square-root logarithmic
cutoff and invert its distribution function on
a dyadic uniform grid.  Interval bisection
with rigorously bounded Gaussian Taylor sums
couples its value to a true normal at the
requested accuracy outside the assigned tail
and grid events.  On the truncated interval
the normal density has inverse of logarithmically
bounded encoding length, so the required number
of bits is polynomial in the logarithms of the
inverse allowances.  Use a shared dyadic grid
for all coordinates and samples.  Block sums
then increase numerator lengths only by the
logarithm of the sample count.
Test computed Gaussian norms against
\(B_{\mathrm{G}}+1\).  The extra unit absorbs the
permitted coupling error and avoids an
unbudgeted abort from rounding across the
ideal cutoff.  Larger values, invalid
representations and excessive output lengths
trigger a failed estimate within the fixed
operation cap.  Such a guard returns \(\lambda\) times the orthogonal
projector onto the subspace perpendicular to the queried direction.
This exact rational projector can be formed before sampling.

Let \(\widehat{H}\) be the rational symmetric
median estimate.  Define an exact rational
projector and tangent output by
\begin{equation}
 P=I-\frac{ww^{\top}}{w^{\top}w},\qquad
 \widehat{Q}=P\widehat{H}P+
       \{\tau^2\operatorname{tr}\widehat{H}+\lambda\}P .
 \label{eq:init:rational-tangent-output}
\end{equation}
The first equality is the orthogonal projector
formula.  The second implements the exact
heat/Euler tangent identity
\eqref{eq:init:tangent-heat}.
The two successful entry-error budgets give
operator error at most \(2q\epsilon_0\) for
\(\widehat{H}\).  The trace term and
\(q\tau^2\le1\), by the smoothing-scale choice, bound the tangent
operator error by
\(4q\epsilon_0=\epsilon\lambda/2\),
by the definition of the entry tolerance.
The true curvature is at least \(\lambda I\),
so this is a relative Loewner approximation
within the requested tolerance.
The projector formula makes the radial null
vector exact.

Finally test positive definiteness of
\(\widehat{Q}+I-P\) by exact rational
elimination.  If the test fails, use
\(\lambda P\) as the output.  Every successful
estimate passes the test, and every execution
therefore returns a rational positive
semidefinite tangent matrix.  The union of
the estimation, Gaussian-tail, coupling and
label events is below \(\delta\).
Substituting the block parameters gives
\eqref{eq:init:curvature-sample-cost}.
\end{proof}

The mixed-discriminant primitive receives rational
matrices in a rational tangent basis.  For an index \(k\) from
one through \(q\), let \(e_k\) be the corresponding standard
coordinate vector.  To keep the normalization exact, choose an
index \(j\) at which \(|w_j|\) is maximal.  Define the basis vectors by
\begin{equation}
 t_k=e_k-(w_k/w_j)e_j\quad(k\ne j).
 \label{eq:init:tangent-basis}
\end{equation}
The first relation defines each basis vector.  The unequal-index
restriction omits the maximal-coordinate index.
Let \(T\) be the matrix with these vectors as columns, and let
\(G_T\) be its Gram matrix.  Then
\begin{equation}
 G_T=T^{\top}T .
 \label{eq:init:tangent-gram}
\end{equation}
This equality expresses the Gram matrix as the matrix of inner
products of the basis columns.  The maximal
coordinate is nonzero.  The Gram eigenvalues
lie between one and \(q\), because it is
identity plus the outer product of a vector
whose coordinates have magnitude at most one.
For tangent matrices \(Q^{(1)},\ldots,Q^{(N)}\),
the correct coordinate formula is
\begin{equation}
 D_N^{\mathrm{tangent}}(Q^{(1)},\ldots,Q^{(N)})
 =\frac{D_N(T^{\top}Q^{(1)}T,\ldots,T^{\top}Q^{(N)}T)}
             {\det G_T}.
 \label{eq:init:gram-correction}
\end{equation}
The equality follows by changing from this
basis to an orthonormal one and using the
determinant congruence in every mixed-discriminant
slot.  The identity slots of the sphere
density become \(G_T\), not the coordinate
identity matrix.

For a density query at tolerance
\(\epsilon_{\mathrm{den}}\), use the curvature
oracle in each body slot with tolerance and
failure allowance
\(\epsilon_{\mathrm{den}}/(20N)\).  Use the
mixed-discriminant primitive at relative
tolerance and failure allowance
\(\epsilon_{\mathrm{den}}/4\).
Multilinearity and monotonicity multiply the
Loewner factors over at most \(N\) slots,
so the resulting value has relative error
at most \(\epsilon_{\mathrm{den}}\).
A union bound gives the same upper bound
on conditional failure.  Division by
the exact positive Gram determinant adds
no error.  Finally clip the value to
\begin{equation}
              [\,\lambda^{N-2}/2,\ 2\Lambda^{N-2}\,].
 \label{eq:init:density-clipping}
\end{equation}
This interval contains the true sphere
density and every successful relative
estimate.  It follows from the curvature
bounds and the two identity slots.
Clipping therefore cannot worsen the
relative error and makes all density
ratios defined even after a failed estimate.
Output-length and operation guards are
applied before parsing any primitive's
output.

The original chart density and its conditional edge probabilities use
only positive scalar Gaussian factors.  Let \(\epsilon_w\) be the requested
relative weight tolerance.  All vertex norms are at most
two and the mean norm is at most one.  Define an integer argument
bound \(A_w\) for \eqref{eq:init:weights}, after standardizing
their fixed variances, by
\[
                 A_w=\lceil16(R+1)\rceil.
\]
This equality defines a conservative common argument bound from the
retained chart radius, the vertex-norm bound, and the mean-norm bound.
Compute the rational linear forms first, using
their shared denominator.  Approximate the fixed square-root constants
in the standardized arguments, and round the resulting arguments, to
absolute error at most a sufficiently small constant times
\(\epsilon_w/(A_w+1)\).  The logarithmic derivative bounds proved in
Lemma~\ref{lem:gaussian-values} make this perturbation consume a fixed
small fraction of the requested relative weight tolerance
\(\epsilon_w\).  The retained argument precision is
\(O(\log(A_w+1)+\log(1/\epsilon_w))\) bits.  Rational bisection computes the square roots with that order of
precision, including the extra bits needed for multiplication by
the bounded linear arguments.

Apply Lemma~\ref{lem:gaussian-values} to the short rational arguments,
giving each Gaussian factor and the fixed positive normalization a
relative tolerance of \(\epsilon_w/100\).  The lemma's positive lower
bound gives a lower bound for their product whose negative binary
logarithm is \(O((A_w+1)^2)\).  Finally round the positive product to
a dyadic with absolute rounding error at most \(\epsilon_w/100\)
times that explicit lower bound.  This last rounding preserves
positivity, stays within the relative weight budget, and uses only
\(O((R+1)^2+\log(1/\epsilon_w))\) output bits.  For one weight the
subsequent scalar Gaussian work is
\begin{equation}
 \widetilde{O}\!\left(
          (R+1)^{12}+\log^6(1/\epsilon_w)+1\right),
 \label{eq:init:scalar-gaussian-cost}
\end{equation}
by the sixth power of the squared argument bound in
\eqref{eq:gaussian-elementary-cost}.  The input reading, exact linear
forms, initial division and rounding are accounted for separately.
The finite procedure therefore incurs no inverse weight or inverse
Gaussian-tail factor.
Keeping the exact edge
vectors and replacing only their positive
weights preserves positive semidefiniteness,
even for singular edge matrices.
For a mixed-discriminant query with relative
tolerance \(\epsilon\), give each weight
tolerance \(\epsilon/(20N)\), and give
the rational mixed-discriminant primitive
tolerance \(\epsilon/4\).
The products of the nonnegative slot
factors then preserve the required
relative accuracy.  Algebraic zero
coefficients receive value zero on every
execution of the primitive.

To select the edge tuple conditionally,
fix one color at a time.  Its three
candidate masses are mixed discriminants
with the already fixed rank-one slots,
the current candidate rank-one slot,
and all remaining \(H_i\) slots.
Their sum is the current mass by
multilinearity.  If all three estimates are zero, report failure.
On simultaneous successful estimates, the positive current mass excludes
this case, so the guard is covered by the existing value-failure allowance.
Otherwise normalize their positive
approximations and select a candidate
using a finite uniform coin.  There are
at most \(3N\) value queries, with no
enumeration of colorful choices.
The complementary label of each selected
edge is the output original label.
This finite conditional selection remains
valid for zero candidate coefficients and
rank-one or otherwise singular individual
matrices.

\subsection{One rejection step to the original finite distribution}

Define a comparison density and an acceptance bound by
\begin{equation}
 \widetilde{\rho}(\theta)=\widetilde{h}_0(\theta)
            D_N(Q_1(\theta),\ldots,Q_N(\theta)),\qquad
                         U=7\Lambda^2 .
 \label{eq:init:comparison-density}
\end{equation}
The first equality defines a proof-only density; the
algorithm never evaluates it.  The second chooses an
upper bound for its ratio to the auxiliary density.
The support and curvature bounds imply
\begin{equation}
            \lambda^3\le\widetilde{\rho}/\psi\le U .
 \label{eq:init:comparison-ratio}
\end{equation}
For the lower bound, replace the last two curvature
slots by \(\lambda I\) and bound the support below
by \(\lambda\).  For the upper bound, use
\(\Lambda I\) in those slots and bound the support
above by seven.  Both replacements use monotonicity
of positive mixed discriminants.

On the upper chart within radius \(2R\), define
\begin{equation}
                A(\theta)
                   =\frac{\chi(u)\rho(\theta)}{U\psi(\theta)} .
 \label{eq:init:acceptance}
\end{equation}
This equality defines the acceptance probability.
Set it to zero outside that chart.  Loewner
domination on the chart and the support inclusion
give \(\rho\le\widetilde{\rho}\), by monotonicity
of the support and mixed-discriminant factors.  Thus the ratio
lies between zero and one.  Proposing from
\(\mu\) and accepting with \(A\) yields a
chart point with density proportional to
\(\chi Q\), by cancellation of \(\psi\) and
the chart identity.  Its conditional edge
selection therefore gives the target colorful
distribution up to the tail error \(\eta\).

The acceptance probability has a uniform
inverse-polynomial lower bound.  Indeed the
cutoff retains at least \(1-\eta\) of the
upper original mass, which is half the total
original mixed-area mass.  Also
\begin{equation}
 \int\widetilde{\rho}\,\mathrm{d}\omega
       =qV_q(\widetilde{K}_0,\ldots,\widetilde{K}_N)
       \le e^{1/4}qM_0,\qquad
 \int\widetilde{\rho}\,\mathrm{d}\omega\ge\lambda^3 Z_\psi .
 \label{eq:init:acceptance-normalizers}
\end{equation}
The equality is the mixed-area formula, the
first inequality is the padding bound, and
the second integrates the lower ratio in
\eqref{eq:init:comparison-ratio}.
Define \(a_*=\lambda^3/(8U)\); this equality chooses a rational
acceptance lower bound.  Consequently
\begin{equation}
 \mathbb{E}_\mu A
     \ge\frac{\lambda^3}{U}\frac{1-\eta}{2e^{1/4}}
     \ge a_* .
 \label{eq:init:acceptance-lower-bound}
\end{equation}
The first inequality combines the retained
mass and the two normalizer comparisons.
The second uses \(\eta=\xi/8<1/32\), where the equality
is the tail allocation and the strict inequality uses
the allowed error range, together with the definition of \(a_*\).
Let \(b_R\) be the smallest positive integer
with \(2^{b_R}\ge8/\xi\), the required binary tail threshold,
and define the
rejection cap by
\begin{equation}
                         K_R=\lceil b_R/a_*\rceil .
 \label{eq:init:rejection-cap}
\end{equation}
The equality converts the binary tail threshold into a trial
budget.  Independent
ideal proposals then all fail with
probability at most \(e^{-a_*K_R}\),
by the exponential bound on a geometric tail.
The remaining estimate is
\(e^{-a_*K_R}\le e^{-b_R}\le\xi/8\).
The first inequality uses the cap.  The second uses
the binary threshold and \(e>2\), which follows
from the first three exponential-series terms.

To control finite coordinates, we give
explicit Lipschitz bounds.  Define
\begin{equation}
 \begin{split}
 H&=1+2R,\qquad C_{\mathrm{ch}}=2H^2,\qquad
 L_w=100(1+R),\\
 L_E&=2N L_wC_{\mathrm{ch}},\qquad
 L_\rho=NL_wC_{\mathrm{ch}}+qH,\\
 L_A&=2(1+C_{\mathrm{ch}}/R+L_\rho+\zeta).
 \end{split}
 \label{eq:init:lipschitz-constants}
\end{equation}
The first equality defines the chart height bound.  The second
defines the chart Lipschitz bound.  The third defines the
logarithmic edge-weight derivative bound.  The fourth defines
the Lipschitz bound for the conditional distribution on edges.  The fifth defines
the original-density logarithmic derivative bound.  The sixth
defines the acceptance Lipschitz bound after extension by zero.
Their justifications follow.

Inside the retained chart, the last
coordinate is at least \(1/H\).
The chart derivative has norm at most
\(H^2\), and geodesic distance is at
most twice chord distance.  The upper
cap is geodesically convex.  Hence its
chart map has chord Lipschitz constant
at most \(C_{\mathrm{ch}}\).
For an edge weight, the logarithmic
PDF derivative has norm at most
\(16R+4\), by the edge and mean
bounds.  For a real number \(t\), the normal Mills-ratio
estimate
\(\phi_{\mathrm{G}}(t)/\Phi_{\mathrm{G}}(t)
 \le |t|+6\)
follows by integrating the density on
an interval of length proportional
to \(1/(1+|t|)\), or by the usual
one-dimensional integration by parts.
It bounds the logarithmic CDF
derivative by \(32R+32\).
Their sum is at most \(L_w\).

Every positive term of \(Q\) is a
product of \(N\) such weights, with
constant nonnegative determinant
factor.  Its logarithmic derivative
is therefore bounded by \(NL_w\),
and the same is true of their sum.
For the normalized edge-tuple
probabilities, subtracting the
normalizer's logarithmic derivative
costs at most a second copy of this
bound.  Summing the absolute
probability derivatives gives the
total variation Lipschitz constant
\(L_E\) after the chart change.
This argument has no factor equal
to the number of edge tuples.
The expression for \(\rho\) in
\eqref{eq:init:chart-density} gives
the additional \(qH\) term in
\(L_\rho\).

Within the cap, the ratio
\(\rho/(U\psi)\) is at most one.
The product rule for
\eqref{eq:init:acceptance}, the
cutoff slope and the two
logarithmic-density bounds therefore
bound its spherical derivative by
\(C_{\mathrm{ch}}/R+L_\rho+\zeta\).
The cutoff vanishes on the cap's
boundary, so the zero extension is
globally Lipschitz.  Converting
geodesic to chord distance gives
the stated \(L_A\).  This argument
also controls a finite endpoint
crossing the cutoff boundary.

Set the endpoint and coordinate
allowances by
\begin{equation}
 \beta=\frac{\xi}{64K_R},\qquad
 h_{\mathrm{end}}=\frac{\beta}{2(1+L_A+L_E)} .
 \label{eq:init:final-allowances}
\end{equation}
The first equality allocates errors
over the fixed number of proposals.
The second makes coordinate changes
small for both the acceptance
probability and the final edge distribution.
Use Lemma~\ref{lem:init:endpoint}
with these allowances.

\begin{figure}[tbp]
\noindent\rule{\linewidth}{0.5pt}
\textbf{Finite colorful-choice sampler.}
The input is a generic square family
from a parent whose covering sums
have ratio at most two, its fixed
block-centered rational mean, and
the error allowance \(\xi\).
\begin{enumerate}
\item \emph{Prepare a bounded domain.}
Compute the normalized rational
Gale frame and all scalar parameters
above.  Check the mean norm exactly.
Fix every operation, bit-length,
random-bit and iteration limit
before requesting any random value.
\item \emph{Obtain an auxiliary proposal.}
For each of at most \(K_R\) trials,
run a fresh finite sphere endpoint
with its stated density oracle.
An invalid endpoint terminates with
failure.
\item \emph{Use rejection sampling for the desired chart distribution.}
For a nonzero rational endpoint
representative \(w\), reject this
trial if its last coordinate is
nonpositive.  Otherwise form
\(u=w_{1:N}/w_q\); this equality defines
its exact rational chart coordinate.
Reject the trial if the squared chart
norm is at least \(4R^2\).
Otherwise evaluate \(A(w/\|w\|)\)
to additive error at most \(\beta\)
with conditional failure allowance
at most \(\beta\).  Clip the
computed probability to the unit
interval and use a fresh finite
uniform coin with mesh at most
\(\beta\).
\item \emph{Produce a finite colorful choice.}
At the first accepted chart point,
select its edge tuple by the
positive mixed-discriminant
self-reduction, then return the
complementary labels.  Give each
candidate value relative tolerance
and conditional failure allowance
\(\xi/(1000N)\), and each
categorical coin that same mesh.
\item \emph{Enforce the work bound.}
Return failure if no trial is
accepted or any declared operation,
length or randomness cap is
exceeded.
\end{enumerate}
\noindent\rule{\linewidth}{0.5pt}
\caption{A bounded sampler whose output consists only
of one colorful choice or a failure symbol.  The
Gaussian means stay fixed throughout all proposals
and value calls.}
\label{alg:init:finite-choice}
\end{figure}

All comparisons in the chart guard
are exact rational comparisons.
No original Gaussian weight is
queried outside that bounded chart.
Inside it, the original density
formula, the auxiliary density
oracle and a square-root
approximation to the cutoff compute
the acceptance probability with the
stated additive error.  Give each
positive density factor a
sufficiently small constant
multiple of \(\beta\) as its
relative allowance, and each edge
weight a further factor \(1/N\).
Their relative product errors are
controlled by multilinearity.
The cutoff needs only additive
accuracy because the remaining
ratio is at most one.  Clip the
final probability to the unit
interval; clipping cannot increase
its absolute error from the true
acceptance probability.

\begin{proof}[Proof of Theorem~\ref{thm:init:sampler}]
First consider independent exact
proposals from \(\mu\), exact
acceptance and exact edge choices.
Conditional on acceptance their
finite marginal differs from the
target by at most \(\xi/8\),
by the cutoff tail bound.
The rejection cap adds at most
\(\xi/8\) mass to failure.

Couple every finite endpoint to
an independent stationary
proposal.  Lemma~\ref{lem:init:endpoint}
costs at most \(\beta\) for
mixing and another \(\beta\)
for coordinate coupling, per
proposal.  On their successful
coupling, its coordinate error
changes \(A\) by at most
\(L_Ah_{\mathrm{end}}\le\beta/2\).
This inequality is the choice
in \eqref{eq:init:final-allowances}.
Acceptance-value failure costs
at most \(\beta\); its
successful additive error and
the uniform-coin mesh together
cost at most \(2\beta\) in
coupling the acceptance decision.
The coin is generated after
the value estimate, so it is
independent of that estimate.
These events are covered by
the conservative per-proposal
bound \(8\beta\).
A union bound over the capped
run costs at most \(\xi/8\).
No division by the acceptance
probability is used.

At the same accepted trial,
changing from the coupled
ideal chart to the computed
chart changes the ideal edge
distribution by at most
\(L_Eh_{\mathrm{end}}\le\beta\),
by the coordinate-allowance choice.
The finite positive
self-reduction adds at most
\(\xi/8\): normalization of
relative approximations
changes one categorical row
by at most twice its relative
error, and the failure and
coin budgets sum over at
most \(3N\) values and
\(N\) selections.
The total of the cutoff,
rejection-cap, full-run and
edge-selection allowances,
plus the last coordinate
coupling, is strictly below
\(\xi\).  This proves the
claim for the complete finite
output distribution, including failure.

Every loop and value request
has a predetermined cap.
The normalized frame and
mean guard make every
curvature query admissible.
Positive semidefinite
fallbacks, rational tangent
Gram corrections, positive
density clipping and bounded
chart guards remain valid
after unsuccessful estimates.
Fresh conditional oracle
guarantees therefore apply
to every actually queried
admissible input.
All intermediate rationals
have bounded encodings, as
quantified below.  This
establishes the binary-work
claim on every execution.
\end{proof}

\subsection{Explicit binary dependence}

The following accounting is intentionally conservative.
It gives an explicit polynomial bound for this sampler
component.  Let \(\Gamma\) be the total binary length
of the exact rational Gale frame and mean, enlarged
to include the original rational input if the frame
is computed inside the routine.  Let
\begin{equation}
 \ell=1+\log(N/\xi),\qquad
 \ell_\xi=1+\log(1/\xi).
 \label{eq:init:log-factors}
\end{equation}
The first equality abbreviates the dimension-and-error logarithm.
The second abbreviates the error logarithm.
The notation \(\widetilde{O}\) below suppresses only
powers of logarithms of the displayed positive
parameters.  An arbitrary rational encoding of
\(\xi\) is first read and rounded down to a dyadic
within a factor two; add its encoding length to
the bounds below.  Internally scheduled tolerances
already have short dyadic encodings.

Substitution in the explicit parameter choices gives
\begin{equation}
 \begin{array}{c|c}
 \text{parameter}&\text{upper bound}\\ \hline
 R&O(N^2\xi^{-1})\\
 \lambda^{-1}&O(N^3)\\
 \tau^{-1}&O(N^8\xi^{-2}\sqrt\ell)\\
 \zeta&O(N^{20}\xi^{-4}\ell)\\
 K_R&O(N^{25}\xi^{-4}\ell\ell_\xi)\\
 \beta^{-1}&O(N^{25}\xi^{-5}\ell\ell_\xi)\\
 h_{\mathrm{end}}^{-1}&O(N^{45}\xi^{-9}\ell^2\ell_\xi)\\
 T_S&O(N^{62}\xi^{-12}\ell^3)\\
 \epsilon_{\mathrm{den}}^{-1}
      &O(N^{149}\xi^{-29}\ell^7\ell_\xi).
 \end{array}
 \label{eq:init:parameter-growth}
\end{equation}
The first row follows from the inverse-coordinate
moment bound.  The replacement bound and padding
choice give the second.  The local derivatives
scale with \(R\) and \(R^2\), while the Gaussian
operator cutoff costs a further \(N\sqrt\ell\);
substituting them into the smoothing schedule
gives the third.  The fourth is
\(\zeta=qM/\lambda\), the definition
in \eqref{eq:init:zeta}.
The inverse acceptance bound is proportional to
\(\lambda^{-3}\tau^{-2}\), and its rejection
tail gives the fifth row.  The definition of
\(\beta\) gives the sixth.  The acceptance and
edge Lipschitz constants are dominated by
\(\zeta\), giving the seventh.  The dominant
term in the endpoint budget is of order
\(N^2\zeta^3\), which gives the eighth.
Finally, its density tolerance is proportional
to \(\beta/(T_S+1)^2\), giving the last row.

We quantify the elementary endpoint work as
well, so no unspecified arithmetic polynomial
enters the running-time bound.  Define a bit parameter by
\begin{equation}
 p_{\mathrm{end}}
   =1+\left\lceil\log_2
       \frac{q(1+\zeta)(T_S+1)}
            {\beta\min\{h_{\mathrm{end}},1\}}\right\rceil .
 \label{eq:init:endpoint-bits}
\end{equation}
The equality counts the precision needed for
all endpoint numerical parameters.  It is
\(O(\ell)\), by
\eqref{eq:init:parameter-growth}.
Denote the source's coordinate scale by
\(\lambda_c\) and choose it as a dyadic
within a factor two below
\(\min\{h_{\mathrm{end}},(1+\pi\zeta)^{-1}\}\).
This guarantees both of its required upper
bounds and a logarithm of inverse scale
of order \(p_{\mathrm{end}}\).
Let \(\xi_s\) be a sufficiently small
fixed constant times
\(\beta/(T_S+1)^2\); this defines the
local coupling budget.

For any integer \(p\) at least two,
a scalar standard Gaussian can be coupled
to a dyadic output within error \(2^{-p}\),
except with probability \(2^{-p}\), using
\(O(p)\) fair bits and \(O(p^6)\) bit
operations.  Choose positive absolute constants \(C\) and \(C'\),
with the second sufficiently larger than the first for the precision
bounds below.  To see this with explicit finite work, truncate at an integer
cutoff whose square is \(O(p)\) and
whose tails have mass at most \(2^{-2p}\).
Its density on the retained interval
is bounded below by \(2^{-Cp}\).
Couple an \(O(p)\)-bit uniform grid
to a true uniform variable and invert
the Gaussian CDF by \(O(p)\) bisections.
The CDF is evaluated to accuracy
\(2^{-C'p}\) using its integrated exponential
Taylor series with \(O(p)\) terms.
The factorial remainder bound gives
that accuracy; a common denominator
has \(O(p^2+p\log p)\) bits, so
schoolbook arithmetic costs at most
\(O(p^5)\) per CDF evaluation.
This proves the claimed scalar
bound.  The factor involving \(\pi\)
can be evaluated by Machin's
arctangent series, and rational
square roots by bisection, within
the same conservative bound.

For the sphere proposal, let \(U_{\mathrm{rad}}\) be a fresh uniform
variable on the unit interval.  Project a Gaussian vector onto the
current tangent space, normalize it, and choose radius
\(\alpha U_{\mathrm{rad}}^{1/(q-1)}\).
This formula is the source's
uniform-ball proposal before
radial rejection.  Put
\(\rho_0=U_{\mathrm{rad}}^{1/(q-1)}\); this
equality defines the normalized radius.
For a nonzero real argument \(t\), write
\(\operatorname{sinc}(t)=\sin(t)/t\),
the defining relation for nonzero \(t\), extended to value
one at zero by its entire power series.
The radial acceptance probability is
\begin{equation}
       (1-\rho_0^2)^2
                   \operatorname{sinc}(\alpha\rho_0)^{q-2}.
 \label{eq:init:radial-proposal}
\end{equation}
The expression multiplies the
quadratic radial taper by the
spherical Jacobian.
Choose a trial cap
\(J_0=O(q^2\log(1/\xi_s))\),
using the source's radial acceptance lower bound,
with failure probability
\(O(\xi_s)\).

Set \(a_0=\xi_s/[100(J_0+1)]\)
for this paragraph; it defines a
norm and uniform guard for one
proposal step.  A projected
Gaussian vector contains a
standard one-dimensional Gaussian
coordinate, so its probability
of norm at most \(3a_0\) is at
most \(3a_0\), by the scalar
density bound.  A uniform variable
has the same linear probability
bound.  Guard computed projected
norms and uniforms below \(2a_0\)
and use coordinate accuracy below
a sufficiently small constant
times
\begin{equation}
           \frac{\lambda_c\xi_s a_0^4\alpha^4}{q^6},
 \label{eq:init:endpoint-elementary-precision}
\end{equation}
where \(\lambda_c\) is the dyadic
coordinate scale just chosen.
This quantity prescribes the
elementary arithmetic tolerance.
On unguarded trials, normalization
and the scalar root have
conditioning bounded by fixed
powers of \(q,a_0^{-1},\alpha^{-1}\).
For the root this follows from
its derivative bound \(1/a_0\)
when \(U_{\mathrm{rad}}\ge a_0\),
the region retained by the uniform guard.
The displayed precision therefore
gives proposal and comparison
errors of order
\(\lambda_c\xi_s/J_0\).
The guards and Gaussian tails
cost \(O(\xi_s)\) over all
trials, by a union bound.
Their required bit precision
is \(O(p_{\mathrm{end}})\).

Square roots, sine, cosine and
sinc on these bounded intervals
are evaluated by \(O(p_{\mathrm{end}})\)
Taylor terms or bisections.
The \((q-1)\)-st root uses
dyadic bisection with exact
integer powering in each
comparison; repeated squaring
uses \(O(qp_{\mathrm{end}})\)-bit
integers.  Its cost is at
most
\(\widetilde{O}(q^2(p_{\mathrm{end}}+1)^4)\).
Current directions are stored
as dyadic vectors and normalized
implicitly.  Check their norms
against the interval from one
half to two before use; this
guard does not fail on a
successful coupling event.
The rational tangent projector
is computed exactly.
All acceptance probabilities
are clipped and compared with
fixed-bit uniform coins.

These elementary operations cost
at most
\(\widetilde{O}(q^4p_{\mathrm{end}}^{10})\)
per trial, allowing a quadratic
number of rational coordinate
operations as well as the
scalar work.  Multiplying by
the proposal and step caps
gives
\begin{equation}
 \widetilde{O}((T_S+1)q^6p_{\mathrm{end}}^{10})
 \label{eq:init:endpoint-elementary-cost}
\end{equation}
bit operations outside the
density evaluations.  Given a density answer with at most
\(B_\psi\) bits, reading it
and forming its rational ratio
adds
\(\widetilde{O}((T_S+1)(B_\psi+1)^2)\).
Declared length caps are
enforced before parsing
additional bits.

We now include the value
costs.  For this paragraph,
let \(s\) be the matrix
order and number of slots,
\(L\) their total rational
encoding length,
\(\epsilon\) the relative
error, and \(\delta\) the
failure allowance.
The positive semidefinite
mixed-discriminant primitive
proved in the counting-oracle
section has the bound
\begin{equation}
 \widetilde{O}\!\left(
     s^{36}(L+\log(1/\epsilon)+\log(s+1)+1)^4
                   \epsilon^{-2}\log(2/\delta)\right).
 \label{eq:init:psd-cost-interface}
\end{equation}
The expression is that primitive's
all-execution binary bound;
arbitrary tolerance encodings
have their separate reading
cost.

Shared dyadic coordinates
and a common denominator
for the exact frame and mean
make every estimated curvature,
projector and tangent-basis
entry have
\(\widetilde{O}(\Gamma+\ell)\)
bits.  Block sums add only
the logarithm of the sample
count, as noted above.
Thus the total matrix
description supplied to
one density-value call has
length
\(\widetilde{O}(N^3(\Gamma+\ell))\),
counting \(N\) matrices
of order \(N\).
Substitution in
\eqref{eq:init:psd-cost-interface}
gives the per-call bound
\begin{equation}
 \widetilde{O}\!\left(
           N^{346}\xi^{-58}(\Gamma+\ell)^4\right).
 \label{eq:init:one-density-value-cost}
\end{equation}
The exponent is the sum
of \(36\) from the
primitive, \(12\) from
the fourth power of the
matrix encoding length,
and \(298\) from the
inverse squared density
tolerance.  The same
primitive's declared
answer cap is at most
\(\widetilde{O}(N^9(\Gamma+\ell))\)
bits, so the preceding
endpoint answer arithmetic
is smaller.

For one body curvature
estimate, the relative
matrix tolerance is a
constant times
\(\epsilon_{\mathrm{den}}/N\).
The sample bound in
Lemma~\ref{lem:init:curvature-oracle}
therefore becomes
\(\widetilde{O}(N^{324}\xi^{-62})\).
Its factors are \(N^{16}\)
from inverse smoothing
scale squared, \(N^2\)
from the ambient entries
in the sample count,
\(N^6\) from inverse
ball radius squared,
a further \(N^2\)
from the slot accuracy,
and \(N^{298}\) from
the inverse squared
density tolerance.
Including all body slots,
all matrix entries and
their rational arithmetic
gives the per-query bound
\begin{equation}
 \widetilde{O}\!\left(
            N^{327}\xi^{-62}(\Gamma+\ell)^2\right).
 \label{eq:init:all-curvature-cost}
\end{equation}
The additional three powers
count the body slots and
the quadratic number of
entries.  The shared
denominators give the
squared encoding factor
under schoolbook arithmetic.

There are \(O(K_R(T_S+1))\)
density queries.  Multiplying
the last two bounds by
the rejection and step
budgets yields the complete
dominant cost
\begin{equation}
 \widetilde{O}\!\left(
       N^{433}\xi^{-74}(\Gamma+\ell)^4
       +N^{414}\xi^{-78}(\Gamma+\ell)^2\right).
 \label{eq:init:complete-bit-cost}
\end{equation}
The multiplier contributes
\(N^{87}\xi^{-16}\),
by \eqref{eq:init:parameter-growth}.
Elementary endpoint work,
including reading its
density answers, is at
most
\(\widetilde{O}(N^{105}\xi^{-16}(\Gamma+\ell)^2)\),
by \eqref{eq:init:endpoint-elementary-cost}
and the answer cap, and
is contained in the
displayed total.

Original chart-density
values have entry
length
\(\widetilde{O}(\Gamma+R^2+\ell)\).
Giving their mixed
discriminants tolerance
proportional to \(\beta\)
and their weights an
additional factor \(1/N\)
therefore costs in total
at most
\begin{equation}
 \widetilde{O}\!\left(
       N^{123}\xi^{-14}(\Gamma+R^2+\ell)^4\right).
 \label{eq:init:original-density-cost}
\end{equation}
This follows from the
same value primitive,
the inverse squared
acceptance tolerance,
and the \(K_R\)
trial cap.  Expanding
the fourth power and
using the chart-radius
bound shows that this
is smaller than
\eqref{eq:init:complete-bit-cost}.
The final \(3N\)
edge-value queries,
scalar Gaussian values,
finite coins and exact
guards have smaller
cost as well.
For the scalar values, forming one exact linear argument uses at most
\(N\) rational products and additions with a shared denominator.
Its work, including initial division and rounding, is
\(\widetilde{O}(N(\Gamma+\ell)^2)\).
There are at most \(O(N(K_R+1))\) distinct edge weights: compute the
three weights per color once at each retained trial point, and reuse
them throughout the final conditional edge selection.  Set their
relative tolerance to a sufficiently small constant times
\(\beta/N\).  The final edge-selection tolerance can be met by this
same, smaller allowance.  The inverse tolerance and the retained
precision have only logarithmic effects in
\eqref{eq:init:scalar-gaussian-cost}.  Consequently the complete
scalar and argument-formation work is
\begin{equation}
 \widetilde{O}\!\left(
       N^{50}\xi^{-16}
       +N^{27}\xi^{-4}(\Gamma+\ell)^2\right).
 \label{eq:init:all-scalar-gaussian-cost}
\end{equation}
For the first summand, the number of weights contributes
\(N^{26}\xi^{-4}\), while the twelfth power of the chart radius
contributes \(N^{24}\xi^{-12}\).
For the second summand, the same weight count multiplies the
\(N\) rational products per argument and their squared operand
length.  These substitutions use
\eqref{eq:init:parameter-growth}; only logarithmic factors are
suppressed.  Both summands are bounded by the first summand of
\eqref{eq:init:complete-bit-cost}, since the dimension is at least
two, the failure allowance is below one quarter, and
\(\Gamma+\ell\) is at least one.  The replacement leaves the
constant-error initializer bound unchanged.

In the outer search,
\(\xi\) is a fixed
absolute constant.
Under that convention
the complete finite
sampler costs
\begin{equation}
                 \widetilde{O}(N^{433}(\Gamma+1)^4)
 \label{eq:init:constant-error-cost}
\end{equation}
bit operations on every
execution.  This is
\eqref{eq:init:complete-bit-cost}
with constant error;
the second term is
then smaller.  Every
random-bit, operation
and output-length cap
is fixed from the
input before the
corresponding random
routine starts.

\section{Elementary finite Gaussian arithmetic}
\label{sec:gaussian-arithmetic}

The Gaussian factors used above can be evaluated at relative
accuracy even when their values are exponentially small.  We
give the finite procedure so that this fact supplies neither
an exact-real oracle nor a hidden inverse-probability cost.
Let \(\phi_{\mathrm{G}}\) and \(\Phi_{\mathrm{G}}\) denote the standard
normal density and distribution function, respectively.

\begin{lemma}[Relative Gaussian values]\label{lem:gaussian-values}
Let \(x\) be a rational number with absolute value at most
a supplied rational bound \(A\), where \(A\) is at least one.
Let the rational relative tolerance \(\epsilon\) be strictly between
zero and one half.  Let \(B\) be the total binary encoding length
of \(x\), \(A\), and \(\epsilon\).  Positive rational relative
\(\epsilon\) approximations to both Gaussian functions can
be computed deterministically with bit cost
\begin{equation}
 \widetilde{O}\!\left(
   (B+1)^2+(A^2+\log(1/\epsilon)+1)^6\right).
 \label{eq:gaussian-elementary-cost}
\end{equation}
The bound follows from argument rounding and exact Taylor
evaluation as proved below.  The tilde suppresses only
logarithmic factors.  In particular no inverse density or
inverse tail probability appears in the cost.
\end{lemma}

\begin{proof}
First read the inputs and round the tolerance down to a dyadic
within a factor of two.  The logarithmic derivatives of the
density and distribution function on the relevant interval
are bounded by \(A+7\).  For the density this is its defining
derivative.  For the distribution function at a negative
argument of magnitude at least one, integration by parts
gives the lower Mills bound and hence a logarithmic derivative
at most that magnitude plus its reciprocal.  At magnitude
one the same lower Mills bound is half the density there.
On the interval from negative one to zero, bound the numerator
by the density at zero and the denominator by that lower
tail bound.  The resulting ratio is at most twice the square
root of the base of the natural logarithm, which is less
than four.  Positive arguments
have distribution value at least one half and give a smaller
bound.  These elementary estimates prove the claimed uniform
bound, including an extra unit for rounding the argument.

Round the input argument to a dyadic with absolute error at
most \(\epsilon/[100(A+7)]\).  The mean-value theorem applied
to the logarithms of the two positive functions makes this
rounding consume less than one fiftieth of the relative
budget.  The initial division and rounding cost
\(\widetilde{O}((B+1)^2)\); subsequent arithmetic uses this
short argument rather than the original denominator.

For any argument of magnitude at most \(A+1\), both positive
values have a lower bound of the form
\begin{equation}
                \min\{\phi_{\mathrm{G}}(x),\Phi_{\mathrm{G}}(x)\}
                    \ge 2^{-8(A+2)^2}.
 \label{eq:gaussian-positive-lower}
\end{equation}
The density bound follows from its exponential formula.
For the lower tail, integrate the density over an interval
of length the reciprocal of the magnitude plus one, starting
at the magnitude.  Throughout that interval the density is
at least its value one unit farther from zero.  The bounds
on the exponential and its normalizing constant then imply
the displayed conservative power of two.  Thus additive
accuracy with a number of bits of order
\(A^2+\log(1/\epsilon)+1\) suffices for relative accuracy.

Let \(a\) be the nonnegative magnitude of the rounded
argument.  Let \(t\) range over the real interval from zero to
\(a\).  The integrated exponential series is
\begin{equation}
 \int_0^a e^{-t^2/2}\,\mathrm{d}t
    =\sum_{j=0}^{\infty}
          \frac{(-1)^j a^{2j+1}}{2^j j!(2j+1)} .
 \label{eq:gaussian-integrated-series}
\end{equation}
The equality integrates the uniformly convergent Taylor
series on this bounded interval; the summation starts at
zero to include its constant exponential term.  For a nonnegative
integer \(k\), truncation after degree \(k\) has absolute error at most
\begin{equation}
       \frac{a(a^2/2)^{k+1}}{(k+1)!}.
 \label{eq:gaussian-series-remainder}
\end{equation}
Taylor's remainder for the negative exponential bounds
the integrand error by \((a^2/2)^{k+1}/(k+1)!\);
integrating over an interval of length \(a\) gives this
expression.  A number of terms of order the square of
the argument plus the desired precision in bits makes
the remainder sufficiently small, by the factorial bound.
Compute the rational finite sum exactly on one common
denominator.  This permits the cancellation in a small
left tail without a loss of precision.

The CDF is one half plus or minus this integral divided
by the square root of \(2\pi\), with the sign determined
by the argument.  The density is the corresponding
normalized exponential.  Evaluate the latter using a
positive exponential Taylor sum followed by a reciprocal,
or use the same absolute-error allocation.  The identity
\begin{equation}
            \pi=4\bigl(\arctan(1/2)+\arctan(1/3)\bigr)
 \label{eq:gaussian-pi-series}
\end{equation}
follows from the tangent addition formula, with both
angles in the first quadrant and sum less than a right
angle.  The two arctangent series converge geometrically,
and rational bisection supplies the square root.

Write \(p\) for a bit budget of order
\(A^2+\log(1/\epsilon)+1\).  All these series use
\(O(p)\) terms, and their common
denominators have at most
\(\widetilde{O}(p^2)\) bits: clear the dyadic argument
powers, the factorials and the odd integer factors once.
Schoolbook arithmetic and \(O(p)\) evaluations or
bisections are bounded by \(\widetilde{O}(p^6)\).
Allocating fixed small fractions of the positive
lower bound times \(\epsilon\) to the finite sums
and normalizing constants proves the relative claim.
The approximations remain positive, by that same
lower bound.  Their numerators and denominators have
polynomial length in the displayed bit budget.
\end{proof}

The initializer first computes its scalar Gaussian
arguments from the rational frame and mean, then applies
the initial short dyadic rounding in this lemma.  The
relative error of a product of its PDF and CDF factors
is controlled by giving each factor its allocated
tolerance.  This separates the input's possibly long
rational encoding from the short Taylor arithmetic,
as required by the explicit resource analysis.

\section{Positive Gaussian integrals by convex volume}
\label{sec:local:gaussian-volume}

The transition probabilities use positive Gaussian facet
integrals.  This section reduces each such integral to
the volume of an explicitly presented convex body.
The same construction evaluates the coordinate-strip
integrals used to define the source mass.  Every
linear or quadratic constraint, inner ball and outer
ball is supplied over the rationals.  The rational
rounding and finite volume theorem in the adjacent
section then gives a bounded binary implementation.

\subsection{A proper Gaussian-strip interface}

Let \(N\) be a positive integer and put \(M=N+1\),
the dimension of the integration variable.  Let
\(\mathcal{D}\) be a rational matrix with \(N\)
rows and \(M\) columns, let \(\ell\) be a rational
vector of length \(M\), and let \(H\) be a
rational positive definite matrix of order \(N\).
Define the augmented matrix \(B_{\mathrm{aug}}\) by the following
formula, and assume that it is nonsingular:
\begin{equation}
             B_{\mathrm{aug}}=
                  \begin{pmatrix}\mathcal{D}\\ \ell^{\top}\end{pmatrix}
             \quad\text{is nonsingular}.
 \label{eq:local:proper-matrix}
\end{equation}
The equality defines the augmentation; nonsingularity
is the properness assumption that controls the
unbounded directions of the integration domain.
Let \(x\) denote the integration variable in \(M\)-dimensional
Euclidean space.  Let \(\mathcal{C}\) be a rational convex
polyhedron contained in the strip from zero to one for the
coordinate \(\ell^{\top}x\).  Define the quadratic form
and target integral by
\begin{equation}
 q(x)=\tfrac12(\mathcal{D} x)^{\top}H(\mathcal{D} x),
 \qquad
                    I=\int_{\mathcal{C}}e^{-q(x)}\,\mathrm{d}x .
 \label{eq:local:target-integral}
\end{equation}
The first equality defines a nonnegative quadratic
form and the second defines the unnormalized
Gaussian integral.

The remaining input is a rational center \(c\) and a positive
rational radius \(r\).  Write \(B_M(c,r)\) for their Euclidean
ball, and require
\begin{equation}
 B_M(c,r)\subseteq\mathcal{C},\qquad
 q(x)\le1\quad\text{for every }x\in B_M(c,r).
 \label{eq:local:inner-input}
\end{equation}
The inclusion is the supplied interior-ball promise.  The
inequality is the supplied quadratic bound throughout that ball.
Both local applications below provide these
data explicitly.

\begin{theorem}[Finite relative Gaussian-strip values]
\label{thm:local:strip-values}
For the preceding rational data, a relative
tolerance \(\epsilon\) and failure allowance
\(\delta\), both strictly between zero and one
half, the integral \(I\) admits a relative
\(\epsilon\) approximation except with
probability at most \(\delta\).  The algorithm
has a fixed binary-work bound polynomial in
the explicit input encoding length, \(N\),
\(\epsilon^{-1}\), and \(\log(1/\delta)\).
It uses the finite quadratic-body volume
algorithm on a body of explicitly bounded
dimension.  In particular the numerical
aspect ratio of the initial body need not
be polynomial.
\end{theorem}

\begin{proof}
First obtain a positive rational lower
bound for the integral.  The cube centered
at \(c\) with side length \(2r/M\) lies
in the supplied ball.  On that cube the
integrand is at least \(e^{-1}>1/4\),
by the exponential-series bound on this numerical constant.
Let \(L\) be one quarter of the volume of this cube.
Consequently
\begin{equation}
             I\ge L,\qquad
             L=\tfrac14(2r/M)^M>0 .
 \label{eq:local:integral-lower-bound}
\end{equation}
The inequality integrates over the cube.
The equality defines its conservative
weighted volume, and positivity follows
from the positive radius.

Next truncate only the Gaussian quadratic
form.  Use the invertible change of
variables \((y,t)=B_{\mathrm{aug}}x\), which
defines the physical coordinates and the
bounded strip coordinate.  Let \(\chi_N^2\) denote the sum
of squares of \(N\) independent standard Gaussians.  For a
positive threshold \(A\), the strip inclusion gives
\begin{equation}
 \begin{split}
 \int_{\mathcal{C}\cap\{q>A\}}e^{-q(x)}\,\mathrm{d}x
 &\le|\det B_{\mathrm{aug}}|^{-1}(\det H)^{-1/2}
       (2\pi)^{N/2}\Pr\{\chi_N^2>2A\}\\
 &\le|\det B_{\mathrm{aug}}|^{-1}(\det H)^{-1/2}
                         (4\pi)^{N/2}e^{-A/2}.
 \end{split}
 \label{eq:local:gaussian-tail}
\end{equation}
The first inequality inside an integration domain selects the
truncated quadratic tail.  The first integral bound integrates
over the entire physical Gaussian domain and the unit strip,
with both change-of-variable determinants shown explicitly.
The inequality in the probability event expresses the same
tail in standard Gaussian coordinates.  The second integral
bound applies Markov's inequality to the exponential of the
chi-squared variable at parameter one quarter, using
\(\mathbb{E} e^{\chi_N^2/4}=2^{N/2}\);
this equality follows by multiplying the
one-dimensional Gaussian integrals.

Choose a positive rational power of two
\(C_0\) bounding the last prefactor.
It has polynomial encoding length and
can be computed using only rational
determinants and integer comparisons.
For example, let \(d_B\) and \(d_H\) be positive integer
denominators of \(|\det B_{\mathrm{aug}}|\) and \(\det H\).
Then \(d_Bd_H4^N\) is a valid upper
bound: a nonzero integer numerator has
magnitude at least one, and \(\pi<4\),
because the unit disk is strictly contained in a square of area four.
Rounding that bound up to a power of
two gives the stated choice.
The same change of variables without
a tail restriction also proves
\(I\le C_0\), by integrating over the entire physical
Gaussian domain and the unit strip.  Together with
\eqref{eq:local:integral-lower-bound},
this supplies explicit positive
rational lower and upper bounds
for every requested value.

Let \(b\) be the smallest positive
integer satisfying
\(2^b\ge8C_0/(\epsilon L)\), the prescribed binary tail
threshold, and set
\begin{equation}
                         A=2(b+1).
 \label{eq:local:truncation-threshold}
\end{equation}
The equality chooses an integer truncation threshold using
binary lengths and rational comparisons.
It is at least two, and
\begin{equation}
                  C_0e^{-A/2}\le\epsilon L/8 .
 \label{eq:local:tail-budget}
\end{equation}
This inequality follows from
\(e^{-(b+1)}\le2^{-b}\), because the exponential base exceeds
two and the integer is positive, and the
choice of \(b\).
The threshold is of order
\(1+|\log L|+|\log C_0|+\log(1/\epsilon)\),
by the binary threshold definition.
Thus it is numerically polynomial in
the input encoding length and inverse
tolerance.

Choose the positive integer \(k\) by
\begin{equation}
 k=\left\lceil\max\{2A,8A^2/\epsilon\}\right\rceil.
 \label{eq:local:auxiliary-dimension}
\end{equation}
This equality defines the auxiliary dimension parameter.
For an auxiliary vector \(z\) in \(\mathbb{R}^{2k}\), define
the body \(\mathcal{K}\) in \(M+2k\) dimensions by
\begin{equation}
 \mathcal{K}
   =\{(x,z):x\in\mathcal{C},\ q(x)\le A,\
                       \|z\|^2+q(x)/k\le1\}.
 \label{eq:local:volume-lift}
\end{equation}
The equality defines the lifted body.  The first inequality
truncates the quadratic form.  The second bounds each auxiliary
fiber by its quadratic ball constraint.
Together with the linear constraints
of \(\mathcal{C}\), they make
\(\mathcal{K}\) convex.
Let \(v_{2k}=\pi^k/k!\), the unit-ball volume
obtained by the Gaussian polar-coordinate integral
in the auxiliary dimension.  Integrating its ball
fibers gives the exact identity
\begin{equation}
 \frac{\operatorname{Vol}_{M+2k}(\mathcal{K})}{v_{2k}}
       =\int_{\mathcal{C}\cap\{q\le A\}}
                                  (1-q(x)/k)^k\,\mathrm{d}x .
 \label{eq:local:fiber-volume}
\end{equation}
The equality uses volume scaling in dimension \(2k\), applied
to the fiber radius \(\sqrt{1-q(x)/k}\).  The inequality
inside the integration domain retains the prescribed truncated
quadratic region.  All such radii are real by the
choice of \(k\) and the truncation.

For \(u\) between zero and one half,
integration of the derivative of
\(\log(1-u)\) gives
\(-u-u^2\le\log(1-u)\le-u\),
where the lower bound integrates the derivative lower bound
minus one minus twice the argument, and the upper bound
integrates the derivative upper bound minus one.
Substituting \(u=q(x)/k\), the normalized quadratic
value, gives
\begin{equation}
 e^{-q(x)-A^2/k}
       \le (1-q(x)/k)^k\le e^{-q(x)}
       \quad\text{when }q(x)\le A .
 \label{eq:local:positive-kernel}
\end{equation}
The lower bound replaces \(q(x)^2\)
by \(A^2\); the upper bound is the
other logarithmic inequality.
The domain condition ensures
\(q(x)/k\le1/2\), by the chosen
auxiliary dimension.
Combining the integral lower bound,
tail budget and kernel comparison
therefore yields
\begin{equation}
 (1-\epsilon/4)I
   \le\frac{\operatorname{Vol}_{M+2k}(\mathcal{K})}{v_{2k}}
   \le I .
 \label{eq:local:relative-volume-comparison}
\end{equation}
The tail loses at most \(\epsilon I/8\),
because \(I\) is at least \(L\).
The retained kernel loses at most a
further \(\epsilon/8\) fraction,
because \(A^2/k\le\epsilon/8\), by the chosen auxiliary
dimension.  For a nonnegative real \(s\), we have
\(e^{-s}\ge1-s\), by convexity of the exponential.
Their two factors have product at least \(1-\epsilon/4\),
which proves the first comparison.  The second comparison
follows from pointwise upper kernel domination and containment
of the truncated domain in the original domain.

We now verify the complete volume
interface.  Membership in
\(\mathcal{K}\) is decided by its
explicit rational linear and
quadratic inequalities.
The ball centered at \((c,0)\)
with radius \(\min\{r,1/2\}\)
lies inside \(\mathcal{K}\).
Indeed its \(x\)-projection lies
in the supplied ball, so
\(q(x)\le1<A\), where the first inequality is the supplied
quadratic promise and the second is the chosen integer
truncation threshold.  Also
\(\|z\|^2+q(x)/k\le1/4+1/4<1\), where the first bound
uses the half-unit radius and the auxiliary dimension at least
four, and the strict bound compares one half with one.
These facts give a full-dimensional
positive-volume inner ball.

For the outer ball, the quadratic
and strip constraints imply
\begin{equation}
 \|\mathcal{D} x\|
       \le\sqrt{2A\|H^{-1}\|_{\mathrm{op}}},\qquad
 \|x\|
       \le\|B_{\mathrm{aug}}^{-1}\|_{\mathrm{op}}
             \bigl(\sqrt{2A\|H^{-1}\|_{\mathrm{op}}}+1\bigr),
 \qquad \|z\|\le1 .
 \label{eq:local:outer-estimates}
\end{equation}
The first inequality uses the
smallest eigenvalue of \(H\).
The second applies the inverse
augmentation to the physical
and strip coordinates, whose
second coordinate has magnitude
at most one.  The last follows
from the auxiliary quadratic
constraint and nonnegativity
of \(q\).
Choose rational upper bounds
\(M_x\) and \(C_c\) for the
middle right-hand side and
\(\|c\|\), respectively.
Define a concentric outer-ball radius \(R_{\mathrm{out}}\) by
\begin{equation}
                          R_{\mathrm{out}}=M_x+C_c+1
 \label{eq:local:outer-radius}
\end{equation}
The concentric ball of this radius contains \(\mathcal{K}\), by
the triangle inequality.
The equality defines this
radius.  Rational matrix
inverse bounds and rounded-up
square roots compute both
radii with polynomial
encoding length.

All defining inequalities
are affine or concave
quadratic slacks.  The
finite quadratic-body
volume theorem therefore
applies with these exact
rational presentations
and concentric balls.
Ask it for a relative
\(\epsilon/32\) volume
estimate with failure
allowance \(\delta\).
Evaluate \(v_{2k}\)
deterministically to
relative \(\epsilon/32\).
For example, approximate
\(\pi\) to relative
\(\epsilon/(100k)\),
raise it by exact rational
arithmetic, and divide
by the exact integer
\(k!\).  Its numerator
and denominator lengths
are polynomial in \(k\)
and the required bit
precision.  The quotient
of these estimates and
\eqref{eq:local:relative-volume-comparison}
give the asserted relative
\(\epsilon\) integral
estimate; the unused
constant-factor error
margin also permits a
Gaussian prefactor below.
Every loop, random-bit
budget and output length
is bounded by the invoked
finite volume interface
and elementary rational
arithmetic.  This proves
the theorem.
\end{proof}

\subsection{Source strips and facet integrals}

We apply the interface to the
data of the flow section.
Recall its common positive
cap \(a\), omitted covariance
\(G_i\), selected rectangular
matrix \(D_\sigma\), and
signed cofactor \(c_i\).
For the source strip of distinguished color \(i\), let \(e_i\)
denote the corresponding standard coordinate vector in
\(M\)-dimensional space.  Choose
\begin{equation}
 \mathcal{D}=D_\sigma,\qquad
 H=G_i^{-1},\qquad
 \ell=e_i/a,\qquad
 \mathcal{C}=\{x\ge0:x_i\le a\}.
 \label{eq:local:source-data}
\end{equation}
The first equality specifies the interface matrix.  The second
specifies its precision matrix.  The third specifies its strip
coordinate.  The fourth defines its polyhedron.  The
nonnegativity condition keeps all coordinates nonnegative;
the remaining inequality imposes the distinguished-coordinate cap.  The
augmentation is nonsingular
because its determinant is
the nonzero omitted
determinant divided by
the cap.

Here is an explicit interior
ball.  Let \(U\) be the
smallest power of two at
least one and at least the absolute
value of every entry of
\(D_\sigma^{\top}G_i^{-1}D_\sigma\).
Define a positive rational
center scale and its ball by
\begin{equation}
 \delta_0=
       \min\{a/4,\ 1/[2M(U+1)]\},\qquad
 c=\delta_0\mathbf1,\qquad r=\delta_0/2 .
 \label{eq:local:source-ball}
\end{equation}
The first equality specifies a sufficient center scale.  The
second defines the center.  The third defines the radius.
Every coordinate in this
ball is between
\(\delta_0/2\) and
\(3\delta_0/2\), so
the nonnegative-coordinate
and cap inequalities are
strict.  Moreover
\begin{equation}
 q(x)\le\tfrac98 U M^2\delta_0^2
             \le\frac{9U}{32(U+1)^2}<1 .
 \label{eq:local:source-quadratic}
\end{equation}
The first inequality bounds
the quadratic form by the
entry bound times the square
of the coordinate sum.
The second substitutes the
center scale, and the last
holds for \(U\ge1\), as required by its definition.
Thus the supplied ball
satisfies the full strip
interface.

For a facet omitting
color \(j\), let \(A\)
be its nonsingular selected
square and let \(i\ne j\),
which requires the distinguished color to be retained,
be the distinguished
retained color.  Write the
integration variable as
\(x=(s,u)\), separating the facet and strip coordinates, with \(s\)
in \(N\)-dimensional space and \(u\) scalar.  Write \(s_i\)
for the retained coordinate of color \(i\).  Use
\begin{equation}
 \begin{split}
 \mathcal{D}&=(A,0),\qquad H=G_i^{-1},
       \qquad \ell=(0,\ldots,0,1),\\
 \mathcal{C}&=\{(s,u):s\ge0,\ 0\le u\le1,\ au\le s_i\}.
 \end{split}
 \label{eq:local:facet-data}
\end{equation}
The first equality defines the augmented facet matrix.  The
second chooses its precision matrix.  The third defines the
strip coordinate.  The fourth defines the polyhedron.  Its
first inequality requires nonnegative facet coordinates.
Its next inequality is the strip lower endpoint; the following
inequality is the strip upper endpoint.  The last inequality
encodes the minimum in the facet integral.
The augmentation is block
diagonal with blocks \(A\)
and one, hence is
nonsingular.
Integration over \(u\)
gives exactly
\begin{equation}
 I=\int_{s\ge0}\min\{s_i/a,1\}
                      e^{-(As)^{\top}G_i^{-1}(As)/2}\,\mathrm{d}s .
 \label{eq:local:facet-lift-identity}
\end{equation}
The equality uses the length of the allowed interval in the
auxiliary strip coordinate.  The integration-domain inequality
retains the nonnegative facet coordinates.

Let \(U\) be the smallest
power of two at least one and bounding
all absolute entries of
\(A^{\top}G_i^{-1}A\).
Define a positive center scale \(\delta_0\), center \(c\), and
radius \(r\) for a strict interior ball by
\begin{equation}
 \begin{split}
 \delta_0&=
       \min\{a/4,\ 1/4,\ 1/[2N(U+1)]\},\\
 c&=(\delta_0\mathbf1,\delta_0/(2a)),\qquad
 r=\delta_0/[4(1+a)] .
 \end{split}
 \label{eq:local:facet-ball}
\end{equation}
The first equality chooses a positive rational center scale.
The second defines the center.  The third defines the radius.
Every retained \(s\)
coordinate in the ball
is positive.  The
strip coordinate stays
positive because
\(r<\delta_0/(4a)\), by the chosen radius and the
positive cap,
and stays below one
because its center is
at most one eighth and
the radius at most
one sixteenth.
The slack \(s_i-au\)
equals \(\delta_0/2\)
at the center and
changes by at most
\((1+a)r=\delta_0/4\), by that radius definition.
These inequalities prove
all linear constraints
strict throughout the
ball.
Each \(s\) coordinate
has magnitude at most
\(3\delta_0/2\), so
the same quadratic
calculation as in
\eqref{eq:local:source-quadratic},
with \(N\) in place
of \(M\), gives
\(q(x)<1\) throughout
this ball, by the entry bound and center scale.  No further
unspecified shrinkage
of the radius is needed.

\subsection{Exact prefactors and finite transition rows}

Define the positive Gaussian
normalization for distinguished
color \(i\) by
\begin{equation}
       \gamma_i=(2\pi)^{-N/2}(\det G_i)^{-1/2}.
 \label{eq:local:gaussian-prefactor}
\end{equation}
The equality is the
normalization of the
centered Gaussian with
covariance \(G_i\).
Let \(I_{\mathrm{strip}}\)
and \(I_{\mathrm{facet}}\)
denote the two unnormalized
integrals just constructed.
Their values enter the
flow with the exact
relations
\begin{equation}
 \mu_{\sigma,i}=\frac{c_i^2}{a}\gamma_i I_{\mathrm{strip}},
 \qquad
 I_{ij}(A)=\gamma_i I_{\mathrm{facet}}.
 \label{eq:local:flow-prefactors}
\end{equation}
The first equality
substitutes the normalized
Gaussian into the source
strip.  The second
substitutes it into the
facet integral for distinguished color \(i\).
For the routing coefficients
\(b_q,b_t,S_+\) defined
in the flow section, a
positive routing
term is consequently
\begin{equation}
        \frac{(b_q)_+(-b_t)_+}{S_+}\,
                          \gamma_i I_{\mathrm{facet}}.
 \label{eq:local:routing-prefactor}
\end{equation}
This expression substitutes
the second relation of
\eqref{eq:local:flow-prefactors}
into the routing formula.
The term is used only
when \(S_+\) is positive;
otherwise the exact routing
rule returns zero.
All cofactor and cap
factors are rational and
computed exactly.

Positive rational square
roots and powers of
\(2\pi\) admit deterministic
relative approximations
with polynomial binary
work.  To control a power,
give its base a relative
tolerance divided by its
exponent.  Thus the
Gaussian prefactor receives
one thirty-second of the
local relative-error tolerance.
The volume and unit-ball
approximations use the same
fraction, as specified above.
The kernel and truncation
errors use the separate
quarter-tolerance allowance.
Every retained local
integral is strictly
positive by its explicit
interior ball; a zero
routing factor is
recognized exactly from
the cofactors.

For a final requested relative tolerance \(\varepsilon\)
strictly between zero and one half, run
the value approximation with
tolerance \(\varepsilon/2\).
Clip its output to the proved
positive rational lower and
upper bounds before using it.
Clipping to an interval
containing the true value
cannot increase its relative
error.  Let \(L_{\mathrm{row}}\)
be the minimum of the
positive rational lower
bounds used in clipping
the values needed in
the current row.  Thus
every clipped output is
at least this minimum,
even after an inaccurate
value estimate.  Then
round the clipped outputs
on one dyadic grid with
mesh at most
\(\varepsilon L_{\mathrm{row}}/4\).
The additional absolute error
is at most one quarter of
the requested relative error
for each value.  The outputs
stay strictly positive,
because the mesh is less
than half their clipped
lower bound.  Their common
denominator has polynomial
encoding length.  The
Gaussian prefactor may
first be enclosed between
rational powers of two
to obtain the corresponding
normalized lower and
upper bounds.  Malformed
or overlong outputs are
rejected before they are
parsed beyond the declared
length cap.

A transition row sums
positive terms from the
distinguished colors.
If each nonzero term
has relative error at
most \(\varepsilon\),
so does every positive
sum.  Normalizing the
row changes its distribution in
total variation by at
most
\(\varepsilon/(1-\varepsilon)\),
by subtracting the
normalized error in the
row total; for
\(\varepsilon\le1/2\), the stated tolerance range,
this is at most
\(2\varepsilon\).
Conditional failure
allowances and finite
categorical-coin errors
are allocated over the
predetermined call and
jump caps.  The exact
genericity of every
facet and augmentation
is unaffected by a
failed numerical estimate.
Consequently all actually
queried bodies satisfy
the rational volume
interface, and all
executions retain the
declared operation and
output-length bounds.

The source strip has
at most \(N+4\)
linear and quadratic
slacks after the
volume lift.  The
facet has at most
\(N+5\): its retained
nonnegative coordinates,
two strip bounds,
one cap inequality,
and the two quadratic
constraints.  These
counts and the dimension
\(N+1+2k\) are the
parameters substituted
in the adjacent explicit
quadratic-volume resource
bound.

\subsection{Explicit rounding and binary volume for the local bodies}
\label{sec:quadratic-body-volume-cost}

We first round the rational quadratic bodies used by the local
Gaussian value procedure.  The rounding is elementary and
deterministic.  The resulting ordinary-volume call has polynomial
numerical aspect ratio, so the precision factors in
Lov\'asz--Vempala's theorem are logarithmic in the displayed
parameters.  This separates the input bit size from the numerical
aspect ratio.

\paragraph{Quadratic-body interface.}
Let \(D\) and \(m\) be positive integers.  For each of the \(m\)
constraints, let \(a_i\) be a rational scalar, \(b_i\) a rational
vector in \(\mathbb{R}^D\), and \(Q_i\) a rational symmetric
positive semidefinite matrix of order \(D\).  The constraint index
\(i\) runs through these \(m\) constraints.  For a point \(x\)
of \(\mathbb{R}^D\), define its constraint slacks below.  Let \(K\)
be the bounded, full-dimensional set specified by
\begin{equation}
 f_i(x)=a_i+b_i^{\top}x-x^{\top}Q_ix\ge0.
 \label{eq:QV1}
\end{equation}
The equality defines the concave quadratic slack.  The inequality
requires its nonnegativity at the points of \(K\).  Discard
identically zero constraints and relabel the remaining constraints,
using \(m\) for their number.  Write \(B_D\) for the unit
Euclidean ball and \(B(c_0,r)\) for the ball with center \(c_0\)
and radius \(r\).  The input includes a rational center \(c_0\)
and positive rational radii \(r,R\), ordered with \(r\) no larger
than \(R\), for which
\[
              B(c_0,r)\subseteq K\subseteq B(c_0,R).
\]
The first containment is the supplied interior-ball promise; the
second is the supplied exterior-ball promise.  Let \(B\) be the
total binary length of the dense coefficient presentation, center,
radii, and dimension parameters, increased to at least one.
The aspect ratio may be arbitrarily large.  Let \(\epsilon\) and
\(\delta\) be rational allowances for relative volume error and
failure, each strictly between zero and one half.

Translate \(c_0\) to zero and divide each remaining slack by its
value there.  A nonnegative concave quadratic that vanishes at an
interior point is identically zero, so these divisors are positive.
After this change, \(f_i(0)=1\), by the normalization just
performed.  The new coefficients have \(O(B)\) bits each.
Let \(S\) be the least integral power of two at least the square
of \(1+R/r\), and let \(b_S\) be its binary exponent.  Then
\begin{equation}
 (1+R/r)^2\le S\le2(1+R/r)^2,
 \qquad b_S=\lceil\log_2 S\rceil=O(B).
 \label{eq:QV2}
\end{equation}
The first inequality is the choice of the power of two.  The second
uses the minimality of that power.  The next equality expresses its
integer exponent by a ceiling.  The last estimate follows from
the binary lengths of the two rational radii.
For a point \(x\) in \(K\),
\[
                         0\le f_i(x)\le S.
\]
The lower bound is the defining slack constraint.  For the upper
bound, restrict the normalized slack to the line through zero and
\(x\).  It is constant, affine, or a concave quadratic with one
root in each direction.  Every finite root is at distance at least
\(r\), by the interior ball.  In its factorization into one or two
linear factors, each factor has absolute value at most \(1+R/r\).
\eqref{eq:QV2} bounds their product.

\paragraph{A finite rational Newton center.}
For an interior point \(x\), introduce the logarithmic barrier
\(F\), its gradient \(g\), its Hessian \(H\), and the
nonnegative inverse-Hessian norm of the gradient \(\lambda_x\) by
\begin{equation}
 F(x)=-\sum_i\log f_i(x),\quad
 g=\nabla F(x),\quad H=\nabla^2F(x),\quad
 \lambda_x^2=g^{\top}H^{-1}g.
 \label{eq:QV3}
\end{equation}
The first equality defines the barrier.  The second defines its
gradient.  The third defines its Hessian.  The fourth defines the
squared inverse-Hessian norm of the gradient.  These derivatives are rational and do not
require evaluating logarithms.  The inverse exists: for every unit
direction, a line from an interior point reaches the boundary within
length \(2R\).  A vanishing slack contributes the reciprocal square
of this root distance to its second logarithmic derivative.  Let \(I\) denote the identity matrix of order \(D\).  Thus
\[
                         H\succeq(4R^2)^{-1}I.
\]
This matrix inequality follows by applying that directional lower
bound to every unit vector.

Define the rational vectors \(c_i\) and positive semidefinite
matrices \(A_i\) by
\[
              c_i=-\nabla f_i/f_i,\qquad A_i=Q_i/f_i.
\]
The first equality defines the gradient of the negative logarithm
of one slack.  The second defines its normalized quadratic matrix;
the positive divisor preserves positive semidefiniteness.  Then
\begin{equation}
 g=\sum_i c_i,\qquad
 H=\sum_i(c_ic_i^{\top}+2A_i),\qquad
 \lambda_x\le\sqrt m.
 \label{eq:QV4}
\end{equation}
The first equality differentiates the sum defining the barrier.
The second differentiates each normalized slack gradient.
The inequality follows from Cauchy--Schwarz: the square of the
sum of the \(m\) directional terms is at most \(m\) times
their squared sum, which is bounded by the Hessian quadratic
form.  Duality in that norm gives the displayed bound on \(\lambda_x\).

While \(\lambda_x\) exceeds one eighth, use the rational Newton
direction \(v\) and fixed step length \(\alpha\) given by
\[
                         v=-H^{-1}g,\qquad \alpha=1/(4m).
\]
The first equality defines the Newton direction.  The second chooses
a step that is at most one quarter and whose product with
\(\lambda_x\) is at most one quarter, by \eqref{eq:QV4}.  The exact step stays in
\(K\) and satisfies
\begin{equation}
 F(x+\alpha v)\le F(x)-\tfrac12\alpha\lambda_x^2
                 <F(x)-\frac1{512m}.
 \label{eq:QV5}
\end{equation}
The first inequality integrates the logarithmic-factor curvature
bound described next; the chosen step loses at most half its linear
decrease.  The second substitutes the step length and the loop
condition that \(\lambda_x\) exceeds one eighth.
To verify the first bound directly, restrict \(F\) to the line
with direction \(v\).  Every nonconstant slack factors into one
or two positive affine factors on the feasible interval.  The
second derivative at the origin is \(\lambda_x^2\), by the Newton
equation, and is the sum of the squared reciprocal root distances.
Each root distance is therefore at least the reciprocal of \(\lambda_x\).
For a scalar line parameter \(t\) between zero and \(\alpha\),
\[
 \frac{\mathrm{d}^2}{\mathrm{d}t^2}F(x+tv)
       \le\lambda_x^2(1-t\lambda_x)^{-2}.
\]
The inequality bounds each reciprocal root distance after moving
by \(t\), using the preceding lower bound on every root distance.
The initial first derivative is \(-\lambda_x^2\).
Throughout the step the curvature multiplier is at most sixteen
ninths.  Integrating twice makes the positive quadratic remainder
at most eight ninths times \(\alpha^2\lambda_x^2\), which is
at most two ninths of the linear decrease.  This proves the first
inequality in \eqref{eq:QV5} and that no slack vanishes during the step.

Let \(\eta\) be the following Euclidean rounding allowance:
\begin{equation}
 \eta=\min\left\{r,1,
       \frac{r^2}{2^{20}m^2 R S^m}\right\}.
 \label{eq:QV6}
\end{equation}
This equality chooses a positive allowance that makes the barrier
change from rounding smaller than half the proved decrease.
Use the largest power-of-two grid spacing at most \(\eta/D\).
Coordinatewise rounding then has Euclidean error at most \(\eta\).
Its fractional bit length is \(O(mB+\log(D+m))\).

The initial barrier is zero.  Assuming all previous rounded
iterations decreased it, the current iterate and its exact trial
point have nonpositive barrier.  Hence their slack product is at
least one.  Since all other slacks are at most \(S\), each slack
is at least \(S^{-(m-1)}\).  Evaluating a normalized slack at both
ends of each radius of the inner ball bounds its linear coefficient
norm by \(1/r\) and its quadratic matrix norm by \(1/r^2\).
On the \(\eta\)-neighborhood of a trial point, the slack gradient
norm is at most \(5R/r^2\), because that neighborhood has radius
at most \(R+r\).  \eqref{eq:QV6} therefore keeps every slack at least
\(S^{-m}/2\).  The resulting barrier gradient satisfies
\[
                   \|\nabla F\|\le10mRS^m/r^2.
\]
The bound sums the \(m\) slack-gradient norms divided by their
positive lower bounds.  Multiplication by the rounding distance
in \eqref{eq:QV6} bounds the barrier change by less than \(1/(2048m)\).
Combining this with \eqref{eq:QV5} gives a decrease greater than
\(1/(1024m)\) at every rounded, nonterminal iteration.  This
also closes the induction that all trial points have nonpositive
barrier; the neighborhood argument did not assume the rounded
point was feasible.

The barrier cannot fall below \(-m\log S\), by the upper slack
bounds.  Define a valid deterministic iteration cap \(J\) by
\begin{equation}
                  J=\left\lceil2048m^2(b_S+1)\right\rceil.
 \label{eq:QV7}
\end{equation}
The equality defines a cap larger than the total available barrier
decrease divided by the decrease per nonterminal step.  Stop when
\(g^{\top}H^{-1}g\le1/64\), which is the exact test on \(\lambda_x^2\)
for the desired one-eighth threshold.  Fix this cap, the grid, and
the arithmetic limits before the loop.

\paragraph{A polynomial aspect ratio at the computed center.}
Let \(x\) be the computed center, and let \(v\) now denote an
arbitrary displacement in \(\mathbb{R}^D\).  Define its Hessian
norm by \(t=(v^{\top}Hv)^{1/2}\); this equality specifies the radius
used in the following ellipsoids.  If this radius is at most one
quarter, the displacement stays in \(K-x\).  Indeed each slack's
relative decrease has a linear part bounded in absolute value by
\(t\) and a quadratic part at most \(t^2/2\), by \eqref{eq:QV4}.  Their
sum is strictly below one at that radius.

For the reverse containment suppose the displaced point belongs
to \(K\).  In this paragraph let \(\gamma_i\) and \(\theta_i\)
be its linear and quadratic normalized decreases, and \(\sigma\)
their total linear decrease.  Thus
\[
 \gamma_i=c_i^{\top}v,\qquad \theta_i=v^{\top}A_iv,\qquad
 \sigma=\sum_i\gamma_i=g^{\top}v.
\]
The first equality defines the linear decrease.  The second defines
the quadratic decrease.  The third defines their linear total.
The fourth substitutes the gradient sum from \eqref{eq:QV4}.  Feasibility
and the stopping condition give
\[
       \gamma_i+\theta_i\le1,\qquad \theta_i\ge0,
                       \qquad |\sigma|\le t/8.
\]
The first inequality is the normalized slack constraint.  The
second follows from positive semidefiniteness.  The third is
Cauchy--Schwarz in the Hessian norm and the stopping bound on
\(\lambda_x\).  The positive linear decreases have sum and squared sum
at most \(m\), because each is at most one.  The absolute sum
of the negative ones is at most \(m+t/8\), by the bound on their
total.  Summing the slack constraints bounds the quadratic
decreases by the same quantity.  Consequently
\begin{equation}
 t^2=\sum_i\gamma_i^2+2\sum_i\theta_i
       \le(m+t/8)^2+3m+t/4,
 \qquad t\le2(m+1).
 \label{eq:QV8}
\end{equation}
The equality evaluates the Hessian formula of \eqref{eq:QV4} on the displacement.
The first inequality combines the positive and negative squared
linear bounds with the quadratic-sum bound.  The last inequality
solves this quadratic restriction: at radius twice \(m+1\),
the difference between its two sides is
\((39m^2+62m+55)/16\), which is positive, and this difference
is strictly increasing thereafter.  The inner Hessian ball of
radius one quarter is therefore contained in \(K-x\), and the
Hessian ball of radius twice \(m+1\) contains it.

For coordinate indices \(j\) from one through \(D\), let \(L\)
be the unit lower triangular factor and \(p_j\) the positive
pivots of an exact rational factorization of \(H\).  Define integer exponents
\(a_j\), positive dyadic scales \(\alpha_j\), and a rational
matrix \(T\) by
\[
 H=L\operatorname{diag}(p_j)L^{\top},\qquad
 a_j=\lfloor\log_2p_j\rfloor,\qquad
 \alpha_j=2^{-\lceil a_j/2\rceil},\qquad
 T=L^{-\top}\operatorname{diag}(\alpha_j).
\]
The first equality is the positive-pivot factorization.
The second defines each pivot's binary exponent, found by integer
lengths and a rational comparison.  The third defines an exact
dyadic substitute for its inverse square root.  The fourth defines
the corresponding rational change of coordinates.  They satisfy
\[
 \tfrac12\le\alpha_j^2p_j<2,\qquad
 \tfrac12H^{-1}\preceq TT^{\top}\preceq2H^{-1}.
\]
The lower scalar bound follows by considering odd and even binary
exponents in the definition of \(\alpha_j\).  The upper scalar
bound uses the strict upper endpoint of the binary interval for
\(p_j\).  The first matrix bound conjugates the lower scalar
bound by the triangular inverse.  The second conjugates the upper
one and weakens the resulting strict bound.
For a transformed coordinate \(y\) in \(\mathbb{R}^D\),
define the transformed body \(K'\) by
\begin{equation}
 K'=\{y:x+Ty/8\in K\},
 \qquad B_D\subseteq K'\subseteq32(m+1)B_D.
 \label{eq:QV9}
\end{equation}
The equality defines the rational image.  The first containment
uses the upper Hessian distortion of \(T\) and the inner radius
one quarter.  The second uses the lower Hessian distortion and
the outer radius from \eqref{eq:QV8}, enlarged to the displayed integer factor.
The volume multiplier \(|\det(T/8)|\) is rational and is computed
exactly.

\paragraph{Conservative binary accounting.}
Here \(\widetilde{O}\) suppresses only powers of logarithms of
the displayed positive parameters.  Grid coordinates have
\(O(mB+\log(D+m))\) bits.  Taking the product of squared slack
numerators and the cleared coefficient denominators gives a common
gradient/Hessian denominator of \(O(m^2(B+1))\) bits.
Integer elimination with exact divisions uses \(O(Dm^2(B+1))\)-bit integers.
Thus the full rational Newton rounding uses at most
\begin{equation}
                  \widetilde{O}((D+m)^{11}(B+1)^3)
 \label{eq:QV10}
\end{equation}
bit operations.  One iteration needs at most
\(O(D^5m^4(B+1)^2+D^2m^5(B+1)^2)\) bit operations;
\eqref{eq:QV7} bounds their number by \(O(m^2(B+1))\).  Each product is
bounded by \eqref{eq:QV10}.

Even a redundant entrywise representation of \(T\) uses
\(O(D^2m^2(B+1))\) bits per entry, by triangular inversion
and the same minor bounds.  Clearing its entry denominators once
gives \(O(D^4m^2(B+1))\) common-denominator bits.  For a query
point with \(p\) dyadic bits per coordinate, exact membership in
\(K'\) therefore costs at most
\begin{equation}
              \widetilde{O}((D+m)^{15}(B+p+1)^2).
 \label{eq:QV11}
\end{equation}
There are \(O(mD^2)\) coefficient operations, and their cost
squares the common-denominator bound.  This allowance covers the
full dense representation without using any special auxiliary block.

Let \(R'\) denote \(32(m+1)\), the outer radius in \eqref{eq:QV9}.
Lov\'asz--Vempala~\cite[Theorem~1.1]{LovaszVempala2006} give weak-membership
query complexity
\begin{equation}
 O\!\left(D^4\epsilon^{-2}\log^9\!\frac{D}{\epsilon\delta}
       +D^4\log^8\!\frac D\delta\log R'\right).
 \label{eq:QV12}
\end{equation}
\eqref{eq:QV9} supplies the theorem's inner unit ball and outer radius.
Use the source's notation \(O^*\) to suppress error-parameter
dependence and logarithmic factors in the dimension.  Its following
finite-precision statement bounds additional arithmetic by
\(O^*(D^6)\) on numbers with polylogarithmically many digits.
Those digit factors depend on \(D,m,\epsilon^{-1},\delta^{-1}\),
so they conceal no polynomial power of the coefficient length \(B\).
Exact membership is valid weak membership at every tolerance.

The algorithm's actual loops also make its inverse-accuracy
dependence explicit.  Section~2.3 of that source uses
\(O(\sqrt D\log(D/\epsilon))\) annealing stages and
\(O(\sqrt D\epsilon^{-2}\log(D/\epsilon))\) samples per stage.
The remaining accuracy dependence in the Section~2.1 walk lengths
is logarithmic.  Scaling, covariance accumulation, and factorization
in Section~5 use at most a cubic number of coordinate operations
per sample or stage.  A conservative allowance is consequently
\(\widetilde{O}(D^7\epsilon^{-2})\) coordinate operations, with
no additional inverse-accuracy power.

Elementary functions can be evaluated by range reduction and Taylor
sums.  Even expanding bounded exponential arguments instead of
storing floating exponents costs at most
\(\widetilde{O}((D+m)^{10})\) bits per coordinate operation.
The pencil and annealing exponential arguments have magnitude
\(O((D+m)^2(1+\log(1/\epsilon)))\); a Taylor sum uses that
many terms plus the requested precision.  A common denominator
has at most the product of the term count and coordinate precision
bits.  Schoolbook evaluation costs at most its cube, up to
logarithms.  Square roots, logarithms, and capped Gaussian draws
have smaller bounds by bisection, range reduction, and the scalar Gaussian implementation in Section~\ref{sec:gaussian-arithmetic}.
Thus all extra arithmetic is bounded by
\(\widetilde{O}((D+m)^{17}\epsilon^{-2})\), below the final
bound given next.

The source's detailed analysis assumes dimension at least sixteen
and accuracy larger than \((3/4)^D\).  Let \(b_\epsilon\) be
the least nonnegative integer with
\(2^{b_\epsilon}\ge1024/\epsilon\); this inequality is the
chosen binary accuracy threshold.  Define the padded dimension by
\(D'=\max\{D,16,4b_\epsilon+1\}\), which specifies a dimension
satisfying both source conventions.  When necessary, append the
cube \([-1,1]^{D'-D}\) and apply the same rounding to the product.
Four powers of four thirds exceed two.  Therefore
\((3/4)^{D'}<\epsilon/1024\), because every four added powers
supply at least one binary factor and the exponent includes an
extra positive power.  This leaves room for fixed accuracy
allocations.  Divide the resulting volume by \(2^{D'-D}\).
The added dimensions, affine constraints, and dense encodings
introduce only factors polynomial in \(\log(1/\epsilon)\).
Explicit product balls have inner radius \(\min(r,1)\) and
outer radius at most \(R+D'-D+1\).

Run at constant confidence with finite arithmetic and query budgets,
and cap rejection loops using an additional constant failure
allowance.  Independent medians amplify confidence.  Combining
\eqref{eq:QV10}--\eqref{eq:QV12} and the exact volume multiplier gives
\begin{equation}
 \widetilde{O}\!\left((D+m)^{20}(B+1)^3
                       \epsilon^{-2}\log(2/\delta)\right).
 \label{eq:QV13}
\end{equation}
The membership contribution has dimension degree nineteen and
coefficient degree two; the rounding contribution has degree eleven
and coefficient degree three; the extra elementary arithmetic has
degree seventeen.  The displayed degree twenty covers all three
and the exact determinant multiplier.  Let \(\operatorname{len}\) denote rational binary encoding length.
For arbitrary rational tolerance encodings add
\(O(\operatorname{len}\epsilon+\operatorname{len}\delta)\)
to read and reduce them to short dyadic values.  The output has
relative error at most \(\epsilon\), except with probability
\(\delta\).  Operation, random-bit, and output-length caps apply
to all histories; capped or malformed runs are failed estimates.

\paragraph{Substitution for local Gaussian values.}
Let \(N\) now denote the dimension of the fixed centered-triple
array, an integer of at least two.  Let \(k\) be the auxiliary integer in
\eqref{eq:local:auxiliary-dimension}.  The source and facet bodies have at
most \(N+5\) nonnegative-coordinate, strip, and positive
semidefinite quadratic constraints.  Write
\(D=N+1+2k\) for their dimension, because the original integral has \(N+1\)
variables and the lifted ball adds \(2k\).  Their supplied
concentric balls are those constructed in \eqref{eq:local:outer-radius}, so \eqref{eq:QV13} applies.
Rotational symmetry of the auxiliary coordinates would further
simplify the Newton computation, but is unnecessary for this bound.

Let \(E\) bound the lengths of the common denominator and all
integer-cleared array entries after the positive color scaling.
Increase it to at least one plus the ceiling of the binary logarithm
of \(N+1\).  Let \(K_F\) be the jump cap, \(Q_F\) the total
local-value call cap, and \(\epsilon_F\) the relative accuracy of
each local value.  Let \(A\) be the truncation threshold from
\eqref{eq:local:truncation-threshold}.  The search schedule gives
\begin{equation}
 K_F=O(N^3E),\quad Q_F=O(N^5E),\quad
 \epsilon_F^{-1}=O(N^3E),\quad
 A=O(N^2E),\quad k=O(N^7E^3).
 \label{eq:QV14}
\end{equation}
The first estimate substitutes the integer entry bound in the binary
jump cap \eqref{eq:ET1}.  The second multiplies it by the at most
\(N(N+1)\) facet values per row, as in \eqref{eq:ET3}.  The third uses
\eqref{eq:ET3}'s reciprocal accuracy proportional to the jump cap.
The fourth uses the truncation threshold's logarithmic dependence
on the explicit lower and upper integral bounds, whose logarithms
are \(O(N^2E)\).  The fifth substitutes the fourth and third
estimates into the choice of \(k\), proportional to the squared
threshold divided by the relative tolerance.

Inverse and determinant bounds on the rational array give
\(O(NE)\) bits per quadratic or strip coefficient and radius
entry.  Even listing every zero in the dense presentation gives
\begin{equation}
                  D=O(N^7E^3),\qquad B=O(N^{16}E^7).
 \label{eq:QV15}
\end{equation}
The first estimate substitutes the auxiliary dimension bound into
the dimension formula.  The second counts at most \(mD^2\)
entries, with at most \(N+5\) constraints and \(O(NE)\) bits
per entry; center and radius encodings are smaller.  Conditional
failure allowances inverse polynomial in the fixed call count
add only logarithms.  All local-value calls in one attempt cost
\begin{equation}
                         \widetilde{O}(N^{199}E^{84}).
 \label{eq:QV16}
\end{equation}
The contributions are \(N^{140}E^{60}\) from the twentieth
power of dimension, \(N^{48}E^{21}\) from cubing the encoding
length, \(N^6E^2\) from inverse squared accuracy, and
\(N^5E\) from the number of calls.  Multiplying them gives
the displayed powers.  Gaussian prefactors and relative
approximations to the auxiliary unit-ball volume have smaller costs.

The imported volume result is Lov\'asz--Vempala's Theorem~1.1 and
its finite-precision implementation.  Its hit-and-run theorem is
an external dependency.  The separate quadratic rounding argument
above supplies the explicit binary-aspect-ratio cost needed here.

\section{The complete bounded algorithm}
\label{sec:complete-algorithm}

We now join the geometric search, finite initializer, local value
procedure and exact decoder.  The algorithm's state is only one
label per color.  Its arrays and all numerical budgets are fixed
before the relevant random call, and every successful output is
verified on the original rational input.

\begin{theorem}[Exact centered-triple search]
\label{thm:centered-triple-search}
Let \(N\) be an integer of at least two.  Given \(N+1\) rational
triples in \(\mathbb{Q}^N\), each summing to zero, a bounded
randomized attempt returns one selected vector from each triple and
a nonzero nonnegative rational dependence with probability at least
three quarters.  It otherwise reports failure.  Every returned
dependence is correct.  Its bit work and random-bit use are bounded
by a fixed polynomial in the total input length and \(N\), on
every execution.  Section~\ref{sec:complete-explicit-resource-bound}
gives a numerical exponent for this polynomial and its Tverberg
specialization.
\end{theorem}

The proof uses the finite sphere endpoint theorem of Chen and Liu
and their approximation theorem for weighted common bases, together
with the convex-volume algorithm of Lov\'asz and Vempala
\cite{ChenLiuMixedVolumes2026,ChenLiuCommonBases2026,LovaszVempala2006}.
The preceding sections specify the exact oracle interfaces and
construct the rational inputs needed for those theorems.  In
particular, all mixed-discriminant calls have rational positive
semidefinite inputs, and all local volume bodies have explicit
inner and outer balls.

\subsection{Balancing and a uniform deterministic jump cap}

Clear the original triple denominators once.  Apply the Vandermonde
perturbation of Section~\ref{sec:leading-cofactor-decoder}.  It gives
generic rational triples with one dyadic denominator.  Keep the
original integer array for decoding.  For each omitted color, estimate
its covering constant to relative error one sixteenth, with failure
allowance \(1/[100(N+1)]\).  Clip and round the result to the
dyadic scale prescribed in Section~\ref{sec:fixed-mantissa-cover-scales},
and multiply the entire color by that scale.  Except with probability
at most \(1/100\), all the new covering constants have ratio at
most two, by \eqref{eq:FS5}.  Each scale has a predetermined encoding bound
even when an estimate is inaccurate.

For this fixed scaled array, let \(Q\) be the common positive integer
denominator computed by the scaling routine, and let \(U\) be the
smallest integer bounding one and all integer-cleared entry magnitudes.
Write \(E\) for one plus the ceiling of the binary logarithm of
\(N+1\), plus the larger binary length of \(Q\) and \(U\).
Write \(\operatorname{bitlength}\) for the number of binary digits
of a positive integer.  Define
\begin{equation}
 R_f=3N\,N!U^N+1,\qquad
 B_f=1+\operatorname{bitlength}(27N^2N!U^N),\qquad
 \overline{P}=48N^2B_f,\qquad
 K=\left\lceil200\overline{P}\right\rceil.
\label{eq:ET1}
\end{equation}
The first equality selects a simultaneous inverse-row bound, as
justified next.  The second chooses an integer bound on its
logarithm, using binary length.  The third is a rational upper
bound on the ideal flow ratio, and the fourth fixes the maximum
number of actual transitions in one attempt.

For any facet square \(A\), the matrix \(A^{-1}L_{-i}\)
is unchanged by clearing the common denominator.  Its entries are
quotients of an adjugate product by a nonzero integer determinant.
The denominator has magnitude at least one, and the numerator has
magnitude at most \(N!U^N\), by the determinant expansion.  There
are \(3N\) entries in each row.  Its row norm, multiplied by
\(\sqrt{N+1}\), is therefore at most \(R_f\), since
\(\sqrt{3N(N+1)}\le3N\), by squaring and using that the
dimension is at least two.  This proves the required simultaneous
bound without listing any facet square.  These are also the row
norms of the matrix in the flow hypothesis, since both matrices
have the same product with their transpose.

Use the common cap \(a=1/(9N)\), as defined in
\eqref{eq:flow-common-cap}.  With the notation of
Section~\ref{sec:flow-search}, the factor \(C_f\) is at most
\(3B_f\), because binary length bounds its logarithm and
\(B_f\) is at least one.  Under successful balancing, the
bracket in the formula for \(P_*\) is at most \(8N\) and
its leading numerical constant is less than two.  Consequently
\begin{equation}
 P_*\le16N^2C_f\le\overline{P},
 \qquad \mathbb{E}_\nu J\le2\overline{P},
 \qquad \Pr_\nu\{J>K\}\le1/100.
\label{eq:ET2}
\end{equation}
The first inequality substitutes the balance bound in the flow
formula; the next uses the preceding bound on \(C_f\).  The
expectation bound is source domination with ratio two.  The final
event selects paths exceeding the fixed transition cap.  Its
probability inequality is Markov's inequality and the definition of the jump
cap.  Here \(J\) counts actual transitions until absorption under
the ideal initial distribution.  All constants in \eqref{eq:ET1} are computed by
integer arithmetic.  Their binary lengths are polynomial, and
\(K=O(N^3E)\), by the displayed binary-length bound and the
dimension-logarithm term included in \(E\).

\subsection{Finite initialization}

Choose a distinguished color uniformly and then one of its three
labels uniformly.  These finite choices can be implemented with a
fixed random-bit cap and total variation error at most \(1/1000\).
Let \(v\) be uniform on the unit interval in the ideal process,
and let its implemented version be a dyadic grid value with mesh
at most \(1/1000\).  Set the cap coordinate to \(av\), and
form the exact rational mean in \eqref{eq:flow-mean}.  Check its
squared norm and abort if it exceeds one.

On the successful balancing event, this mean is a one-Lipschitz
function of \(v\), because the common-cap bound gives that
Lipschitz constant.  For a nonnegative real \(h\), unit-covariance
Gaussian distributions whose means differ by at most \(h\) have total variation distance at most
\(h/2\), by their relative entropy and Pinsker's inequality.
Passing through the same conditional colorful-choice rule cannot
increase total variation.  Thus the cap grid costs at most
\(1/2000\) in the finite output distribution.

Run the finite initializer of Theorem~\ref{thm:init:sampler} with
error allowance \(1/200\) on the omitted square family and this
mean.  Append the distinguished color's selected label.  Its
complete output distribution, counting its failure symbol, is within
\(1/100\) of the ideal initial distribution \(\nu\): this follows by
adding the initializer, finite-choice and cap-grid allowances.
The mean remains fixed within the initializer's whole bounded run.
On histories with inaccurate balancing, the mean guard and the
initializer's explicit caps still bound all work, although the
success-probability argument is used only after successful balance.

\subsection{Finite local transitions}

At the initial choice and after each transition, compute its signed
cofactors exactly.  If their signs agree, use the leading-cofactor
decoder and return its original-array certificate after exact
verification.  Otherwise, if the transition cap has not been reached,
form the positive routing row from
Section~\ref{sec:flow-search}.  There are at most \((N+1)N\)
distinct local facet integrals in one row and at most \(2(N+1)\)
possible destinations.  These bounds count respectively a
distinguished color and a different facet color, and two alternative
labels for the changed color.  No source-mass integral is queried.

Let \(Q_F\) bound the total number of local value calls, let
\(\epsilon_F\) be their relative accuracy, and let \(\delta_F\)
be the per-call failure allowance.  Choose
\begin{equation}
 Q_F=K(N+1)N,\qquad
 \epsilon_F=\frac1{1000K},\qquad
 \delta_F=\frac1{100Q_F}.
\label{eq:ET3}
\end{equation}
The first equality counts the Gaussian value calls in the capped rows.
The second makes the
sum of their relative normalization errors small.  The third
allocates total conditional failure probability one hundredth
over all value calls.  Each required Gaussian integral is strictly
positive; zero routing coefficients are recognized exactly before
calling the oracle.

Suppose all estimates in a row lie between one minus and one plus
\(\epsilon_F\) times their true values.  The same bounds hold
for each positive sum after multiplication by its exact routing
coefficient.  Normalizing these approximations changes the row's
probability vector by total variation at most
\(2\epsilon_F\).  Indeed each normalization constant has the
same relative bounds, and summing the resulting absolute probability
errors gives this estimate for \(\epsilon_F\le1/2\), as
ensured by its assigned tolerance and the positive jump cap.
Select a destination with a fixed dyadic uniform coin whose
categorical rounding error is at most \(1/(1000K)\).  A grid
with mesh at most the latter tolerance divided by the number of
destinations suffices, by summing the interval endpoint errors.

The local value routine supplies the relative estimates within its
fixed binary budget.  Request its estimate at half the final
relative tolerance, clip to proved rational lower and upper bounds,
and round with dyadic mesh at most one quarter of the final
tolerance times the positive lower bound.  The successful estimate
then retains the required relative tolerance and strict positivity.
Failed numerical calls can therefore
cause a reported failure or an inaccurate row, but cannot create
an unbounded denominator or undefined normalization.  All actually
used row coefficients are nonnegative.  Because an infeasible choice
has positive outgoing mass, an empty or malformed computed row
terminates the attempt with failure.

With fresh randomness for each adaptive call, a union bound over
the deterministic call cap makes any local value failure have
probability at most \(1/100\).  At each reached row, couple the
exact categorical distribution to the computed one on the event
that its value estimates succeed.  The normalization and categorical
bounds charge at most \(3\epsilon_F\) at that step.  Sequential
coupling over the capped run therefore costs at most
\(3K\epsilon_F\), in addition to the separately charged value failures.
Thus all transition errors together have probability below
\(2/100\).  The union is over the performed calls and their fixed
cap, not over the exponentially many possible colorful choices.

\begin{figure}[tbp]
\noindent\rule{\linewidth}{0.5pt}
\textbf{Exact centered-triple search: one bounded attempt.}
\begin{enumerate}
\item Clear denominators and construct the centered Vandermonde
perturbation.  Preserve the original integer array and perturbation
columns for the exact decoder.
\item Estimate every omitted covering constant, clip and round to
the bounded dyadic scales, and scale the colors.  Fix the common
cap and all jump, value, precision and random-bit budgets.
\item Choose a distinguished color, its label and a dyadic cap
coordinate.  Form and check the mean.  Use the finite initializer
to select the other labels, or return failure if it reports failure.
\item Test the current cofactor signs.  If they agree, interpolate
the unscaled signed-cofactor polynomials, extract their first
nonzero coefficient vector, and check the original equations and
nonnegativity exactly.  Return that certificate if all checks pass.
\item Otherwise, if the transition cap has not been reached,
approximate the positive outgoing routing row, sample its next
label choice, and return to the cofactor test.
\item Return failure whenever a declared work, length or randomness
cap is exceeded, a required guard fails, or the transition cap is
exhausted without a verified certificate.
\end{enumerate}
\noindent\rule{\linewidth}{0.5pt}
\caption{Every numerical loop has a fixed bound.  The final exact
check concerns the original input, so a returned certificate is
correct on every execution.}
\label{alg:bounded-triple-search}
\end{figure}

\begin{proof}[Proof of Theorem~\ref{thm:centered-triple-search}]
The geometric argument bounds the ideal search's failure to reach
a feasible choice by its jump cap, as in \eqref{eq:ET2}.  The actual run
couples to that ideal run after successful balancing, except for
the source and transition allowances just established.  The four
contributions are at most one hundredth for cover estimation,
one hundredth for initialization, two hundredths for transitions,
and one hundredth for the ideal jump tail.  Their sum is less than
one quarter.  Hence one attempt succeeds with probability at least
three quarters.

The cofactor sign test is exact on the generic perturbed array.
Its leading coefficient vector is a nonzero nonnegative kernel
on the original array by Section~\ref{sec:leading-cofactor-decoder}.
Positive color scaling does not change that sign conclusion.
The final verification nevertheless checks these facts directly
before returning.  Thus inaccurate numerical histories cannot
produce an incorrect answer.

Every loop is capped.  Frame construction, color scaling and
mean formation use rational data of polynomial encoding length
on every history.  The finite initializer, local convex-volume
procedure and mixed-discriminant primitive each have explicit
polynomial binary-work and random-bit bounds.  Only labels change
along the search, so numerical denominators are recomputed within
a fixed row rather than compounded along the path.  The decoder
uses finitely many exact determinants and polynomial interpolation.
These facts prove the all-execution polynomial bound; the complete
numeric accounting is given in the next resource theorem.
\end{proof}

\subsection{High probability and Las Vegas forms}

Let \(T_0\) be the deterministic cost bound for one attempt,
including its random-bit use.  For a desired rational failure probability
\(\delta\) strictly between zero and one, choose
\begin{equation}
                  J=\left\lceil\log_4(1/\delta)\right\rceil.
\label{eq:ET4}
\end{equation}
The equality defines the maximum number of independent attempts;
execution stops at the first successful attempt.  To compute this cap
exactly, let \(u_\delta\) and \(v_\delta\) be the positive
integer numerator and denominator of \(\delta\), respectively.  Write
\(\delta=u_\delta/v_\delta\); this equality is their rational
representation of the requested failure probability.  The numerator is
smaller because the requested failure probability is below one.
Define
\[
 e_\delta=\operatorname{bitlength}(v_\delta)
              -\operatorname{bitlength}(u_\delta),\qquad
 j_\delta=\lceil e_\delta/2\rceil .
\]
The first equality takes the difference of the binary lengths.
The second selects the smaller candidate repetition count.
Both quantities are nonnegative because the denominator is larger.
The defining endpoint bounds for binary lengths give
\[
 2^{e_\delta-1}<v_\delta/u_\delta<2^{e_\delta+1}.
\]
The lower inequality uses the denominator's lower binary endpoint
and the numerator's strict upper endpoint.  The upper inequality
uses the opposite two endpoints.  Thus the repetition count is
either \(j_\delta\) or one more.  Compare \(v_\delta\) with
\(u_\delta\) shifted left by \(2j_\delta\) binary places.
Choose the smaller candidate when the shifted integer is at least
the denominator, and the larger candidate otherwise.  This is the
exact comparison with the corresponding power of four.  Its shift
and comparison have linear cost in the confidence input length;
no real logarithm oracle is used.  Restart all random preprocessing
as well as the search in each attempt.  The probability that all
attempts fail and their total cost satisfy
\begin{equation}
 \Pr\{\text{no certificate after }J\text{ attempts}\}
       \le4^{-J}\le\delta,
 \qquad \text{work}\le JT_0.
\label{eq:ET5}
\end{equation}
The first inequality multiplies the independent conditional failure
bounds.  The second is the choice of the integer \(J\), and the
work inequality sums the deterministic attempt budgets.  Reading
an arbitrarily long rational encoding of \(\delta\) has its
separate linear cost.  For example, requesting failure at most
an inverse polynomial in the input size requires only a logarithmic
number of attempts.

Alternatively repeat until a verified certificate is returned.
The number of attempts is dominated by a geometric random variable
of mean \(4/3\), by the success probability of a fresh attempt.
The expected attempt work is therefore at most \(4T_0/3\).
This is the Las Vegas version.  The bounded version reports failure
upon exhausting its attempt budget and has the stated high-probability
guarantee.  Both versions return exact certificates; this analysis
does not give a deterministic polynomial-time algorithm.

\section{Explicit parameter and certificate bounds}
\label{sec:complete-explicit-resource-bound}

We give a conservative fixed binary-time exponent with all dependence
on the number of parts explicit.  The exponent is independent of the
input parameters; no practical running-time claim is intended.
All encoding lengths below count bits, and \(\operatorname{len}\)
denotes the encoding length of a rational number.

\subsection{Input parameters and integer preprocessing}

Let \(r\) be an integer of at least three, \(d\) a nonnegative
integer, and \(M\) the number of input points in \(\mathbb{Q}^d\).
Let \(n_0\) denote the Tverberg threshold \((r-1)(d+1)+1\),
and assume the input contains at least \(n_0\) points.  Let \(i\)
index the first \(n_0\) points and let \(j\) index their coordinates
from one through \(d\).  Write \(p_i\) for point \(i\), and
\(p_{ij}\) for its coordinate \(j\).  Let \(L\) be the total binary
length of the explicit
point list and its integer parameters.  Use the first \(n_0\)
points, and let \(Q\) be the product of their positive coordinate
denominators.  Omit a maximum over coordinates when the dimension
is zero.  Define the cleared point-entry bound
\(U_P\), the entry bound for the triples \(U_0\), and triple dimension \(N\)
by
\begin{equation}
 U_P=\max\{1,Q,\max_{i,j}|Qp_{ij}|\},\qquad
 U_0=\max\{U_P,2r\},\qquad
 N=(r-2)n_0-1.
 \label{eq:RB1}
\end{equation}
The first equality defines an integer bound that includes the
common denominator and every cleared coordinate.  The second
also covers the auxiliary color-splitting coordinates.  The third
is the dimension produced by the ternary reduction.  These quantities
are computed exactly.  The logarithm of \(U_P+1\) is
\(O(L+1)\), because taking a product of the listed denominators
adds their binary lengths.

In the Sarkaria tensor, order the \(r-1\) positive coordinate
labels first and the negative all-coordinate label last.  A physical
entry in a prefix sum or prefix-minus-next label is then zero or
the corresponding signed entry of \((Q,Qp_i)\).  The resulting
triple construction has physical entries of magnitude at most \(U_P\).
The color-splitting induction bounds its auxiliary entries by
\(2r\).  Thus it consists of \((r-2)n_0\) integral triples
in dimension \(N\), all with entries bounded by \(U_0\).

Define the bit parameter \(b_0\) by
\begin{equation}
 b_0=1+\lceil\log_2(U_0+1)\rceil
                   +N\lceil\log_2(N+1)\rceil.
 \label{eq:RB2}
\end{equation}
This equality includes the original entry height and the exponents
needed for the Vandermonde perturbation.  The perturbation exponent
satisfies \(p=O(Nb_0)\), because the logarithm of the coefficient
bound in \eqref{eq:LC2} is at most a constant multiple of \(N\log(U_0+1)\)
plus \(N^2\log(N+1)\).  The generic array has common denominator
\(2^p\); that denominator and all integer-cleared entries have
\(O(Nb_0)\) bits.  Numerical entries remain bounded by \(U_0+1\).
The same deterministic perturbation covers every colorful choice.

\subsection{Gale-frame and scaling lengths}

We give an explicit minor representation for ordinary and rectangular
Gale frames.  Let \(c\) be the number of triples: it is \(N\)
for an omitted square family and \(N+1\) for the rectangular
parent.  Its physical matrix has \(N\) independent rows and
\(3c\) columns.  Let \(B_c\) be the matrix of its \(c\)
block-sum equations.  Centering makes the physical row space
orthogonal to the rows of \(B_c\).  Clear the common physical
denominator.  Let \(F\) be the integer matrix obtained by stacking
the two systems, and let \(h\) be its rank.  Then \(h=N+c\), because the two
orthogonal row spaces have dimensions \(N\) and \(c\).
Let \(E_*\) bound the cleared entry lengths and the old common
denominator length, and increase it to at least one plus the
ceiling of the binary logarithm of \(N+1\).

Choose \(h\) independent columns, forming an invertible integer
matrix \(A\).  For each remaining column \(f_j\), form a kernel
vector with free coordinate \(\det A\) at that column and pivot
coordinates \(-\operatorname{adj}(A)f_j\).  Every entry is a
maximal or bordered minor and has \(O(NE_*)\) bits.  Denote these
independent integer rows by \(k_1,\ldots,k_s\).  Their number is
\(s=2c-N\), because it is the nullity of the rank-\(h\) matrix
with \(3c\) columns.  For the first \(i\) rows let \(H_i\)
be their integer Gram matrix, and let \(\Delta_i\) denote its
determinant.  Let \(\Delta_0\) denote one.  Define integer
orthogonal rows \(u_i\) by
\begin{equation}
 u_i=\Delta_{i-1}k_i-
       \sum_{a,b<i}\operatorname{adj}(H_{i-1})_{ab}
                    \langle k_b,k_i\rangle k_a.
 \label{eq:RB3a}
\end{equation}
The equality defines a denominator-cleared Gram--Schmidt row.
The index condition restricts both indices to earlier rows; the
sum is empty at the first row.  The adjugate identity makes this
row orthogonal to all previous ones.  It is nonzero because the
original rows are independent.  Gram entries have \(O(NE_*)\)
bits; every minor, product, and sum in this formula has
\(O(N^2E_*)\) bits.  Thus the construction gives integer rows
with a proved common-denominator bound after scaling.

For each row \(u_i\), define the integer binary exponent
\(a_i=\lfloor\log_2\|u_i\|^2\rfloor\); this equality defines
its squared norm's binary scale.  Multiply the row by
\(2^{-\lceil a_i/2\rceil}\), and let \(V\) be the matrix of
these scaled rows.  Its squared row norms lie between one half and
two, by the parity of the integer exponent.  All denominators are
powers of two with exponent \(O(N^2E_*)\); the largest one is
therefore a common denominator of that length.  Let \(I\)
denote the identity matrix of order \(s\).  Then
\[
                     \tfrac12I\preceq VV^{\top}\preceq2I.
\]
The first matrix inequality uses the lower squared-row-norm bound
and orthogonality.  The second uses the upper bound and the same
orthogonality.  Every column has norm at most two.  Let \(\Gamma_*\)
be the total dense binary length of this rational Gale frame.  Then
\begin{equation}
                         \Gamma_*=O(N^4E_*).
 \label{eq:RB3}
\end{equation}
This estimate multiplies the \(O(N^2)\) entries by their
\(O(N^2E_*)\)-bit bound.  The row count is \(N\) in the ordinary
case and \(N+2\) in the rectangular case, so the same estimate
holds in both.  Block sums remain zero because every row was
constructed in the kernel of \(B_c\).

The rows of the vertical stack \((V;B_c)\) form the full orthogonal
complement of the physical matrix.  A complementary maximal-minor
ratio computes the positive factor in the Gale covering identity.
Its numerator and denominator have \(O(N^3E_*)\) bits, by the
common-denominator minor bounds.  For an ordinary family, choose
the first two vertices of each Gale triangle to define its edge.
Subtracting these paired columns in \((V;B_c)\) identifies the
corresponding minor with the edge determinant.  The complementary
physical columns select the third label in every retained color.
Genericity makes that square nonsingular.  This explicit choice
supplies an invertible edge matrix without searching transversals.

Cover estimation precedes color scaling.  Let \(\Gamma_C\) be
the encoding bound for each cover frame.  Applying \eqref{eq:RB3} to the
\(O(Nb_0)\)-bit perturbed entries gives
\begin{equation}
                         \Gamma_C=O(N^5b_0).
 \label{eq:RB4}
\end{equation}
The estimate substitutes the perturbed entry bound into the fourth
power of dimension in \eqref{eq:RB3}.  There are exactly \(N+1\) cover calls.
The rational complementary-minor factor converts mixed volume to
the covering sum; its computation and multiplication are included
in the deterministic arithmetic budget below.

Use the clipped dyadic scale \eqref{eq:FS3} after each cover estimate.  Let
\(E\) bound the common-denominator and integer-cleared entry lengths
of the resulting fixed array, increased to include the binary
length of \(N+1\).  Let \(\Gamma_I\) bound the initializer's
rational frame encoding.  Then
\begin{equation}
                E=O(N^2b_0),\qquad
                \Gamma_I=O(N^4E)=O(N^6b_0).
 \label{eq:RB5}
\end{equation}
The first estimate combines the common denominator in \eqref{eq:FS7} with
the scale-magnitude bound in \eqref{eq:FS1} and the perturbation length in
\eqref{eq:RB2}.  The second applies \eqref{eq:RB3} to the fixed scaled array.  The third
substitutes the first estimate into the second.  The rational mean
has smaller total length \(O(N^2E)\).  All these bounds hold on
failed cover-estimate histories as well.  Use the common cap
\(1/(9N)\), test the mean norm exactly, and abort if it exceeds
one.  Successful balancing makes that guard inactive; on other
histories it preserves the initializer's admissible-input condition.

\subsection{Running time of one attempt}

The notation \(\widetilde{O}\) suppresses only powers of logarithms
of the displayed positive parameters.  Choose the fixed absolute
source error in the complete algorithm.  The triangle-value bound,
\eqref{eq:init:constant-error-cost}, and \eqref{eq:QV16} give
\begin{equation}
\begin{array}{c|c|c}
\text{component}&\text{modular cost}&\text{after \eqref{eq:RB4}--\eqref{eq:RB5}}\\ \hline
\text{all cover estimates}
 &(N+1)\widetilde{O}(N^{1000}(\Gamma_C+1)^{150})
 &\widetilde{O}(N^{1751}b_0^{150})\\
\text{finite colorful choice initializer}
 &\widetilde{O}(N^{433}(\Gamma_I+1)^4)
 &\widetilde{O}(N^{457}b_0^4)\\
\text{all local current values}
 &\widetilde{O}(N^{199}E^{84})
 &\widetilde{O}(N^{367}b_0^{84}).
\end{array}
 \label{eq:RB6}
\end{equation}
For the first row, the dimension exponent is one from the call
count, one thousand from the primitive, and one hundred fifty
copies of the fifth power in \eqref{eq:RB4}.  For the second row it is
four hundred thirty-three plus four copies of the sixth power
in \eqref{eq:RB5}.  For the third it is one hundred ninety-nine plus
eighty-four copies of the squared dimension factor in \eqref{eq:RB5}.
The encoding exponents follow by the same substitutions.
Each cover call has relative accuracy one sixteenth and failure
allowance proportional to the reciprocal of the number of calls;
amplification adds only logarithms.  \eqref{eq:QV14} already includes the
jump cap, local call count, and inverse relative accuracy.
\eqref{eq:init:endpoint-elementary-cost}'s elementary coordinate work and random bits are dominated
by the initializer and value-query rows.

Integer preprocessing, rational frame and covariance construction,
cofactor tests along the capped trajectory, and exact decoding
have combined bit cost at most
\begin{equation}
                        \widetilde{O}(N^{18}b_0^4).
 \label{eq:RB7}
\end{equation}
The following explicit counts justify this conservative budget.
For each frame, compute the leading Gram minors and their
adjugates separately if desired.  There are \(O(N^3)\)
determinants, each using \(O(N^3)\) operations on
\(O(N^2E)\)-bit integers.  Constructing all omitted frames
separately is bounded by \(\widetilde{O}(N^{11}E^2)\).
Covariance and inverse computations have smaller costs.
At a visited choice, its cofactors and those of neighboring
choices require at most \(O(N^2)\) determinants.  Each costs
\(\widetilde{O}(N^5E^2)\) bits.  Multiplying by the
\(O(N^3E)\) jump cap gives \(\widetilde{O}(N^{10}E^3)\).

Clip each local integral estimate to its positive rational lower
bound \eqref{eq:local:integral-lower-bound} and full-strip upper bound \eqref{eq:local:gaussian-tail}.  Round at a dyadic
precision using a fixed part of its accuracy budget.  The exponents
have magnitude \(O(N^2E)\), giving \(O(N^2E)\)-bit rational
estimates, up to logarithms.  Larger intermediate answers remain
subject to the value routine's output-length cap.  A row contains
at most \(O(N^2)\) rational routing coefficients of
\(O(NE)\) bits each.  Clearing their denominators once and
combining them with the dyadic estimates gives operands of
\(O(N^3E)\) bits.  The \(O(N^2)\) operations per step
and the jump cap yield \(\widetilde{O}(N^{11}E^3)\) bits.
Substituting \eqref{eq:RB5} in these three bounds places each below \eqref{eq:RB7}.
The fixed column array permits row denominators to be recomputed
at each step; they are not multiplied along the trajectory.

The exact decoder evaluates \((N+1)^2\) integer determinants
and interpolates with common denominator \(N!\), costing
\(\widetilde{O}(N^7b_0^2)\) bits.  Its integer weights on the unperturbed triples have \(O(Nb_0)\) bits each.  Reverse color splitting
copies or doubles these integers.  Original-coordinate support
reduction uses at most \(n_0\) kernel-elimination updates.
Its intermediate integer lengths are bounded by
\begin{equation}
 O\!\left(Nb_0+n_0^2(\log(n_0+1)+\log(U_P+1))\right)
                         =O(N^2b_0).
 \label{eq:RB8}
\end{equation}
The equality substitutes that \(n_0\) is at most \(N+1\)
and that \eqref{eq:RB2} bounds both logarithmic terms.  The first expression
comes from the decoded weights plus at most \(n_0\) integer
kernel updates with original-coordinate minor coefficients.
Each update uses exact minors and integer ratio comparisons.
Integer elimination with exact divisions and schoolbook arithmetic bound all
shortening and verification by \(\widetilde{O}(N^6b_0^2)\),
which is below \eqref{eq:RB7}.  No general linear programming routine is used.

\begin{theorem}[Explicit randomized binary bound]
Under the imported approximation and sphere-sampling theorems,
let \(T_0\) denote the one-attempt bit-operation and random-bit bound
for the specified exact rational Tverberg algorithm.  Then
\begin{equation}
                  T_0=\widetilde{O}(N^{1751}b_0^{150}).
 \label{eq:RB9}
\end{equation}
This estimate takes the largest component of \eqref{eq:RB6} and adds the
smaller deterministic budget \eqref{eq:RB7}.  It holds on every execution.
A fresh attempt returns an exactly verified certificate with
probability at least three quarters.  For a rational requested
failure probability \(\delta\) strictly between zero and one half,
let \(J\) be the attempt cap given by
\(J=\lceil\log_4(1/\delta)\rceil\); this choice makes the
probability of repeated failure at most the requested allowance.
After at most \(J\) independent attempts, the algorithm returns
a certificate with probability at least \(1-\delta\), and an
explicit failure symbol otherwise.  Its total bit work and random
bits are at most
\begin{equation}
 O\!\left(L+M\lceil\log_2(r+1)\rceil
              +\operatorname{len}(\delta)\right)
       +\widetilde{O}(N^{1751}b_0^{150}J).
 \label{eq:RB10}
\end{equation}
The additive terms read the input and tolerance and write all point
labels; the second term runs the capped attempts.  Repetition until
success instead gives a Las Vegas algorithm with expected attempt
cost at most \(4T_0/3\), apart from one-time input and output costs.
Every returned certificate is correct on every numerical history.
\end{theorem}

\begin{proof}
The dimension is at least two and \(b_0\) is positive, so the
cover row of \eqref{eq:RB6} dominates all other displayed powers.  Deterministic
preprocessing can be reused.  Every numerical call has predetermined
time, random-bit, precision, and output-length limits, including
parsing.  Fixed-mantissa scales and the mean guard keep later inputs
admissible on failed-estimate histories.  Only a selected
label changes along the search; the rational array remains fixed.

On simultaneous success of the cover estimates, the ideal jump-tail
bound applies.  Cover, initializer, transition, and jump-tail failure
allowances, including finite Gaussian and categorical errors, sum
to less than one quarter.  Every adaptive numerical call uses fresh
randomness and its guarantee conditional on its actual bounded
input.  The union bound ranges over fixed call caps.  Therefore an
attempt succeeds with probability at least three quarters.
Fresh attempts repeat the cover estimates and all subsequent random
choices.  Their joint failure chance is at most \(4^{-J}\), and
\(4^{-J}\le\delta\), because the chosen ceiling makes \(J\)
at least the base-four logarithm of the reciprocal allowance.
The expected number of attempts is at most four thirds, by summing
the geometric failure tail.  Integer comparisons with powers of
four compute the cap from the rational tolerance within its reading
budget.

Integer polynomial interpolation, color-splitting reversal, and
original-coordinate support reduction supply the final certificate.
Check all nonnegativity, group-sum, and common-point equations
exactly against the original rational data before returning.
Numerical failures can thus cause an abort or another attempt,
never an incorrect returned partition.
\end{proof}

The input satisfies \(b_0=O(L+N\log(N+1)+1)\), by \eqref{eq:RB2} and
the denominator-product bound on \(U_P\), and the included
encoding of \(r\).  Hence a bound using
only the explicit input length is
\begin{equation}
 O\!\left(L+M\lceil\log_2(r+1)\rceil
                 +\operatorname{len}(\delta)\right)
       +\widetilde{O}\!\left(
          N^{1901}(L+1)^{150}\log(2/\delta)\right),
 \quad N=(r-2)((r-1)(d+1)+1)-1.
 \label{eq:RB11}
\end{equation}
The equality substitutes the threshold into the dimension definition.
For the bound, the additional one hundred fifty powers of dimension
come from the displayed estimate on \(b_0\), with logarithmic factors
suppressed.  The factored bound \eqref{eq:RB10} retains the distinct numerical
dimension and original bit size.  The threshold is at most the
number of input points, and the number of parts is also at most
that number.  The number of constructed triples is therefore at most
the square of the number of input points, so these are fixed
polynomials in the full explicit input size.

The following exact support reduction gives the certificate-size bound
in the original point dimension.

\subsection{Short certificates on the original points}
\label{sec:original-choice-short-certificate}

The dimension used internally by the centered-triple reduction need not enter
the length of the returned certificate.  After exact reverse decoding,
the original colorful choice already has a feasible rational dependence.
A final support reduction uses only exact linear algebra on the original
tensor columns.

Let \(r\) be a positive integer specifying the number of parts and let \(d\) be
the nonnegative ambient point dimension.  Define the number \(m\)
of retained input points by
\begin{equation}
 m=(r-1)(d+1)+1
 \label{eq:OC1}
\end{equation}
The equality is the sharp Tverberg threshold.  Retain this many input
points and write \(p_{ij}\) for coordinate \(j\) of retained point
\(i\); the point index runs from one through \(m\), and the
coordinate index runs from one through \(d\).  Let \(Q\) be the
product of their positive coordinate denominators, with an empty
product taken as one.  Define a positive integer entry bound \(U\) by
\begin{equation}
 U=\max\{1,Q,\max_{i,j}|Qp_{ij}|\}.
 \label{eq:OC2}
\end{equation}
The equality bounds one, the denominator product, and every cleared
coordinate by their maximum; the inner maximum is omitted in dimension
zero.  It therefore bounds all integral tensor entries after clearing
their coordinate denominators.  The logarithm of \(U\) is at most a constant
multiple of the encoding length of the retained points.

Fix the original colorful choice produced by exact reverse decoding.
Let \(T\) be its original Sarkaria tensor matrix, and let \(x\) be its
decoded normalized nonnegative kernel.  Write \(\mathbf1\) for the
column of \(m\) ones.  The exact decoded relations are
\begin{equation}
 Tx=0,\qquad \mathbf1^\top x=1,\qquad x\ge0.
 \label{eq:OC3}
\end{equation}
The first equality is the decoded tensor dependence.  The second is
its normalization by the positive total weight.  The inequality is
the nonnegativity preserved by reverse decoding and normalization.
Define the integer augmented matrix \(A\) by placing the unscaled row
\(\mathbf1^\top\) below \(QT\).  Its entries have absolute value at
most \(U\), by \eqref{eq:OC2}.

Suppose the columns of \(A\) indexed by the positive support of \(x\)
are dependent.  Use exact elimination to obtain a nonzero integer vector
\(h\) in their kernel.  Extend it by zero outside that support.
Denote its largest absolute coordinate by \(\|h\|_\infty\), and
define a uniform integer bound \(H\) as follows:
\begin{equation}
 \|h\|_\infty\le H,\qquad H=m!U^m.
 \label{eq:OC4}
\end{equation}
The inequality is obtained from a dependence formed by signed minors;
the equality defines the common determinant-expansion bound.
To construct that dependence, select a maximal independent set of
supported columns and one additional column, and restrict to the same
number of independent rows as the size of that independent set.
The signed maximal minors give a nonzero dependence on these columns.
It satisfies every row equation because these independent rows span
the row space of the selected-column submatrix.  Each determinant has order at most \(m\),
so its expansion has absolute value at most \(H\).
The normalization row implies
that the coordinates of \(h\) sum to zero, so a nonzero \(h\) has both
signs.

Choose a common positive integer denominator \(D\) for the current
feasible vector, and let \(b_i\) be its integer numerators.  Then
\(x_i=b_i/D\).  The equality expresses that common-denominator
representation.  The numerators are nonnegative and
sum to \(D\), by the maintained nonnegativity and normalization.
Choose an index \(j\) with positive \(h_j\) minimizing \(b_i/h_i\)
among the positive coordinates of \(h\), and define the updated values by
\begin{equation}
 b'_i=h_jb_i-b_jh_i,\qquad D'=Dh_j,\qquad x'_i=b'_i/D'.
 \label{eq:OC5}
\end{equation}
The first equality defines the updated numerator.  The second defines
its common denominator using the positive integer \(h_j\), and the
third defines the updated rational coefficient.  By the choice of
\(j\), every \(b'_i\) is
nonnegative and \(b'_j\) vanishes.  Since \(Ah\) vanishes, the update
preserves all equations in \eqref{eq:OC3}.  Since the coordinates of \(h\) sum
to zero, the new numerators sum to \(D'\).  Thus at least one positive
coordinate disappears, while feasibility and normalization remain.

There are at most \(m\) such updates.  Let \(B_{\mathrm{init}}\) be the bit
length of the initial common denominator.  Then \eqref{eq:OC4}--\eqref{eq:OC5} imply that every intermediate
numerator and denominator has
\begin{equation}
 O\!\left(B_{\mathrm{init}}+
       m^2(\log(m+1)+\log U)\right)
 \label{eq:OC6}
\end{equation}
bits.  Indeed each update multiplies the common denominator by an
integer at most \(H\), and every nonnegative numerator is bounded by
that denominator.  Exact comparisons, elimination, and all updates
therefore have polynomial bit cost.  No approximation or additional
linear-programming call is required.

When the remaining augmented columns are independent, let their number
be \(k\).  The homogeneous rows have rank \(k-1\): they annihilate the
positive feasible vector, while the normalization row raises the rank
to \(k\).  Choose \(k-1\) independent homogeneous rows together with
the normalization row, and recompute the unique solution by exact
elimination.  Use Cramer's rule and Hadamard's inequality to choose integers
\(b_i\) and a positive integer \(\Delta\) such that
\begin{equation}
 x_i=b_i/\Delta,\qquad b_i\ge0,\qquad
 \sum_i b_i=\Delta,\qquad
 \Delta\le k^{k/2}U^{k-1}\le m^{m/2}U^{m-1}.
 \label{eq:OC7}
\end{equation}
The first equality is Cramer's rule with the absolute determinant
as positive common denominator.  The nonnegativity holds because the
unique solution is the feasible vector already constructed.  The
next equality is the normalization row, multiplied by that denominator.
For the first denominator bound, the normalization
row has Euclidean norm \(\sqrt{k}\) and each other row has norm at
most \(\sqrt{k}U\).  Multiplying these row-norm bounds proves the
inequality.  The last inequality uses \(k\le m\), because the
support contains at most the retained columns, and \(U\ge1\),
by its defining maximum.

For a group index \(e\) from one through \(r\), let \(I_e\)
be the retained point indices assigned to that group by the original
colorful choice.  The tensor height equations make the integer sums
of the \(b_i\)'s in all these groups equal to the same positive
integer.  Denote this common positive integer by \(t\).  Define the within-group convex coefficients
\(\lambda_i\) and the common-point coordinates \(z_j\) by
\begin{equation}
 \Delta=rt,\qquad
 \lambda_i=b_i/t,\qquad
 z_j=\frac{\sum_{i\in I_e}b_i(Qp_{ij})}{tQ}
       \quad\text{for every group }I_e.
 \label{eq:OC8}
\end{equation}
The first equality sums the equal integer masses of the \(r\)
groups.  The second defines the convex coefficient by dividing by
its group mass.  The third defines a coordinate of the original-point
convex combination with a common cleared denominator; the tensor
equations make its value independent of the chosen group.  Its sum
ranges over precisely the points assigned to that group.
Each group is nonempty
because its integer mass \(t\) is positive.

The numerators and denominators of every returned convex coefficient
and common-point coordinate therefore use
\begin{equation}
 O\!\left(m(\log(m+1)+\log U)\right)
 \label{eq:OC9}
\end{equation}
bits.  This follows from \eqref{eq:OC7}--\eqref{eq:OC8}: every group numerator is at most
\(t\), while a common-point numerator is at most \(tU\) in absolute
value and its denominator is at most \(tQ\).  This bound depends on
the original threshold \(m\), rather than the larger triple dimension.
Unused input points receive coefficient zero.  Assigning all input
indices to groups completes the required partition without changing
the certificate.

\section*{AI Use Statement}

This work resulted from extensive interaction between the author and OpenAI Astra, with the author providing suggestions and critically checking Astra’s responses through iterative exchanges. The author also guided Astra by drawing on the work of Hajiaghayi et al.~\cite{HajiaghayiEtAl2026GyoriLovasz} on the Győri–Lovász theorem, which gave the first polynomial-time algorithm for constructing the partitions guaranteed by that theorem. This work provided useful ideas and direction for developing the present approach. OpenAI Astra was also used in writing and revising the manuscript through detailed prompts from the author, with Gemini Argon assisting in some parts. The author directed the process and evaluated the proposed ideas and arguments. Lean formalization files associated with the main qualitative algorithmic statements and supporting results are available on GitHub \url{https://github.com/hajiaghayi/Tver}.


\bibliographystyle{plain}
\bibliography{tverberg_general_r}
\end{document}